\documentclass[longauth]{aa}

\usepackage{graphicx}
\usepackage{natbib}
\usepackage{scalerel}
\usepackage{txfonts}
\usepackage[table]{xcolor}
\usepackage{multicol, multirow}
\usepackage{scalerel,stackengine}
\usepackage{lipsum}

\stackMath
\newcommand\reallywidehat[1]{%
\savestack{\tmpbox}{\stretchto{%
  \scaleto{%
    \scalerel*[\widthof{\ensuremath{#1}}]{\kern-.6pt\bigwedge\kern-.6pt}%
    {\rule[-\textheight/2]{1ex}{\textheight}}
  }{\textheight}%
}{0.5ex}}%
\stackon[1pt]{#1}{\tmpbox}%
}

\usepackage[pdfencoding=auto,psdextra]{hyperref}
\hypersetup{
    colorlinks=true,
    linkcolor=blue,
    filecolor=magenta,      
    urlcolor=blue,
    citecolor=blue
}
\defcitealias{Schrabback2015}{S15}
\newcommand{\orcid}[1]{} 

\makeatletter
\renewcommand*\aa@pageof{, page \thepage{} of \pageref*{LastPage}}
\makeatother
\usepackage[utf8]{inputenc}
\usepackage[switch, modulo]{lineno}
\renewcommand{\linenumbers}[0]{}
\usepackage{euclid}

\begin{document}

\title{Euclid Data Release (DR1)}
\subtitle{The flattening of dark matter haloes from galaxy-galaxy weak lensing}

\author{Euclid Collaboration: B.~Csizi\orcid{0000-0003-3227-6581}\thanks{\email{benjamin.csizi@uibk.ac.at}}\inst{\ref{aff1}}
\and E.~Silvestre-Rosello\orcid{0009-0009-1158-9205}\inst{\ref{aff1}}
\and L.~Linke\orcid{0000-0002-2622-8113}\inst{\ref{aff1}}
\and S.~Grandis\orcid{0000-0002-4577-8217}\inst{\ref{aff1}}
\and T.~Schrabback\orcid{0000-0002-6987-7834}\inst{\ref{aff1}}
\and H.~Hoekstra\orcid{0000-0002-0641-3231}\inst{\ref{aff2}}
\and M.~J.~Hudson\orcid{0000-0002-1437-3786}\inst{\ref{aff3},\ref{aff4},\ref{aff5}}
\and E.~Jullo\orcid{0000-0002-9253-053X}\inst{\ref{aff6}}
\and D.~Rana\inst{\ref{aff2}}
\and B.~Altieri\orcid{0000-0003-3936-0284}\inst{\ref{aff7}}
\and S.~Andreon\orcid{0000-0002-2041-8784}\inst{\ref{aff8}}
\and N.~Auricchio\orcid{0000-0003-4444-8651}\inst{\ref{aff9}}
\and C.~Baccigalupi\orcid{0000-0002-8211-1630}\inst{\ref{aff10},\ref{aff11},\ref{aff12},\ref{aff13}}
\and M.~Baldi\orcid{0000-0003-4145-1943}\inst{\ref{aff14},\ref{aff9},\ref{aff15}}
\and S.~Bardelli\orcid{0000-0002-8900-0298}\inst{\ref{aff9}}
\and P.~Battaglia\orcid{0000-0002-7337-5909}\inst{\ref{aff9}}
\and R.~Bender\orcid{0000-0001-7179-0626}\inst{\ref{aff16},\ref{aff17}}
\and A.~Biviano\orcid{0000-0002-0857-0732}\inst{\ref{aff11},\ref{aff10}}
\and E.~Branchini\orcid{0000-0002-0808-6908}\inst{\ref{aff18},\ref{aff19},\ref{aff8}}
\and M.~Brescia\orcid{0000-0001-9506-5680}\inst{\ref{aff20},\ref{aff21}}
\and J.~Brinchmann\orcid{0000-0003-4359-8797}\inst{\ref{aff22},\ref{aff23},\ref{aff24}}
\and S.~Camera\orcid{0000-0003-3399-3574}\inst{\ref{aff25},\ref{aff26},\ref{aff27}}
\and G.~Ca\~nas-Herrera\orcid{0000-0003-2796-2149}\inst{\ref{aff2}}
\and V.~Capobianco\orcid{0000-0002-3309-7692}\inst{\ref{aff27}}
\and C.~Carbone\orcid{0000-0003-0125-3563}\inst{\ref{aff28}}
\and V.~F.~Cardone\inst{\ref{aff29},\ref{aff30}}
\and J.~Carretero\orcid{0000-0002-3130-0204}\inst{\ref{aff31},\ref{aff32}}
\and M.~Castellano\orcid{0000-0001-9875-8263}\inst{\ref{aff29}}
\and G.~Castignani\orcid{0000-0001-6831-0687}\inst{\ref{aff9}}
\and S.~Cavuoti\orcid{0000-0002-3787-4196}\inst{\ref{aff21},\ref{aff33}}
\and A.~Cimatti\inst{\ref{aff34}}
\and C.~Colodro-Conde\inst{\ref{aff35}}
\and G.~Congedo\orcid{0000-0003-2508-0046}\inst{\ref{aff36}}
\and C.~J.~Conselice\orcid{0000-0003-1949-7638}\inst{\ref{aff37}}
\and L.~Conversi\orcid{0000-0002-6710-8476}\inst{\ref{aff38},\ref{aff7}}
\and Y.~Copin\orcid{0000-0002-5317-7518}\inst{\ref{aff39}}
\and A.~Costille\inst{\ref{aff6}}
\and F.~Courbin\orcid{0000-0003-0758-6510}\inst{\ref{aff40},\ref{aff41},\ref{aff42}}
\and H.~M.~Courtois\orcid{0000-0003-0509-1776}\inst{\ref{aff43}}
\and M.~Cropper\orcid{0000-0003-4571-9468}\inst{\ref{aff44}}
\and A.~Da~Silva\orcid{0000-0002-6385-1609}\inst{\ref{aff45},\ref{aff46}}
\and H.~Degaudenzi\orcid{0000-0002-5887-6799}\inst{\ref{aff47}}
\and S.~de~la~Torre\inst{\ref{aff6}}
\and G.~De~Lucia\orcid{0000-0002-6220-9104}\inst{\ref{aff11}}
\and H.~Dole\orcid{0000-0002-9767-3839}\inst{\ref{aff48},\ref{aff49}}
\and F.~Dubath\orcid{0000-0002-6533-2810}\inst{\ref{aff47}}
\and X.~Dupac\inst{\ref{aff7}}
\and S.~Dusini\orcid{0000-0002-1128-0664}\inst{\ref{aff50}}
\and S.~Escoffier\orcid{0000-0002-2847-7498}\inst{\ref{aff51}}
\and M.~Farina\orcid{0000-0002-3089-7846}\inst{\ref{aff52}}
\and R.~Farinelli\inst{\ref{aff9}}
\and S.~Farrens\orcid{0000-0002-9594-9387}\inst{\ref{aff53}}
\and F.~Faustini\orcid{0000-0001-6274-5145}\inst{\ref{aff29}}
\and S.~Ferriol\inst{\ref{aff39}}
\and F.~Finelli\orcid{0000-0002-6694-3269}\inst{\ref{aff9},\ref{aff54}}
\and P.~Fosalba\orcid{0000-0002-1510-5214}\inst{\ref{aff55},\ref{aff56}}
\and S.~Fotopoulou\orcid{0000-0002-9686-254X}\inst{\ref{aff57}}
\and M.~Frailis\orcid{0000-0002-7400-2135}\inst{\ref{aff11}}
\and E.~Franceschi\orcid{0000-0002-0585-6591}\inst{\ref{aff9}}
\and M.~Fumana\orcid{0000-0001-6787-5950}\inst{\ref{aff28}}
\and L.~Gabarra\orcid{0000-0002-8486-8856}\inst{\ref{aff58}}
\and S.~Galeotta\orcid{0000-0002-3748-5115}\inst{\ref{aff11}}
\and K.~George\orcid{0000-0002-1734-8455}\inst{\ref{aff59}}
\and C.~Giocoli\orcid{0000-0002-9590-7961}\inst{\ref{aff9},\ref{aff15}}
\and P.~G\'omez-Alvarez\orcid{0000-0002-8594-5358}\inst{\ref{aff60},\ref{aff7}}
\and J.~Gracia-Carpio\orcid{0000-0003-4689-3134}\inst{\ref{aff16}}
\and A.~Grazian\orcid{0000-0002-5688-0663}\inst{\ref{aff61}}
\and F.~Grupp\inst{\ref{aff16},\ref{aff17}}
\and L.~Guzzo\orcid{0000-0001-8264-5192}\inst{\ref{aff62},\ref{aff8},\ref{aff63}}
\and W.~G.~Hartley\orcid{0000-0002-4563-5101}\inst{\ref{aff47}}
\and S.~V.~H.~Haugan\orcid{0000-0001-9648-7260}\inst{\ref{aff64}}
\and S.~Hemmati\orcid{0000-0003-2226-5395}\inst{\ref{aff65}}
\and W.~Holmes\orcid{0009-0007-8554-4646}\inst{\ref{aff66}}
\and I.~M.~Hook\orcid{0000-0002-2960-978X}\inst{\ref{aff67}}
\and F.~Hormuth\inst{\ref{aff68}}
\and A.~Hornstrup\orcid{0000-0002-3363-0936}\inst{\ref{aff69},\ref{aff70}}
\and K.~Jahnke\orcid{0000-0003-3804-2137}\inst{\ref{aff71}}
\and M.~Jhabvala\inst{\ref{aff72}}
\and S.~Kermiche\orcid{0000-0002-0302-5735}\inst{\ref{aff51}}
\and A.~Kiessling\orcid{0000-0002-2590-1273}\inst{\ref{aff66}}
\and B.~Kubik\orcid{0009-0006-5823-4880}\inst{\ref{aff39}}
\and K.~Kuijken\orcid{0000-0002-3827-0175}\inst{\ref{aff2}}
\and M.~K\"ummel\orcid{0000-0003-2791-2117}\inst{\ref{aff17}}
\and M.~Kunz\orcid{0000-0002-3052-7394}\inst{\ref{aff73}}
\and H.~Kurki-Suonio\orcid{0000-0002-4618-3063}\inst{\ref{aff74},\ref{aff75}}
\and A.~M.~C.~Le~Brun\orcid{0000-0002-0936-4594}\inst{\ref{aff76}}
\and S.~Ligori\orcid{0000-0003-4172-4606}\inst{\ref{aff27}}
\and P.~B.~Lilje\orcid{0000-0003-4324-7794}\inst{\ref{aff64}}
\and V.~Lindholm\orcid{0000-0003-2317-5471}\inst{\ref{aff74},\ref{aff75}}
\and I.~Lloro\orcid{0000-0001-5966-1434}\inst{\ref{aff77}}
\and M.~Magliocchetti\orcid{0000-0001-9158-4838}\inst{\ref{aff52}}
\and G.~Mainetti\orcid{0000-0003-2384-2377}\inst{\ref{aff78}}
\and O.~Mansutti\orcid{0000-0001-5758-4658}\inst{\ref{aff11}}
\and S.~Marcin\inst{\ref{aff79}}
\and O.~Marggraf\orcid{0000-0001-7242-3852}\inst{\ref{aff80}}
\and M.~Martinelli\orcid{0000-0002-6943-7732}\inst{\ref{aff29},\ref{aff30}}
\and N.~Martinet\orcid{0000-0003-2786-7790}\inst{\ref{aff6}}
\and F.~Marulli\orcid{0000-0002-8850-0303}\inst{\ref{aff81},\ref{aff9},\ref{aff15}}
\and R.~J.~Massey\orcid{0000-0002-6085-3780}\inst{\ref{aff82}}
\and N.~Mauri\orcid{0000-0001-8196-1548}\inst{\ref{aff34},\ref{aff15}}
\and E.~Medinaceli\orcid{0000-0002-4040-7783}\inst{\ref{aff9}}
\and S.~Mei\orcid{0000-0002-2849-559X}\inst{\ref{aff83},\ref{aff84}}
\and M.~Meneghetti\orcid{0000-0003-1225-7084}\inst{\ref{aff9},\ref{aff15}}
\and E.~Merlin\orcid{0000-0001-6870-8900}\inst{\ref{aff61}}
\and G.~Meylan\orcid{0000-0001-6503-0209}\inst{\ref{aff85}}
\and P.~Monaco\orcid{0000-0003-2083-7564}\inst{\ref{aff86},\ref{aff11},\ref{aff12},\ref{aff10}}
\and A.~Mora\orcid{0000-0002-1922-8529}\inst{\ref{aff87}}
\and M.~Moresco\orcid{0000-0002-7616-7136}\inst{\ref{aff81},\ref{aff9}}
\and C.~Moretti\orcid{0000-0003-3314-8936}\inst{\ref{aff11},\ref{aff10},\ref{aff12}}
\and L.~Moscardini\orcid{0000-0002-3473-6716}\inst{\ref{aff81},\ref{aff9},\ref{aff15}}
\and C.~Neissner\orcid{0000-0001-8524-4968}\inst{\ref{aff88},\ref{aff32}}
\and R.~C.~Nichol\orcid{0000-0003-0939-6518}\inst{\ref{aff89}}
\and S.-M.~Niemi\orcid{0009-0005-0247-0086}\inst{\ref{aff90}}
\and C.~Padilla\orcid{0000-0001-7951-0166}\inst{\ref{aff88}}
\and S.~Paltani\orcid{0000-0002-8108-9179}\inst{\ref{aff47}}
\and F.~Pasian\orcid{0000-0002-4869-3227}\inst{\ref{aff11}}
\and W.~J.~Percival\orcid{0000-0002-0644-5727}\inst{\ref{aff4},\ref{aff3},\ref{aff5}}
\and V.~Pettorino\orcid{0000-0002-4203-9320}\inst{\ref{aff90}}
\and S.~Pires\orcid{0000-0002-0249-2104}\inst{\ref{aff53}}
\and G.~Polenta\orcid{0000-0003-4067-9196}\inst{\ref{aff91}}
\and M.~Poncet\inst{\ref{aff92}}
\and L.~A.~Popa\inst{\ref{aff93}}
\and L.~Pozzetti\orcid{0000-0001-7085-0412}\inst{\ref{aff9}}
\and F.~Raison\orcid{0000-0002-7819-6918}\inst{\ref{aff16}}
\and A.~Renzi\orcid{0000-0001-9856-1970}\inst{\ref{aff94},\ref{aff50},\ref{aff9}}
\and J.~Rhodes\orcid{0000-0002-4485-8549}\inst{\ref{aff66}}
\and G.~Riccio\inst{\ref{aff21}}
\and I.~Risso\orcid{0000-0003-2525-7761}\inst{\ref{aff18},\ref{aff19},\ref{aff8}}
\and F.~Rizzo\orcid{0000-0002-9407-585X}\inst{\ref{aff11}}
\and E.~Romelli\orcid{0000-0003-3069-9222}\inst{\ref{aff11}}
\and M.~Roncarelli\orcid{0000-0001-9587-7822}\inst{\ref{aff9}}
\and B.~Rusholme\orcid{0000-0001-7648-4142}\inst{\ref{aff65}}
\and R.~Saglia\orcid{0000-0003-0378-7032}\inst{\ref{aff17},\ref{aff16}}
\and Z.~Sakr\orcid{0000-0002-4823-3757}\inst{\ref{aff95},\ref{aff96},\ref{aff97}}
\and D.~Sapone\orcid{0000-0001-7089-4503}\inst{\ref{aff98}}
\and B.~Sartoris\orcid{0000-0003-1337-5269}\inst{\ref{aff99}}
\and M.~Schirmer\orcid{0000-0003-2568-9994}\inst{\ref{aff71}}
\and P.~Schneider\orcid{0000-0001-8561-2679}\inst{\ref{aff80}}
\and A.~Secroun\orcid{0000-0003-0505-3710}\inst{\ref{aff51}}
\and E.~Sihvola\orcid{0000-0003-1804-7715}\inst{\ref{aff74},\ref{aff75}}
\and P.~Simon\inst{\ref{aff80}}
\and C.~Sirignano\orcid{0000-0002-0995-7146}\inst{\ref{aff94},\ref{aff50}}
\and G.~Sirri\orcid{0000-0003-2626-2853}\inst{\ref{aff15}}
\and L.~Stanco\orcid{0000-0002-9706-5104}\inst{\ref{aff50}}
\and P.~Tallada-Cresp\'{i}\orcid{0000-0002-1336-8328}\inst{\ref{aff31},\ref{aff32}}
\and A.~N.~Taylor\inst{\ref{aff36}}
\and I.~Tereno\orcid{0000-0002-4537-6218}\inst{\ref{aff45},\ref{aff46}}
\and N.~Tessore\orcid{0000-0002-9696-7931}\inst{\ref{aff44}}
\and S.~Toft\orcid{0000-0003-3631-7176}\inst{\ref{aff100},\ref{aff101}}
\and R.~Toledo-Moreo\orcid{0000-0002-2997-4859}\inst{\ref{aff102},\ref{aff103}}
\and F.~Torradeflot\orcid{0000-0003-1160-1517}\inst{\ref{aff32},\ref{aff31}}
\and A.~Tsyganov\inst{\ref{aff104}}
\and I.~Tutusaus\orcid{0000-0002-3199-0399}\inst{\ref{aff56},\ref{aff55},\ref{aff96}}
\and E.~A.~Valentijn\inst{\ref{aff105}}
\and J.~Valiviita\orcid{0000-0001-6225-3693}\inst{\ref{aff74},\ref{aff75}}
\and T.~Vassallo\orcid{0000-0001-6512-6358}\inst{\ref{aff11},\ref{aff59}}
\and Y.~Wang\orcid{0000-0002-4749-2984}\inst{\ref{aff65}}
\and J.~Weller\orcid{0000-0002-8282-2010}\inst{\ref{aff17},\ref{aff16}}
\and A.~Zacchei\orcid{0000-0003-0396-1192}\inst{\ref{aff11},\ref{aff10}}
\and G.~Zamorani\orcid{0000-0002-2318-301X}\inst{\ref{aff9}}
\and F.~M.~Zerbi\orcid{0000-0002-9996-973X}\inst{\ref{aff8}}
\and E.~Zucca\orcid{0000-0002-5845-8132}\inst{\ref{aff9}}
\and I.~T.~Andika\orcid{0000-0001-6102-9526}\inst{\ref{aff17}}
\and M.~Ballardini\orcid{0000-0003-4481-3559}\inst{\ref{aff106},\ref{aff107},\ref{aff9}}
\and L.~Baumont\orcid{0000-0002-1518-0150}\inst{\ref{aff86},\ref{aff11},\ref{aff10}}
\and P.~Bergamini\orcid{0000-0003-1383-9414}\inst{\ref{aff9}}
\and S.~Borgani\orcid{0000-0001-6151-6439}\inst{\ref{aff86},\ref{aff10},\ref{aff11},\ref{aff12},\ref{aff108}}
\and E.~Bozzo\orcid{0000-0002-8201-1525}\inst{\ref{aff47}}
\and C.~Burigana\orcid{0000-0002-3005-5796}\inst{\ref{aff109},\ref{aff54}}
\and R.~Cabanac\orcid{0000-0001-6679-2600}\inst{\ref{aff96}}
\and M.~Calabrese\orcid{0000-0002-2637-2422}\inst{\ref{aff110},\ref{aff28}}
\and A.~Cappi\inst{\ref{aff99},\ref{aff9}}
\and F.~Caro\orcid{0009-0003-1053-0507}\inst{\ref{aff29}}
\and T.~Castro\orcid{0000-0002-6292-3228}\inst{\ref{aff111},\ref{aff11},\ref{aff10}}
\and D.~Di~Ferdinando\inst{\ref{aff15}}
\and J.~A.~Escartin~Vigo\inst{\ref{aff16}}
\and J.~Garc\'ia-Bellido\orcid{0000-0002-9370-8360}\inst{\ref{aff95}}
\and T.~Gasparetto\orcid{0000-0002-7913-4866}\inst{\ref{aff29}}
\and C.~M.~Gutierrez\orcid{0000-0001-7854-783X}\inst{\ref{aff35},\ref{aff112}}
\and A.~Hall\orcid{0000-0002-3139-8651}\inst{\ref{aff36}}
\and Y.~Kang\orcid{0009-0000-8588-7250}\inst{\ref{aff1}}
\and G.~Leroy\orcid{0009-0004-2523-4425}\inst{\ref{aff113},\ref{aff82}}
\and A.~Loureiro\orcid{0000-0002-4371-0876}\inst{\ref{aff114},\ref{aff115}}
\and J.~Macias-Perez\orcid{0000-0002-5385-2763}\inst{\ref{aff116}}
\and R.~Maoli\orcid{0000-0002-6065-3025}\inst{\ref{aff117},\ref{aff29}}
\and R.~B.~Metcalf\orcid{0000-0003-3167-2574}\inst{\ref{aff81},\ref{aff9}}
\and S.~Nadathur\orcid{0000-0001-9070-3102}\inst{\ref{aff118}}
\and M.~P\"ontinen\orcid{0000-0001-5442-2530}\inst{\ref{aff74}}
\and V.~Scottez\orcid{0009-0008-3864-940X}\inst{\ref{aff119},\ref{aff120}}
\and M.~Sereno\orcid{0000-0003-0302-0325}\inst{\ref{aff9},\ref{aff15}}
\and K.~Tanidis\orcid{0000-0001-9843-5130}\inst{\ref{aff121}}
\and M.~Tenti\orcid{0000-0002-4254-5901}\inst{\ref{aff15}}
\and A.~Troja\orcid{0000-0003-0239-4595}\inst{\ref{aff11}}
\and M.~Tucci\inst{\ref{aff47}}
\and M.~Viel\orcid{0000-0002-2642-5707}\inst{\ref{aff10},\ref{aff11},\ref{aff13},\ref{aff12},\ref{aff108}}
\and M.~Wiesmann\orcid{0009-0000-8199-5860}\inst{\ref{aff64}}
\and Abdurro'uf\orcid{0000-0002-5258-8761}\inst{\ref{aff122}}
\and J.~A.~Acevedo~Barroso\orcid{0000-0002-9654-1711}\inst{\ref{aff66}}
\and Y.~Akrami\orcid{0000-0002-2407-7956}\inst{\ref{aff95},\ref{aff123}}
\and G.~Angora\orcid{0000-0002-0316-6562}\inst{\ref{aff21},\ref{aff106}}
\and S.~Anselmi\orcid{0000-0002-3579-9583}\inst{\ref{aff50},\ref{aff94},\ref{aff124}}
\and M.~Archidiacono\orcid{0000-0003-4952-9012}\inst{\ref{aff62},\ref{aff63}}
\and G.~Aric\`o\orcid{0000-0002-2802-2928}\inst{\ref{aff15}}
\and F.~Atrio-Barandela\orcid{0000-0002-2130-2513}\inst{\ref{aff125}}
\and M.~Aubert\orcid{0009-0002-7667-8814}\inst{\ref{aff39}}
\and M.~Baes\orcid{0000-0002-3930-2757}\inst{\ref{aff126}}
\and N.~Bartolo\inst{\ref{aff94},\ref{aff50},\ref{aff61}}
\and L.~Bazzanini\orcid{0000-0003-0727-0137}\inst{\ref{aff106},\ref{aff9}}
\and J.~R.~Bermejo-Climent\inst{\ref{aff127},\ref{aff128}}
\and D.~Bertacca\orcid{0000-0002-2490-7139}\inst{\ref{aff94},\ref{aff61},\ref{aff50}}
\and M.~Bethermin\orcid{0000-0002-3915-2015}\inst{\ref{aff129}}
\and F.~Beutler\orcid{0000-0003-0467-5438}\inst{\ref{aff36}}
\and A.~Blanchard\orcid{0000-0001-8555-9003}\inst{\ref{aff96}}
\and F.~Bouch\`e\orcid{0000-0002-4663-1786}\inst{\ref{aff130},\ref{aff33}}
\and M.~L.~Brown\orcid{0000-0002-0370-8077}\inst{\ref{aff37}}
\and S.~Bruton\orcid{0000-0002-6503-5218}\inst{\ref{aff131}}
\and A.~Calabro\orcid{0000-0003-2536-1614}\inst{\ref{aff29}}
\and B.~Camacho~Quevedo\orcid{0000-0002-8789-4232}\inst{\ref{aff10},\ref{aff13},\ref{aff11}}
\and C.~S.~Carvalho\inst{\ref{aff132}}
\and N.~Chartab\orcid{0000-0003-3691-937X}\inst{\ref{aff65}}
\and F.~Cogato\orcid{0000-0003-4632-6113}\inst{\ref{aff9}}
\and T.~E.~Collett\orcid{0000-0001-5564-3140}\inst{\ref{aff118}}
\and A.~R.~Cooray\orcid{0000-0002-3892-0190}\inst{\ref{aff133}}
\and P.~Corcho-Caballero\orcid{0000-0001-6327-7080}\inst{\ref{aff105}}
\and M.~Correnti\orcid{0000-0001-6464-3257}\inst{\ref{aff29},\ref{aff91}}
\and O.~Cucciati\orcid{0000-0002-9336-7551}\inst{\ref{aff9}}
\and S.~Davini\orcid{0000-0003-3269-1718}\inst{\ref{aff19}}
\and T.~de~Boer\orcid{0000-0001-5486-2747}\inst{\ref{aff134}}
\and F.~De~Paolis\orcid{0000-0001-6460-7563}\inst{\ref{aff135},\ref{aff136},\ref{aff137}}
\and G.~Desprez\orcid{0000-0001-8325-1742}\inst{\ref{aff105}}
\and A.~D\'iaz-S\'anchez\orcid{0000-0003-0748-4768}\inst{\ref{aff138}}
\and S.~Di~Domizio\orcid{0000-0003-2863-5895}\inst{\ref{aff18},\ref{aff19}}
\and J.~M.~Diego\orcid{0000-0001-9065-3926}\inst{\ref{aff139}}
\and V.~Duret\orcid{0009-0009-0383-4960}\inst{\ref{aff140}}
\and Y.~Fang\orcid{0000-0002-0334-6950}\inst{\ref{aff17}}
\and A.~Farina\orcid{0009-0000-3420-929X}\inst{\ref{aff8},\ref{aff19}}
\and A.~Finoguenov\orcid{0000-0002-4606-5403}\inst{\ref{aff74}}
\and A.~Franco\orcid{0000-0002-4761-366X}\inst{\ref{aff135},\ref{aff136},\ref{aff137}}
\and N.~Frusciante\orcid{0000-0002-7375-1230}\inst{\ref{aff141},\ref{aff142}}
\and Y.~Fu\orcid{0000-0002-0759-0504}\inst{\ref{aff2},\ref{aff105}}
\and K.~Ganga\orcid{0000-0001-8159-8208}\inst{\ref{aff83}}
\and R.~Gavazzi\orcid{0000-0002-5540-6935}\inst{\ref{aff6},\ref{aff143}}
\and E.~Gaztanaga\orcid{0000-0001-9632-0815}\inst{\ref{aff56},\ref{aff55},\ref{aff118}}
\and Z.~Ghaffari\orcid{0000-0002-6467-8078}\inst{\ref{aff11},\ref{aff10}}
\and F.~Giacomini\orcid{0000-0002-3129-2814}\inst{\ref{aff15}}
\and F.~Gianotti\orcid{0000-0003-4666-119X}\inst{\ref{aff9}}
\and G.~Gozaliasl\orcid{0000-0002-0236-919X}\inst{\ref{aff144},\ref{aff74}}
\and A.~Gruppuso\orcid{0000-0001-9272-5292}\inst{\ref{aff9},\ref{aff15}}
\and M.~Guidi\orcid{0000-0001-9408-1101}\inst{\ref{aff14},\ref{aff9}}
\and N.~A.~Hatch\orcid{0000-0001-5600-0534}\inst{\ref{aff145}}
\and H.~Hildebrandt\orcid{0000-0002-9814-3338}\inst{\ref{aff146}}
\and J.~Hjorth\orcid{0000-0002-4571-2306}\inst{\ref{aff147}}
\and M.~Jauzac\orcid{0000-0003-1974-8732}\inst{\ref{aff113},\ref{aff82},\ref{aff148},\ref{aff149},\ref{aff96}}
\and J.~J.~E.~Kajava\orcid{0000-0002-3010-8333}\inst{\ref{aff150},\ref{aff151},\ref{aff152}}
\and J.~Kim\orcid{0000-0003-2776-2761}\inst{\ref{aff58}}
\and C.~C.~Kirkpatrick\inst{\ref{aff153}}
\and A.~Kov\'acs\orcid{0000-0002-5825-579X}\inst{\ref{aff128},\ref{aff127}}
\and I.~Kova{\v{c}}i{\'{c}}\orcid{0000-0001-6751-3263}\inst{\ref{aff126}}
\and K.~Koyama\orcid{0000-0001-6727-6915}\inst{\ref{aff118}}
\and S.~Kruk\orcid{0000-0001-8010-8879}\inst{\ref{aff7}}
\and M.~C.~Lam\orcid{0000-0002-9347-2298}\inst{\ref{aff36}}
\and M.~Lattanzi\orcid{0000-0003-1059-2532}\inst{\ref{aff107}}
\and S.~Lee\orcid{0000-0002-8289-740X}\inst{\ref{aff154},\ref{aff66}}
\and M.~D.~Lepinzan\orcid{0000-0003-1287-9801}\inst{\ref{aff11}}
\and G.~F.~Lesci\orcid{0000-0002-4607-2830}\inst{\ref{aff109}}
\and J.~Lesgourgues\orcid{0000-0001-7627-353X}\inst{\ref{aff155}}
\and T.~I.~Liaudat\orcid{0000-0002-9104-314X}\inst{\ref{aff156}}
\and S.~J.~Liu\orcid{0000-0001-7680-2139}\inst{\ref{aff52}}
\and F.~Mannucci\orcid{0000-0002-4803-2381}\inst{\ref{aff157}}
\and F.~R.~Marleau\orcid{0000-0002-1442-2947}\inst{\ref{aff1}}
\and C.~J.~A.~P.~Martins\orcid{0000-0002-4886-9261}\inst{\ref{aff158},\ref{aff23}}
\and M.~Migliaccio\inst{\ref{aff159},\ref{aff160}}
\and M.~Miluzio\inst{\ref{aff7},\ref{aff161}}
\and G.~Morgante\inst{\ref{aff9}}
\and C.~Murray\orcid{0000-0002-4668-1273}\inst{\ref{aff53}}
\and K.~Naidoo\orcid{0000-0002-9182-1802}\inst{\ref{aff118},\ref{aff71}}
\and A.~Navarro-Alsina\orcid{0000-0002-3173-2592}\inst{\ref{aff80}}
\and S.~Nesseris\orcid{0000-0002-0567-0324}\inst{\ref{aff95}}
\and L.~Nicastro\orcid{0000-0001-8534-6788}\inst{\ref{aff9}}
\and F.~Oppizzi\orcid{0000-0003-3904-8370}\inst{\ref{aff19},\ref{aff50},\ref{aff94}}
\and F.~Pace\orcid{0000-0001-8039-0480}\inst{\ref{aff25},\ref{aff26},\ref{aff27},\ref{aff46}}
\and M.~J.~Page\orcid{0000-0002-6689-6271}\inst{\ref{aff44}}
\and D.~Paoletti\orcid{0000-0003-4761-6147}\inst{\ref{aff9},\ref{aff54}}
\and F.~Passalacqua\orcid{0000-0002-8606-4093}\inst{\ref{aff50}}
\and K.~Paterson\orcid{0000-0001-8340-3486}\inst{\ref{aff71}}
\and C.~Pattison\orcid{0000-0003-3272-2617}\inst{\ref{aff118}}
\and R.~Paviot\orcid{0009-0002-8108-3460}\inst{\ref{aff53},\ref{aff92}}
\and A.~Pisani\orcid{0000-0002-6146-4437}\inst{\ref{aff51}}
\and L.~Pizzuti\orcid{0000-0001-5654-7580}\inst{\ref{aff162}}
\and D.~Potter\orcid{0000-0002-0757-5195}\inst{\ref{aff163}}
\and G.~W.~Pratt\inst{\ref{aff53}}
\and S.~Quai\orcid{0000-0002-0449-8163}\inst{\ref{aff81},\ref{aff9}}
\and M.~Radovich\orcid{0000-0002-3585-866X}\inst{\ref{aff61}}
\and W.~Roster\orcid{0000-0002-9149-6528}\inst{\ref{aff16}}
\and S.~Sacquegna\orcid{0000-0002-8433-6630}\inst{\ref{aff135}}
\and M.~Sahl\'en\orcid{0000-0003-0973-4804}\inst{\ref{aff164}}
\and D.~B.~Sanders\orcid{0000-0002-1233-9998}\inst{\ref{aff134}}
\and A.~Schneider\orcid{0000-0001-7055-8104}\inst{\ref{aff163}}
\and D.~Sciotti\orcid{0009-0008-4519-2620}\inst{\ref{aff29},\ref{aff30}}
\and E.~Sellentin\orcid{0009-0002-2655-3458}\inst{\ref{aff165},\ref{aff2}}
\and L.~C.~Smith\orcid{0000-0002-3259-2771}\inst{\ref{aff166}}
\and I.~Szapudi\orcid{0000-0003-2274-0301}\inst{\ref{aff134}}
\and G.~Testera\orcid{0000-0003-2970-766X}\inst{\ref{aff19}}
\and R.~Teyssier\orcid{0000-0001-7689-0933}\inst{\ref{aff167}}
\and S.~Tosi\orcid{0000-0002-7275-9193}\inst{\ref{aff18},\ref{aff8},\ref{aff19}}
\and C.~Uhlemann\orcid{0000-0001-7831-1579}\inst{\ref{aff168}}
\and C.~Valieri\inst{\ref{aff15}}
\and A.~Venhola\orcid{0000-0001-6071-4564}\inst{\ref{aff169}}
\and D.~Vergani\orcid{0000-0003-0898-2216}\inst{\ref{aff9}}
\and E.~Vilenius\orcid{0000-0002-6184-7681}\inst{\ref{aff44}}
\and S.~Vinciguerra\orcid{0009-0005-4018-3184}\inst{\ref{aff6}}
\and M.~von~Wietersheim-Kramsta\orcid{0000-0003-4986-5091}\inst{\ref{aff82},\ref{aff113}}
\and A.~H.~Wright\orcid{0000-0001-7363-7932}\inst{\ref{aff146}}
\and H.~W.~Yeung\orcid{0000-0002-4993-9014}\inst{\ref{aff36}}
\and D.~Scott\orcid{0000-0002-6878-9840}\inst{\ref{aff170}}}
										   
\institute{Universit\"at Innsbruck, Institut f\"ur Astro- und Teilchenphysik, Technikerstr. 25/8, 6020 Innsbruck, Austria\label{aff1}
\and
Leiden Observatory, Leiden University, Einsteinweg 55, 2333 CC Leiden, The Netherlands\label{aff2}
\and
Department of Physics and Astronomy, University of Waterloo, Waterloo, Ontario N2L 3G1, Canada\label{aff3}
\and
Waterloo Centre for Astrophysics, University of Waterloo, Waterloo, Ontario N2L 3G1, Canada\label{aff4}
\and
Perimeter Institute for Theoretical Physics, Waterloo, Ontario N2L 2Y5, Canada\label{aff5}
\and
Aix-Marseille Universit\'e, CNRS, CNES, LAM, Marseille, France\label{aff6}
\and
ESAC/ESA, Camino Bajo del Castillo, s/n., Urb. Villafranca del Castillo, 28692 Villanueva de la Ca\~nada, Madrid, Spain\label{aff7}
\and
INAF-Osservatorio Astronomico di Brera, Via Brera 28, 20122 Milano, Italy\label{aff8}
\and
INAF-Osservatorio di Astrofisica e Scienza dello Spazio di Bologna, Via Piero Gobetti 93/3, 40129 Bologna, Italy\label{aff9}
\and
IFPU, Institute for Fundamental Physics of the Universe, via Beirut 2, 34151 Trieste, Italy\label{aff10}
\and
INAF-Osservatorio Astronomico di Trieste, Via G. B. Tiepolo 11, 34143 Trieste, Italy\label{aff11}
\and
INFN, Sezione di Trieste, Via Valerio 2, 34127 Trieste TS, Italy\label{aff12}
\and
SISSA, International School for Advanced Studies, Via Bonomea 265, 34136 Trieste TS, Italy\label{aff13}
\and
Dipartimento di Fisica e Astronomia, Universit\`a di Bologna, Via Gobetti 93/2, 40129 Bologna, Italy\label{aff14}
\and
INFN-Sezione di Bologna, Viale Berti Pichat 6/2, 40127 Bologna, Italy\label{aff15}
\and
Max Planck Institute for Extraterrestrial Physics, Giessenbachstr. 1, 85748 Garching, Germany\label{aff16}
\and
Universit\"ats-Sternwarte M\"unchen, Fakult\"at f\"ur Physik, Ludwig-Maximilians-Universit\"at M\"unchen, Scheinerstr.~1, 81679 M\"unchen, Germany\label{aff17}
\and
Dipartimento di Fisica, Universit\`a di Genova, Via Dodecaneso 33, 16146, Genova, Italy\label{aff18}
\and
INFN-Sezione di Genova, Via Dodecaneso 33, 16146, Genova, Italy\label{aff19}
\and
Department of Physics "E. Pancini", University Federico II, Via Cinthia 6, 80126, Napoli, Italy\label{aff20}
\and
INAF-Osservatorio Astronomico di Capodimonte, Via Moiariello 16, 80131 Napoli, Italy\label{aff21}
\and
European Southern Observatory, Karl-Schwarzschild-Str.~2, 85748 Garching, Germany\label{aff22}
\and
Instituto de Astrof\'isica e Ci\^encias do Espa\c{c}o, Universidade do Porto, CAUP, Rua das Estrelas, PT4150-762 Porto, Portugal\label{aff23}
\and
Faculdade de Ci\^encias da Universidade do Porto, Rua do Campo de Alegre, 4150-007 Porto, Portugal\label{aff24}
\and
Dipartimento di Fisica, Universit\`a degli Studi di Torino, Via P. Giuria 1, 10125 Torino, Italy\label{aff25}
\and
INFN-Sezione di Torino, Via P. Giuria 1, 10125 Torino, Italy\label{aff26}
\and
INAF-Osservatorio Astrofisico di Torino, Via Osservatorio 20, 10025 Pino Torinese (TO), Italy\label{aff27}
\and
INAF-IASF Milano, Via Alfonso Corti 12, 20133 Milano, Italy\label{aff28}
\and
INAF-Osservatorio Astronomico di Roma, Via Frascati 33, 00078 Monteporzio Catone, Italy\label{aff29}
\and
INFN-Sezione di Roma, Piazzale Aldo Moro, 2 - c/o Dipartimento di Fisica, Edificio G. Marconi, 00185 Roma, Italy\label{aff30}
\and
Centro de Investigaciones Energ\'eticas, Medioambientales y Tecnol\'ogicas (CIEMAT), Avenida Complutense 40, 28040 Madrid, Spain\label{aff31}
\and
Port d'Informaci\'{o} Cient\'{i}fica, Campus UAB, C. Albareda s/n, 08193 Bellaterra (Barcelona), Spain\label{aff32}
\and
INFN -- Sezione di Napoli, Via Cinthia 6, 80126, Napoli, Italy\label{aff33}
\and
Dipartimento di Fisica e Astronomia "Augusto Righi" - Alma Mater Studiorum Universit\`a di Bologna, Viale Berti Pichat 6/2, 40127 Bologna, Italy\label{aff34}
\and
Instituto de Astrof\'{\i}sica de Canarias, E-38205 La Laguna, Tenerife, Spain\label{aff35}
\and
Institute for Astronomy, University of Edinburgh, Royal Observatory, Blackford Hill, Edinburgh EH9 3HJ, UK\label{aff36}
\and
Jodrell Bank Centre for Astrophysics, Department of Physics and Astronomy, University of Manchester, Oxford Road, Manchester M13 9PL, UK\label{aff37}
\and
European Space Agency/ESRIN, Largo Galileo Galilei 1, 00044 Frascati, Roma, Italy\label{aff38}
\and
Universit\'e Lyon 1, CNRS/IN2P3, IP2I Lyon, Villeurbanne, France\label{aff39}
\and
Institut de Ci\`{e}ncies del Cosmos (ICCUB), Universitat de Barcelona (IEEC-UB), Mart\'{i} i Franqu\`{e}s 1, 08028 Barcelona, Spain\label{aff40}
\and
Instituci\'o Catalana de Recerca i Estudis Avan\c{c}ats (ICREA), Passeig de Llu\'{\i}s Companys 23, 08010 Barcelona, Spain\label{aff41}
\and
Institut de Ciencies de l'Espai (IEEC-CSIC), Campus UAB, Carrer de Can Magrans, s/n Cerdanyola del Vall\'es, 08193 Barcelona, Spain\label{aff42}
\and
Universit\'e Lyon 1, CNRS/IN2P3, IUF, IP2I Lyon, Villeurbanne, France \label{aff43}
\and
Mullard Space Science Laboratory, University College London, Holmbury St Mary, Dorking, Surrey RH5 6NT, UK\label{aff44}
\and
Departamento de F\'isica, Faculdade de Ci\^encias, Universidade de Lisboa, Edif\'icio C8, Campo Grande, PT1749-016 Lisboa, Portugal\label{aff45}
\and
Instituto de Astrof\'isica e Ci\^encias do Espa\c{c}o, Faculdade de Ci\^encias, Universidade de Lisboa, Campo Grande, 1749-016 Lisboa, Portugal\label{aff46}
\and
Department of Astronomy, University of Geneva, ch. d'Ecogia 16, 1290 Versoix, Switzerland\label{aff47}
\and
Universit\'e Paris-Saclay, CNRS, Institut d'astrophysique spatiale, 91405, Orsay, France\label{aff48}
\and
Institut universitaire de France (IUF), 1 rue Descartes, 75231 PARIS CEDEX 05, France\label{aff49}
\and
INFN-Padova, Via Marzolo 8, 35131 Padova, Italy\label{aff50}
\and
Aix-Marseille Universit\'e, CNRS/IN2P3, CPPM, Marseille, France\label{aff51}
\and
INAF-Istituto di Astrofisica e Planetologia Spaziali, via del Fosso del Cavaliere, 100, 00100 Roma, Italy\label{aff52}
\and
Universit\'e Paris-Saclay, Universit\'e Paris Cit\'e, CEA, CNRS, AIM, 91191, Gif-sur-Yvette, France\label{aff53}
\and
INFN-Bologna, Via Irnerio 46, 40126 Bologna, Italy\label{aff54}
\and
Institut d'Estudis Espacials de Catalunya (IEEC),  Edifici RDIT, Campus UPC, 08860 Castelldefels, Barcelona, Spain\label{aff55}
\and
Institute of Space Sciences (ICE, CSIC), Campus UAB, Carrer de Can Magrans, s/n, 08193 Barcelona, Spain\label{aff56}
\and
School of Physics, HH Wills Physics Laboratory, University of Bristol, Tyndall Avenue, Bristol, BS8 1TL, UK\label{aff57}
\and
Department of Physics, University of Oxford, Keble Road, Oxford OX1 3RH, UK\label{aff58}
\and
University Observatory, LMU Faculty of Physics, Scheinerstr.~1, 81679 Munich, Germany\label{aff59}
\and
FRACTAL S.L.N.E., calle Tulip\'an 2, Portal 13 1A, 28231, Las Rozas de Madrid, Spain\label{aff60}
\and
INAF-Osservatorio Astronomico di Padova, Via dell'Osservatorio 5, 35122 Padova, Italy\label{aff61}
\and
Dipartimento di Fisica "Aldo Pontremoli", Universit\`a degli Studi di Milano, Via Celoria 16, 20133 Milano, Italy\label{aff62}
\and
INFN-Sezione di Milano, Via Celoria 16, 20133 Milano, Italy\label{aff63}
\and
Institute of Theoretical Astrophysics, University of Oslo, P.O. Box 1029 Blindern, 0315 Oslo, Norway\label{aff64}
\and
Caltech/IPAC, 1200 E. California Blvd., Pasadena, CA 91125, USA\label{aff65}
\and
Jet Propulsion Laboratory, California Institute of Technology, 4800 Oak Grove Drive, Pasadena, CA, 91109, USA\label{aff66}
\and
School of Physics and Astronomy, Lancaster University, Lancaster, LA1 4YB, UK\label{aff67}
\and
Felix Hormuth Engineering, Goethestr. 17, 69181 Leimen, Germany\label{aff68}
\and
Technical University of Denmark, Elektrovej 327, 2800 Kgs. Lyngby, Denmark\label{aff69}
\and
Cosmic Dawn Center (DAWN), Denmark\label{aff70}
\and
Max-Planck-Institut f\"ur Astronomie, K\"onigstuhl 17, 69117 Heidelberg, Germany\label{aff71}
\and
NASA Goddard Space Flight Center, Greenbelt, MD 20771, USA\label{aff72}
\and
Universit\'e de Gen\`eve, D\'epartement de Physique Th\'eorique and Centre for Astroparticle Physics, 24 quai Ernest-Ansermet, CH-1211 Gen\`eve 4, Switzerland\label{aff73}
\and
Department of Physics, P.O. Box 64, University of Helsinki, 00014 Helsinki, Finland\label{aff74}
\and
Helsinki Institute of Physics, Gustaf H{\"a}llstr{\"o}min katu 2, University of Helsinki, 00014 Helsinki, Finland\label{aff75}
\and
Laboratoire d'etude de l'Univers et des phenomenes eXtremes, Observatoire de Paris, Universit\'e PSL, Sorbonne Universit\'e, CNRS, 92190 Meudon, France\label{aff76}
\and
SKAO, Jodrell Bank, Lower Withington, Macclesfield SK11 9FT, UK\label{aff77}
\and
Centre de Calcul de l'IN2P3/CNRS, 21 avenue Pierre de Coubertin 69627 Villeurbanne Cedex, France\label{aff78}
\and
University of Applied Sciences and Arts of Northwestern Switzerland, School of Computer Science, 5210 Windisch, Switzerland\label{aff79}
\and
Universit\"at Bonn, Argelander-Institut f\"ur Astronomie, Auf dem H\"ugel 71, 53121 Bonn, Germany\label{aff80}
\and
Dipartimento di Fisica e Astronomia "Augusto Righi" - Alma Mater Studiorum Universit\`a di Bologna, via Piero Gobetti 93/2, 40129 Bologna, Italy\label{aff81}
\and
Department of Physics, Institute for Computational Cosmology, Durham University, South Road, Durham, DH1 3LE, UK\label{aff82}
\and
Universit\'e Paris Cit\'e, CNRS, Astroparticule et Cosmologie, 75013 Paris, France\label{aff83}
\and
CNRS-UCB International Research Laboratory, Centre Pierre Bin\'etruy, IRL2007, CPB-IN2P3, Berkeley, USA\label{aff84}
\and
Institute of Physics, Laboratory of Astrophysics, Ecole Polytechnique F\'ed\'erale de Lausanne (EPFL), Observatoire de Sauverny, 1290 Versoix, Switzerland\label{aff85}
\and
Dipartimento di Fisica - Sezione di Astronomia, Universit\`a di Trieste, Via Tiepolo 11, 34131 Trieste, Italy\label{aff86}
\and
Telespazio UK S.L. for European Space Agency (ESA), Camino bajo del Castillo, s/n, Urbanizacion Villafranca del Castillo, Villanueva de la Ca\~nada, 28692 Madrid, Spain\label{aff87}
\and
Institut de F\'{i}sica d'Altes Energies (IFAE), The Barcelona Institute of Science and Technology, Campus UAB, 08193 Bellaterra (Barcelona), Spain\label{aff88}
\and
School of Mathematics and Physics, University of Surrey, Guildford, Surrey, GU2 7XH, UK\label{aff89}
\and
European Space Agency/ESTEC, Keplerlaan 1, 2201 AZ Noordwijk, The Netherlands\label{aff90}
\and
Space Science Data Center, Italian Space Agency, via del Politecnico snc, 00133 Roma, Italy\label{aff91}
\and
Centre National d'Etudes Spatiales -- Centre spatial de Toulouse, 18 avenue Edouard Belin, 31401 Toulouse Cedex 9, France\label{aff92}
\and
Institute of Space Science, Str. Atomistilor, nr. 409 M\u{a}gurele, Ilfov, 077125, Romania\label{aff93}
\and
Dipartimento di Fisica e Astronomia "G. Galilei", Universit\`a di Padova, Via Marzolo 8, 35131 Padova, Italy\label{aff94}
\and
Instituto de F\'isica Te\'orica UAM-CSIC, Campus de Cantoblanco, 28049 Madrid, Spain\label{aff95}
\and
Institut de Recherche en Astrophysique et Plan\'etologie (IRAP), Universit\'e de Toulouse, CNRS, UPS, CNES, 14 Av. Edouard Belin, 31400 Toulouse, France\label{aff96}
\and
Universit\'e St Joseph; Faculty of Sciences, Beirut, Lebanon\label{aff97}
\and
Departamento de F\'isica, FCFM, Universidad de Chile, Blanco Encalada 2008, Santiago, Chile\label{aff98}
\and
Universit\'e C\^{o}te d'Azur, Observatoire de la C\^{o}te d'Azur, CNRS, Laboratoire Lagrange, Bd de l'Observatoire, CS 34229, 06304 Nice cedex 4, France\label{aff99}
\and
Cosmic Dawn Center (DAWN)\label{aff100}
\and
Niels Bohr Institute, University of Copenhagen, Jagtvej 128, 2200 Copenhagen, Denmark\label{aff101}
\and
Universidad Polit\'ecnica de Cartagena, Departamento de Electr\'onica y Tecnolog\'ia de Computadoras,  Plaza del Hospital 1, 30202 Cartagena, Spain\label{aff102}
\and
European University of Technology EUt+, European Union\label{aff103}
\and
Centre for Information Technology, University of Groningen, P.O. Box 11044, 9700 CA Groningen, The Netherlands\label{aff104}
\and
Kapteyn Astronomical Institute, University of Groningen, PO Box 800, 9700 AV Groningen, The Netherlands\label{aff105}
\and
Dipartimento di Fisica e Scienze della Terra, Universit\`a degli Studi di Ferrara, Via Giuseppe Saragat 1, 44122 Ferrara, Italy\label{aff106}
\and
Istituto Nazionale di Fisica Nucleare, Sezione di Ferrara, Via Giuseppe Saragat 1, 44122 Ferrara, Italy\label{aff107}
\and
ICSC - Centro Nazionale di Ricerca in High Performance Computing, Big Data e Quantum Computing, Via Magnanelli 2, Bologna, Italy\label{aff108}
\and
INAF, Istituto di Radioastronomia, Via Piero Gobetti 101, 40129 Bologna, Italy\label{aff109}
\and
Astronomical Observatory of the Autonomous Region of the Aosta Valley (OAVdA), Loc. Lignan 39, I-11020, Nus (Aosta Valley), Italy\label{aff110}
\and
Department of Mathematical Physics, Institute of Physics, University of S\~ao Paulo, R. do Mat\~ao 1371, 05508-090, S\~ao Paulo, SP, Brazil\label{aff111}
\and
Universidad de La Laguna, Dpto. Astrof\'\i sica, E-38206 La Laguna, Tenerife, Spain\label{aff112}
\and
Department of Physics, Centre for Extragalactic Astronomy, Durham University, South Road, Durham, DH1 3LE, UK\label{aff113}
\and
Oskar Klein Centre for Cosmoparticle Physics, Department of Physics, Stockholm University, Stockholm, SE-106 91, Sweden\label{aff114}
\and
Astrophysics Group, Blackett Laboratory, Imperial College London, London SW7 2AZ, UK\label{aff115}
\and
Univ. Grenoble Alpes, CNRS, Grenoble INP, LPSC-IN2P3, 53, Avenue des Martyrs, 38000 Grenoble, France\label{aff116}
\and
Dipartimento di Fisica, Sapienza Universit\`a di Roma, Piazzale Aldo Moro 2, 00185 Roma, Italy\label{aff117}
\and
Institute of Cosmology and Gravitation, University of Portsmouth, Portsmouth PO1 3FX, UK\label{aff118}
\and
Institut d'Astrophysique de Paris, 98bis Boulevard Arago, 75014, Paris, France\label{aff119}
\and
ICL, Junia, Universit\'e Catholique de Lille, LITL, 59000 Lille, France\label{aff120}
\and
Center for Astrophysics and Cosmology, University of Nova Gorica, Nova Gorica, Slovenia\label{aff121}
\and
Department of Astronomy, Indiana University, 727 East Third Street, Bloomington, IN 47405, USA\label{aff122}
\and
CERCA/ISO, Department of Physics, Case Western Reserve University, 10900 Euclid Avenue, Cleveland, OH 44106, USA\label{aff123}
\and
Laboratoire Univers et Th\'eorie, Observatoire de Paris, Universit\'e PSL, Universit\'e Paris Cit\'e, CNRS, 92190 Meudon, France\label{aff124}
\and
Departamento de F{\'\i}sica Fundamental. Universidad de Salamanca. Plaza de la Merced s/n. 37008 Salamanca, Spain\label{aff125}
\and
Universiteit Gent, Department of Physics and Astronomy, Proeftuinstraat 86 N3, 9000 Ghent, Belgium
\label{aff126}
\and
Konkoly Observatory, HUN-REN CSFK, MTA Centre of Excellence, Budapest, Konkoly Thege Mikl\'os {\'u}t 15-17. H-1121, Hungary\label{aff127}
\and
MTA-CSFK Lend\"ulet Large-Scale Structure Research Group, Konkoly-Thege Mikl\'os \'ut 15-17, H-1121 Budapest, Hungary\label{aff128}
\and
Universit\'e de Strasbourg, CNRS, Observatoire astronomique de Strasbourg, UMR 7550, 67000 Strasbourg, France\label{aff129}
\and
Scuola Superiore Meridionale, Via Mezzocannone 4, 80138, Napoli, Italy\label{aff130}
\and
California Institute of Technology, 1200 E California Blvd, Pasadena, CA 91125, USA\label{aff131}
\and
Instituto de Astrof\'isica e Ci\^encias do Espa\c{c}o, Faculdade de Ci\^encias, Universidade de Lisboa, Tapada da Ajuda, 1349-018 Lisboa, Portugal\label{aff132}
\and
Department of Physics \& Astronomy, University of California Irvine, Irvine CA 92697, USA\label{aff133}
\and
Institute for Astronomy, University of Hawaii, 2680 Woodlawn Drive, Honolulu, HI 96822, USA\label{aff134}
\and
Department of Mathematics and Physics E. De Giorgi, University of Salento, Via per Arnesano, CP-I93, 73100, Lecce, Italy\label{aff135}
\and
INFN, Sezione di Lecce, Via per Arnesano, CP-193, 73100, Lecce, Italy\label{aff136}
\and
INAF-Sezione di Lecce, c/o Dipartimento Matematica e Fisica, Via per Arnesano, 73100, Lecce, Italy\label{aff137}
\and
Departamento F\'isica Aplicada, Universidad Polit\'ecnica de Cartagena, Campus Muralla del Mar, 30202 Cartagena, Murcia, Spain\label{aff138}
\and
Instituto de F\'isica de Cantabria, Edificio Juan Jord\'a, Avenida de los Castros, 39005 Santander, Spain\label{aff139}
\and
Univ. Grenoble Alpes, CNRS, IPAG, 38000 Grenoble, France\label{aff140}
\and
Dipartimento di Fisica "E. Pancini", Universita degli Studi di Napoli Federico II, Via Cinthia 6, 80126, Napoli, Italy\label{aff141}
\and
INFN Sezione di Napoli, Universita degli Studi di Napoli "Federico II", Compl. Univ. di Monte S. Angelo, Edificio G, Via Cinthia, I-80126, Napoli, Italy\label{aff142}
\and
Institut d'Astrophysique de Paris, UMR 7095, CNRS, and Sorbonne Universit\'e, 98 bis boulevard Arago, 75014 Paris, France\label{aff143}
\and
Department of Computer Science, Aalto University, PO Box 15400, Espoo, FI-00 076, Finland\label{aff144}
\and
School of Physics and Astronomy, University of Nottingham, University Park, Nottingham NG7 2RD, UK\label{aff145}
\and
Ruhr University Bochum, Faculty of Physics and Astronomy, Astronomical Institute (AIRUB), German Centre for Cosmological Lensing (GCCL), 44780 Bochum, Germany\label{aff146}
\and
DARK, Niels Bohr Institute, University of Copenhagen, Jagtvej 155, 2200 Copenhagen, Denmark\label{aff147}
\and
Astrophysics Research Centre, University of KwaZulu-Natal, Westville Campus, Durban 4041, South Africa\label{aff148}
\and
School of Mathematics, Statistics \& Computer Science, University of KwaZulu-Natal, Westville Campus, Durban 4041, South Africa\label{aff149}
\and
Department of Physics and Astronomy, Vesilinnantie 5, University of Turku, 20014 Turku, Finland\label{aff150}
\and
Finnish Centre for Astronomy with ESO (FINCA), Quantum, Vesilinnantie 5, University of Turku, 20014 Turku, Finland\label{aff151}
\and
Serco for European Space Agency (ESA), Camino bajo del Castillo, s/n, Urbanizacion Villafranca del Castillo, Villanueva de la Ca\~nada, 28692 Madrid, Spain\label{aff152}
\and
Department of Physics and Helsinki Institute of Physics, Gustaf H\"allstr\"omin katu 2, University of Helsinki, 00014 Helsinki, Finland\label{aff153}
\and
Ohio University, Physics \& Astronomy Department,1 Ohio University, Athens, OH 45701, USA\label{aff154}
\and
Institute for Theoretical Particle Physics and Cosmology (TTK), RWTH Aachen University, 52056 Aachen, Germany\label{aff155}
\and
IRFU, CEA, Universit\'e Paris-Saclay 91191 Gif-sur-Yvette Cedex, France\label{aff156}
\and
INAF-Osservatorio Astrofisico di Arcetri, Largo E. Fermi 5, 50125, Firenze, Italy\label{aff157}
\and
Centro de Astrof\'{\i}sica da Universidade do Porto, Rua das Estrelas, 4150-762 Porto, Portugal\label{aff158}
\and
Dipartimento di Fisica, Universit\`a di Roma Tor Vergata, Via della Ricerca Scientifica 1, Roma, Italy\label{aff159}
\and
INFN, Sezione di Roma 2, Via della Ricerca Scientifica 1, Roma, Italy\label{aff160}
\and
HE Space for European Space Agency (ESA), Camino bajo del Castillo, s/n, Urbanizacion Villafranca del Castillo, Villanueva de la Ca\~nada, 28692 Madrid, Spain\label{aff161}
\and
Dipartimento di Fisica ``G. Occhialini", Universit\`a degli Studi di Milano Bicocca, Piazza della Scienza 3, 20126 Milano, Italy\label{aff162}
\and
Department of Astrophysics, University of Zurich, Winterthurerstrasse 190, 8057 Zurich, Switzerland\label{aff163}
\and
Theoretical astrophysics, Department of Physics and Astronomy, Uppsala University, Box 524, 751 20 Uppsala, Sweden\label{aff164}
\and
Mathematical Institute, University of Leiden, Einsteinweg 55, 2333 CA Leiden, The Netherlands\label{aff165}
\and
Institute of Astronomy, University of Cambridge, Madingley Road, Cambridge CB3 0HA, UK\label{aff166}
\and
Department of Astrophysical Sciences, Peyton Hall, Princeton University, Princeton, NJ 08544, USA\label{aff167}
\and
Fakult\"at f\"ur Physik, Universit\"at Bielefeld, Postfach 100131, 33501 Bielefeld, Germany\label{aff168}
\and
Space physics and astronomy research unit, University of Oulu, Pentti Kaiteran katu 1, FI-90014 Oulu, Finland\label{aff169}
\and
Department of Physics and Astronomy, University of British Columbia, Vancouver, BC V6T 1Z1, Canada\label{aff170}}

\abstract{
We present new constraints on the flattening of galaxy-scale dark matter haloes from galaxy-galaxy lensing. Using uncalibrated weak lensing data from the Euclid Data Release 1 (DR1), we measure the isotropic excess surface mass density $\Delta\Sigma$ and the anisotropic galaxy-galaxy lensing signal with respect to the lens galaxies' major axis over different redshift and stellar mass bins, as well as for early- and late-type galaxies. We use these measurements to constrain the $f_\mathrm{h}$ parameter, which is the mean ratio of dark matter halo ellipticity to the lens galaxy light ellipticity, modulated by $\cos(2\phi_\mathrm{h,g})$, where $\phi_\mathrm{h,g}$ is the misalignment angle between the two. To validate our measurement pipeline and study the impact of systematic effects such as point-spread-function leakage, survey-depth variations, and shear biases on the estimator, we first use mock data from the Millennium Simulation. We demonstrate that the uncalibrated shape catalogue released as part of DR1-Foundation can be used for the $f_\mathrm{h}$ measurement. We present our lens and source selections from the \Euclid data and measure the isotropic and anisotropic galaxy-galaxy lensing signal. We use an elliptical NFW density profile model and Markov chain Monte Carlo sampling to perform a joint Bayesian analysis of the two signals. We obtain the most significant detection of flattening of galaxy-scale dark matter haloes from weak lensing to date, over a broad lens redshift and stellar mass range, with combined values on the aligned ellipticity ratio across all bins of $f_\mathrm{h}=0.145^{+0.015}_{-0.015}$ for early-type lenses and $f_\mathrm{h}=0.100^{+0.051}_{-0.051}$ for late-type lenses, with $1\,\sigma$ uncertainties. This signifies a $9.9\,\sigma$ detection of non-zero $f_\mathrm{h}$ and therefore of non-zero halo ellipticity for early-type galaxies, demonstrating the unprecedented constraining power of the \Euclid weak lensing data.}


\titlerunning{The flattening of galaxy-scale dark matter haloes in Euclid DR1}
\authorrunning{Euclid Collaboration: B. Csizi et al.}
   
\maketitle
    

\section{\label{sc:Intro} Introduction}
According to the standard cosmological model, $\Lambda$CDM, the matter distribution in the Universe is dominated by dark matter, a form of matter with so far only poorly understood properties. Dark matter interacts gravitationally, but not with photons. Both observations, for example, galaxy rotation curves \citep{Rubin1983, Sofue2001}, and numerical simulations \citep[for a review, see e.g.][]{Vogelsberger2020}, indicate that galaxies reside in dark matter haloes, which formed from primordial small-scale density fluctuations via hierarchical mergers. Given their typically triaxial shapes, these haloes appear approximately elliptical in projection on the sky \citep{Dubinski1991, Jing2002, Bailin2005}, with a positive correlation between halo mass and ellipticity \citep{Allgood2006}.

Studying the flattening of these haloes is especially interesting due to the importance of the galaxy-halo connection. This is the relation of properties and the co-evolution between galaxies and their host dark matter haloes, and it is key to understanding the physics of galaxy formation, the impact of environment, and the formation of the large-scale structure in general \citep{Wechsler2018}. Therefore, measuring the dark matter halo ellipticity, $\epsilon_\mathrm{h}$, and its relationship to the orientation and ellipticity of its central galaxy promises to provide further insights into this topic. Additionally, the halo anisotropy traces the alignment of galaxies with the surrounding structure \citep[intrinsic alignments, for a review see e.g.][]{Chisari2025}. This effect can strongly impact weak lensing cosmological analyses and therefore needs to be understood in more detail, requiring precise halo ellipticity and galaxy-halo alignment models.  

Weak gravitational lensing describes the apparent distortion of background sources due to the matter distribution along the line of sight \citep[for a review see, e.g.,][]{Mandelbaum2018review}. Since it is directly sensitive to the gravitational potential via the projected mass distribution, it is a promising method to trace the shapes of dark matter haloes. Aside from weak lensing, which will be discussed in more detail later, there exist a few non-lensing methods to determine the shape of galaxy-scale dark matter haloes. These include using the distribution of satellites around nearby galaxies \citep[e.g.][]{Brainerd2005, Zentner2005, Yang2006, Herle2025}, the determination of the shape of the gravitational potential via the kinematics of stars or globular clusters \citep{Khoperskov2014, Peters2017, Versic2024}, and observations of the spatial distribution of \ion{H}{i} gas \citep{Olling1996, Banerjee2008, Obrien2010}, among others. These methods, however, rely on luminous tracers and are limited to the inner regions of the halo, where such tracers are more easily observable.

While weak lensing cannot determine the ellipticities of individual haloes, it is a powerful tool for obtaining population-level estimates of the anisotropy of galaxy-scale dark matter haloes in large galaxy samples and for probing the outer regions of haloes. Initially proposed by \cite{Natarajan2000}, the azimuthal dependence of the shear signal around lenses with respect to their major axis of light can provide an estimate of the weighted ratio between halo and galaxy light ellipticity. This parameter, typically called $f_\mathrm{h}$, was first measured by \cite{Hoekstra2004}. Since then, multiple studies have put improved constraints on $f_\mathrm{h}$, using different modelling approaches and lens samples \citep{Mandelbaum2006, Parker2007, vanUitert2012, Schrabback2015, vanUitert2017, Georgiou2021, Robison2023}, leading to a detection of anisotropy in the galaxy-galaxy signal up to the $3.8\,\sigma$ level by \cite{Schrabback2021}, with values of $f_\mathrm{h}=0.303^{+0.080}_{-0.079}$ and $f_\mathrm{h}=0.217^{+0.160}_{-0.159}$ for red and blue lens galaxies, respectively.

The parameter $f_\mathrm{h}$, however, does not directly trace the average halo ellipticity itself, but also depends on the ellipticity distribution of the underlying lens population, which is measurable, and the misalignment angle between the observed major axes of the halo and the galaxy, $\Delta\phi_\mathrm{h,g}$. Therefore, the constraints on the halo ellipticity depend on knowledge about the misalignment distribution \citep{Bett2012}, with hydrodynamical simulations indicating average misalignment angles of order $\Delta\phi_\mathrm{h,g}\approx 30^\circ$ for early types \citep{Tenneti2014, Velliscig2015, Chisari2017}, although the value depends substantially on halo mass, galaxy type, and redshift. To break the degeneracy with the misalignment angle, third-order lens-shear-shear correlation function measurements can constrain the average squared halo ellipticity, $\langle\epsilon_\mathrm{h}^2\rangle$ \citep{Simon2012}. This has previously been measured on galaxy clusters by \cite{Liu2025}, and on simulated isolated galaxies by \cite{Adhikari2015}, but remains difficult so far for galaxy-scale lenses due to the low signal-to-noise ratio (S/N).

In this paper, we present in Sect. \ref{sc:Methods} the measurement method with the applied isotropic and anisotropic estimators, the elliptical Navarro--Frenck--White density profile \citep[NFW,][]{Navarro1996, Navarro1997}, and a Bayesian fitting method implemented to obtain estimates for $f_\mathrm{h}$. In Sect. \ref{sc:Data}, we present our lens and source selection from the Euclid DR1 data set. We then validate our measurement and fitting pipeline on lensing catalogues from the Millennium Simulation \citep{Springel2005, Hilbert2009} and show that multiple systematic effects, especially uncalibrated shear biases, do not affect the estimate of $f_\mathrm{h}$. Finally, in Sect. \ref{sc:Results}, we present our results on the flattening of galaxy-scale dark matter haloes using early Euclid DR1 weak lensing data, followed by a discussion in Sect. \ref{sc:Discussion}. 

Throughout this paper, when computing angular diameter distances, we assume a flat $\Lambda$CDM cosmology with \cite{Planck2018} parameters: $\Omega_\mathrm{m}=0.31$, $\Omega_\mathrm{b}=0.05$, $H_0=100\,h$\,km\,s$^{-1}$\,Mpc$^{-1}$, and $h=0.67$.

\section{\label{sc:Methods} Methods}

\subsection{\label{ssc:iso-ggl}Isotropic galaxy-galaxy lensing formalism}

In galaxy-galaxy lensing (GGL), one correlates the positions of foreground lens galaxies with the shapes of background source galaxies. Due to the mass of the lens and the associated gravitational potential, the background ellipticities are stretched with a preferentially tangential alignment with respect to the lens, as a result of gravitational lensing. Measuring the distortion in bins of projected angular separation, $ r$, between lenses and sources yields an azimuthally averaged tangential shear profile, $\gamma_\mathrm{t}(r)$. While this signal is too noisy to be measured on individual galaxy-scale lenses, it can be measured using large statistical ensembles. Given that $\gamma_\mathrm{t}$ is a geometry-dependent estimator, the excess surface mass density,
\begin{equation}
  \Delta\Sigma(r) = \overline{\Sigma}(<r) - \Sigma(r)
  =\gamma_\mathrm{t}(r)\,\Sigma_\mathrm{cr} \, ,
  \label{eq:delta-sigma-def}
\end{equation}
is often used as an alternative observable because it depends only on the projected mass distribution, not on redshift \citep{Miralda-Escude1991}. Here, $\overline{\Sigma}(<r)$ is the mean surface mass density within the projected radius, $r$, $\Sigma(r)$ is the azimuthally averaged surface mass density at radius $r$, and $\Sigma_\mathrm{cr}$ is the critical surface-mass density defined as
\begin{equation}
  \Sigma_\mathrm{cr} = \frac{c^2}{4\pi\,\GN}\frac{1}{D_\mathrm{L}\,\beta}\,.
\end{equation}
Here, $c$ is the speed of light, $\GN$ is the gravitational constant, $D_\mathrm{L}$ is the physical angular diameter distance to the lens, and $\beta$ is the geometric lensing efficiency given by
\begin{equation}
  \beta = \frac{D_\mathrm{LS}}{D_\mathrm{S}}
  \,\mathrm{H}(z_\mathrm{S}-z_\mathrm{L})\, ,
\end{equation}
where $D_\mathrm{S}$ and $D_\mathrm{LS}$ are the angular diameter distances to the source and between lens and source, respectively, $z_\mathrm{S}$ and $z_\mathrm{L}$ are the redshifts of source and lens, and $\mathrm{H}(x)$ is the Heaviside step function. The isotropic, azimuthally averaged galaxy-galaxy lensing signal can be estimated from lensing data according to
\begin{equation}
  \reallywidehat{\Delta\Sigma_\mathrm{iso}(r)}=\frac{\sum_\mathrm{LS}w_\mathrm{S}\Sigma_\mathrm{cr,\,LS}^{-2}
  \left(\epsilon_\mathrm{t,\,S}\,\Sigma_\mathrm{cr,\,LS}\right)}
  {\sum_\mathrm{LS}w_\mathrm{S}\Sigma_\mathrm{cr,\,LS}^{-2}}
  = \frac{\sum_\mathrm{LS}w_\mathrm{S}\,\epsilon_\mathrm{t,\,S}\Sigma_\mathrm{cr,\,LS}^{-1}}
  {\sum_\mathrm{LS}w_\mathrm{S}\Sigma_\mathrm{cr,\,LS}^{-2}}\, .
\label{eq:iso-ggl-estimator}
\end{equation}
Here, $w_\mathrm{S}$ are inverse-variance source lensing weights, which are scaled by $\Sigma_\mathrm{cr,\,LS}^{-2}$, down-weighing sources with low geometric efficiency \citep{Sheldon2004, Miller2013, FenechConti2017}. The sums in the numerator and denominator run over all lens-source pairs in a given bin of $r$.

The parameter $\epsilon_\mathrm{t,\,S}$ in Eq. \eqref{eq:iso-ggl-estimator} is the tangential component of the light ellipticity of the sources, which is an unbiased albeit noisy estimator of the tangential shear, as long as no source galaxies are included that have intrinsic ellipticities with a preferential orientation with respect to the lens position. It can be calculated from the measured ellipticity components, $\epsilon_{1,2}$, following
\begin{align}
  &\epsilon_\mathrm{t} = -\epsilon_1\,\cos(2\theta) -
    \epsilon_2\,\sin(2\theta)\, ;\\
  &\epsilon_\times = +\epsilon_1\,\sin(2\theta) -
    \epsilon_2\,\cos(2\theta)\, ,
\end{align}
where $\theta$ is the source azimuthal angle relative to the lens position. Here, we also define the cross-component ellipticity, $\epsilon_\times$, which is rotated by $45^\circ$ from the tangential component and will be used later when defining the anisotropic galaxy-galaxy lensing estimator.

\subsection{Anisotropic galaxy-galaxy lensing}

The necessary averaging over all galaxies at a distance $r$ from the lens, and therefore over all angles relative to the lens galaxies’ major axes, erases any information on the ellipticity of the dark matter halo. Therefore, an anisotropic GGL estimator is needed to track the signal as a function of azimuthal angle with respect to a reference direction that serves as a proxy of the major axis of the dark matter distribution.

\begin{figure}
  \centering
  \includegraphics[width=1.0\linewidth]{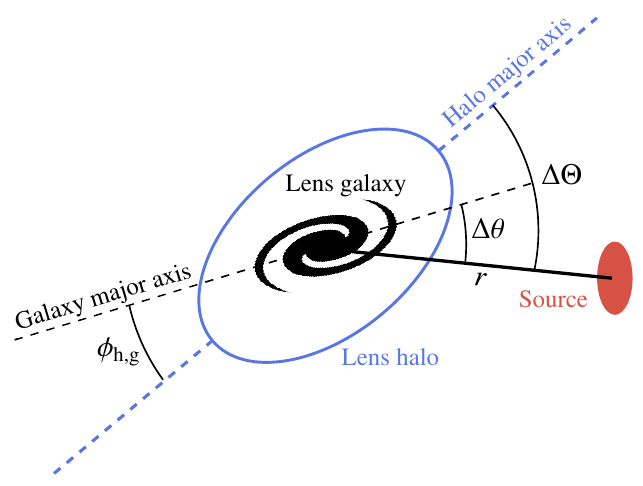}
  \caption{Schematic view of the geometry of the halo shape measurement. Shown are a mock lens galaxy, misaligned with its dark matter halo (blue), a background source at distance $r$ (red), and the major axes of the galaxy and halo. The angles $\Delta\Theta$, $\Delta\theta$, and $\phi_\mathrm{h,g}$ are indicated to visualise the definitions used in the anisotropic GGL measurement.}
\label{fig:schema-halo-shape}
\end{figure}

Following \cite{Natarajan2000}, \cite{Mandelbaum2006}, and \citeauthor{Schrabback2015} (\citeyear{Schrabback2015}; \citetalias{Schrabback2015} hereafter), we define the model for the combined isotropic and anisotropic GGL signal as
\begin{equation}
  \Delta\Sigma_\mathrm{mod}(r,\Delta\theta) =
  \Delta\Sigma_\mathrm{iso}(r)
  \left[
    1+4f_\mathrm{rel}(r)\,\epsilon_\mathrm{h,a}\,\cos(2\Delta\theta)
  \right]\, ,
\label{eq:aniso-model}
\end{equation}
where $\Delta\theta$ is the position angle of the source relative to the major axis of the lens light, $\Delta\Sigma_\mathrm{iso}(r)$ is the isotropic excess surface mass denstiy defined in Sect.~\ref{ssc:iso-ggl}, and 
\begin{equation}
  \epsilon_\mathrm{h,a} = \cos(2\phi_\mathrm{h,g})\,
  |\epsilon_\mathrm{h}|
\end{equation}
is the component of the halo ellipticity that is aligned with the lens ellipticity, which depends on the misalignment angle $\phi_\mathrm{h,g}$ (see Fig. \ref{fig:schema-halo-shape}) and the true projected halo ellipticity $|\epsilon_\mathrm{h}|$. The model is sensitive only to this component of halo ellipticity, since the true orientations of dark matter haloes are unknown. While haloes of central elliptical galaxies have been shown to be mostly aligned with their central galaxies \citep[e.g.,][]{Chisari2017}, a residual misalignment angle remains and cannot be recovered with the isotropic 2-point estimator alone. The parameter $f_\mathrm{rel}(r)$ in Eq.~\eqref{eq:aniso-model} depends on the halo density profile and describes the relative anisotropy of the shear field. We will derive solutions for $f_\mathrm{rel}(r)$ for an elliptical NFW mass distribution in Sect. \ref{sc:ellip-nfw}.

Assuming that halo ellipticity, $|\epsilon_\mathrm{h}|$, and lens ellipticity, $|\epsilon_\mathrm{g}|$, are proportional (see \citealt{vanUitert2012} for a study on alternative scalings between the two ellipticities), we can define
\begin{equation}
  f_\mathrm{h} =
  \left\langle
  \frac{|\epsilon_\mathrm{h,a}|}{|\epsilon_\mathrm{g}|}
  \right\rangle
  =
  \left\langle
  \frac{|\epsilon_\mathrm{h}|}{|\epsilon_\mathrm{g}|}
  \cos(2\phi_\mathrm{h,g})
  \right\rangle \equiv \frac{f(r)}{f_\mathrm{rel}(r)}\, ,
\end{equation}
where $f(r)$ describes the asymmetry of the shear field and depends again on the halo density profile. Under our model, its radial dependence is entirely set by $f_\mathrm{rel}(r)$, such that $f(r)=f_\mathrm{h}\,f_\mathrm{rel}(r)$ and their ratio is thus independent of $r$. This $f_\mathrm{h}$ is the measured ellipticity estimator of the anisotropic GGL model. It assumes that the aligned halo-to-galaxy ellipticity ratio is constant over the fitted radii, which might have limitations discussed later in Sect.~\ref{sc:Discussion}. A larger positive value of $f_\mathrm{h}$ indicates more flattened haloes, tighter galaxy–halo alignment, or both. A value of zero can correspond either to spherical haloes or to random galaxy–halo orientations, while a negative value indicates preferentially perpendicular alignment. Thus, $f_\mathrm{h}$ constrains halo flattening and galaxy–halo alignment only in combination.

Following \cite{Mandelbaum2006}, we define our aniso-tropic GGL estimator as
\begin{equation}
  \reallywidehat{f(r)\,\Delta\Sigma_\mathrm{iso}(r)} =
  \frac{\sum_\mathrm{LS}w_\mathrm{S}\,
  \epsilon_\mathrm{t,\,S}\Sigma_\mathrm{cr,\,LS}^{-1}
  \,|\epsilon_\mathrm{g,\,L}|\,\cos(2\Delta\theta_\mathrm{LS})}
  {4\sum_\mathrm{LS}w_\mathrm{S}\Sigma_\mathrm{cr,\,LS}^{-2}
  \,|\epsilon_\mathrm{g,\,L}|^2\,\cos^2(2\Delta\theta_\mathrm{LS})}\, 
\label{eq:aniso-f-delta-sigma}
\end{equation}
where $\epsilon_\mathrm{g,\,L}$ is the ellipticity of the lens galaxy. However, the estimator by itself carries a spurious signal from cosmic shear caused by large-scale structure in front of the lens, since this coherently distorts both lens and source images, correlating the observed lens orientation with the source ellipticity. Furthermore, remaining anisotropic point-spread function (PSF) residuals can contaminate the signal even more (\citealp{Mandelbaum2006}; \citetalias{Schrabback2015}). These effects can be corrected for by introducing an additional estimator using the cross-component of the shear, which is then subtracted from the estimator in Eq. \eqref{eq:aniso-f-delta-sigma} to obtain the final anisotropic signal as
\begin{equation}
  \reallywidehat{\left[f(r)-f_{45}(r)\right]\,\Delta\Sigma_\mathrm{iso}(r)} = \reallywidehat{f(r)\,\Delta\Sigma_\mathrm{iso}(r)} -
  \reallywidehat{f_{45}(r)\,\Delta\Sigma_\mathrm{iso}(r)} \, ,
\label{eq:aniso-f-f45-delta-sigma}
\end{equation}
with
\begin{equation}
  \reallywidehat{f_{45}(r)\,\Delta\Sigma_\mathrm{iso}(r)} =  -\frac{\sum_\mathrm{LS}w_\mathrm{S}\,
  \epsilon_\mathrm{\times,\,S}\Sigma_\mathrm{cr,\,LS}^{-1}
  \,|\epsilon_\mathrm{g,\,L}|\,\sin(2\Delta\theta_\mathrm{LS})}
  {4\sum_\mathrm{LS}w_\mathrm{S}\Sigma_\mathrm{cr,\,LS}^{-2}
  \,|\epsilon_\mathrm{g,\,L}|^2\,\sin^2(2\Delta\theta_\mathrm{LS})}\, ,
\label{eq:aniso-f45-delta-sigma}
\end{equation}
where $f_{45}(r)=f_\mathrm{h}\,f_\mathrm{45\,rel}(r)$ is defined analogously to $f(r)$ and can also be modelled given a specific halo density profile. The subscript ``45'' denotes the use of the cross-component ellipticity, corresponding to a $45^\circ$ rotation relative to the tangential component. The associated model of this estimator can be derived following the formalism from \cite{Mandelbaum2006} and \cite{vanUitert2017} as
\begin{equation}
  \Delta\Sigma_\mathrm{45,\,mod}(r,\Delta\theta) =
  -4\Delta\Sigma_\mathrm{iso}(r)\,
  f_\mathrm{45,\,rel}(r)\,\epsilon_\mathrm{h,a}\,\cos\left(2\Delta\theta+\frac{\pi}{4}\right)
  \, .
\label{eq:45-aniso-model}
\end{equation}
Aside from this set of estimators, another method to estimate galaxy-scale halo ellipticities has been developed by \cite{Clampitt2016}, based on a method from \cite{Wright2000}. This has been compared to the estimators presented here by \cite{vanUitert2017}, providing similar results. We therefore rely solely on the aforementioned set.

\subsection{\label{sc:ellip-nfw} Elliptical NFW model}

To actually obtain estimates on $f_\mathrm{h}$, a model for $f_\mathrm{rel}(r)$ and $f_\mathrm{45,\,rel}(r)$, as well as for the isotropic signal, is needed. The radial density profile of the dark matter haloes of central galaxies is well modelled by the NFW profile,
\begin{equation}
  \rho(r) = \frac{\rho_\mathrm{s}}{(r/r_\mathrm{s})\,(1+r/r_\mathrm{s})^2}\, ,
\end{equation}
where $\rho_\mathrm{s}$ is a characteristic density and $r_\mathrm{s}$ is the scale radius \citep{Navarro1996, Navarro1997}. These density profiles are also commonly parameterised in terms of $M_\mathrm{200,cr}$ and a concentration parameter $c=r_\mathrm{200,cr}/r_\mathrm{s}$, where $r_\mathrm{200,cr}$ is the radius within which the mean density is 200 times the critical density of the Universe at this redshift, and $M_\mathrm{200,cr}$ is the total mass enclosed within this radius. Typically, these parameters are not treated as independent, but related through a mass-concentration relation. This profile, and the associated model $\Delta\Sigma$ that can be analytically derived from it \citep{Wright2000}, describe only a spherical mass distribution, which cannot model the anisotropy of the lensing signal. One option to introduce ellipticity is via a multipole expansion, where a small multipole perturbation is added to the total surface mass density, according to
\begin{equation}
  \Sigma(r,\Delta\Theta) = \Sigma_0(r) + |\epsilon_\mathrm{h}|\,\Sigma_2(r)\,\cos(2\Delta\Theta) \,,
\end{equation}
where $\Sigma_2(r)=-r \,\diff\Sigma_0(r)/\diff r$ and $\Delta\Theta=\Delta\theta-\phi_\mathrm{h,g}$, since the NFW profile is elliptical along the halo axis rather than the light's major axis, with respect to which $\Delta\theta$ is defined. The angles are visualised schematically in Fig.~\ref{fig:schema-halo-shape}. Here, $\Sigma_0(r)$ is the standard isotropic surface mass density, $\Sigma_\mathrm{iso}$ \citep{Schneider1991, vanUitert2017}. The corresponding deflection potential $\psi$ can then be written as
\begin{equation}
  \psi(r, \Delta\Theta) = \psi_0(r) + |\epsilon_\mathrm{h}|\,
  \psi_2(r)\,\cos(2\Delta\Theta)\, ,
\end{equation}
where
\begin{equation}
  \psi_2(r) = -\frac{2}{r^2}\,\int_0^r r\mathrm{’}^3\,\Sigma_0(r\mathrm{’})\,
  \diff r\mathrm{’} \,
\end{equation}
is the quadrupole of the lensing potential \citep{vanUitert2017}. The corresponding tangential and cross component shear profiles can then be written in terms of $\Delta\Theta$ as
\begin{align}
  &\gamma_\mathrm{t}(r, \Delta\Theta) =
  \gamma_{\mathrm{t}, 0}(r) + |\epsilon_\mathrm{h}|\,
  \gamma_{\mathrm{t},2}(r)\,\cos(2\Delta\Theta)\, ;
  \label{eq:aniso-shear-tangential} \\
  &\gamma_\times(r, \Delta\Theta) = |\epsilon_\mathrm{h}|\,
  \gamma_{\times,2}(r)\,\sin(2\Delta\Theta)\, .
\label{eq:aniso-shear-cross}
\end{align}
Here, $\gamma_{\mathrm{t},0}(r)$ is the azimuthally averaged tangential shear, while $\gamma_{\mathrm{t},2}(r)$ and $\gamma_{\times,2}(r)$ are the radial coefficients of the tangential and cross-shear quadrupoles, respectively. Using trigonometric additive theorems for $\sin(2\Delta\Theta)$ and $\cos(2\Delta\Theta)=\cos(2\Delta\theta-2\phi_\mathrm{h,g})$, these expressions can be rewritten in terms of $\Delta\theta$, which is the angle used in the definition of the anisotropic GGL estimator. With symmetric misalignment distributions, when stacking across many lenses the only non-vanishing terms for the anisotropic part depend on $\cos(2\Delta\Theta)\propto\cos(2\Delta\theta)\,\cos(2\phi_\mathrm{h,g})$ and $\sin(2\Delta\Theta)\propto\sin(2\Delta\theta)\,\cos(2\phi_\mathrm{h,g})$.

\begin{figure}
  \centering
  \includegraphics[width=1.0\linewidth]{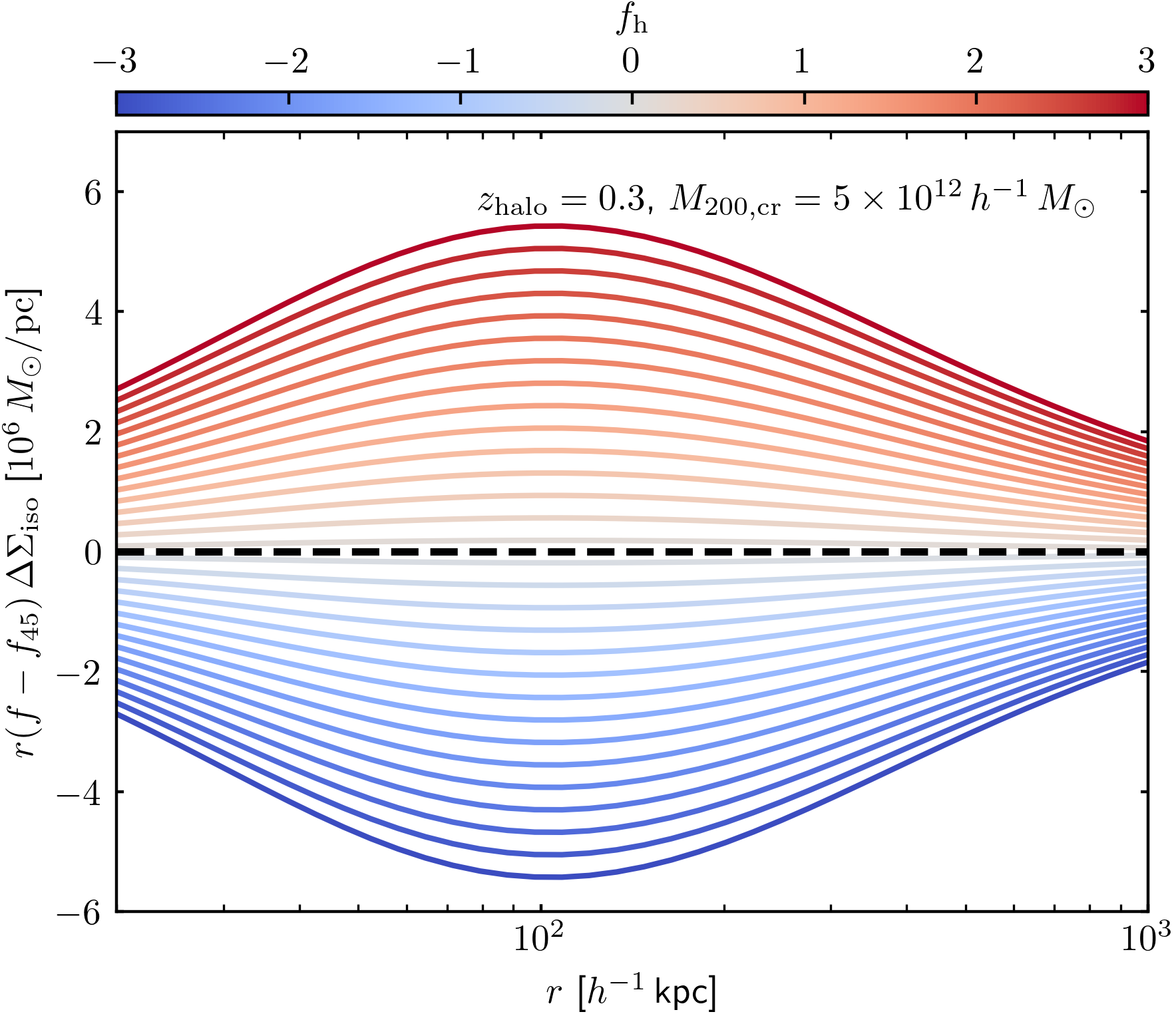}
  \caption{Examples of the modelled anisotropic GGL signal, scaled by $r$. The redshift and mass of the halo are fixed at $z_\mathrm{halo}=0.3$ and $M_\mathrm{200,cr} = 5\times 10^{12}\,h^{-1}M_\odot$. The different colours show the model signal for different values of $f_\mathrm{h}$.}
\label{fig:example-aniso-signal}
\end{figure}

Because we are interested in the surface mass density, we define $\Gamma_{\mathrm{t},2}(r)\equiv\Sigma_\mathrm{cr}\,\gamma_{\mathrm{t},2}(r)$ and $\Gamma_{\times,2}(r)\equiv\Sigma_\mathrm{cr}\,\gamma_{\times,2}(r)$, and $\Gamma_{\mathrm{t},0}(r)\equiv\Sigma_\mathrm{cr}\,\gamma_{\mathrm{t},0}(r)=\Delta\Sigma_\mathrm{0}(r)$, with the latter quality following from Eq.~\eqref{eq:delta-sigma-def}. The quadrupole components can be defined in terms of the deflection potential according to \cite{vanUitert2017} as
\begin{align}
  &\Gamma_{\mathrm{t},2}(r) =
  -\frac{6\psi_2(r),\Sigma_\mathrm{cr}}{r^2} -2\Sigma_0(r) - \Sigma_2(r)\, ; \\
  &\Gamma_{\times,2}(r) = -\frac{6\psi_2(r)\,\Sigma_\mathrm{cr}}{r^2} - 4\Sigma_0(r)\, .
\end{align}
Combining these expressions with the anisotropic lens model from equations Eqs. \eqref{eq:aniso-model} and \eqref{eq:45-aniso-model} and the derivations of the respective shear profiles from Eqs. \eqref{eq:aniso-shear-tangential}--\eqref{eq:aniso-shear-cross}, as well as the definition of the aligned halo ellipticity, $\epsilon_\mathrm{h, a}$, we can directly solve for $f_\mathrm{rel}(r)$ and $f_\mathrm{45,\,rel}(r)$ as
\begin{align}
&f_\mathrm{rel}(r) = \frac{\Gamma_{\mathrm{t},2}(r)}
{4\Delta\Sigma_0(r)}\, ;\\
&f_\mathrm{45,\,rel}(r) = -\frac{\Gamma_{\times,2}(r)}
{4\Delta\Sigma_0(r)}\, .
\end{align}
Joint modelling of the isotropic and anisotropic components then solely requires solving the equation for the quadrupole moment of the lensing potential, which can be done numerically. We show in Fig. \ref{fig:example-aniso-signal} examples of the anisotropic galaxy-galaxy lensing signal from this model for different values of $f_\mathrm{h}$ at fixed halo redshift and mass.

\subsection{Estimation of $f_\mathrm{h}$}

Given a model for $f_\mathrm{rel}(r)$ and $f_\mathrm{45, \,rel}(r)$, a measurement of $f_\mathrm{h}$ requires calculating the ratio of the anisotropic and isotropic estimators given in Eqs. \eqref{eq:iso-ggl-estimator} and \eqref{eq:aniso-f-f45-delta-sigma}, divided by $f_\mathrm{rel}(r)-f_\mathrm{45,\,rel}(r)$. This is not trivial, however, because noise in both estimators would bias the estimate. Previous studies on halo flattening have used a frequentist approach to address this issue, assuming that both the numerator and denominator of this ratio are Gaussian random variables (\citealp{Mandelbaum2006}; \citetalias{Schrabback2015}; \citealp{Georgiou2021, Schrabback2021}). The values for $f_\mathrm{rel}(r)$ and $f_\mathrm{45,\,rel}(r)$ were thereby obtained from interpolation between tabulated values computed numerically for different profiles by \cite{Mandelbaum2006}\footnote{With a sign correction for $f_\mathrm{45,\,rel}(r)$ noted in \citetalias{Schrabback2015}.}.

In this work, we choose a different approach. Given that we have the expressions for these parameters derived directly from the elliptical NFW profile, we can fit both signals jointly in a fully Bayesian manner, without relying on tabulated values. For this, we employ Markov chain Monte Carlo (MCMC) sampling of the free parameters of the elliptical NFW model presented in the previous section. In principle, the model is fully described by the halo mass, $M_\mathrm{200,cr}$, a concentration, $c$, and the target $f_\mathrm{h}$ parameter. $M_\mathrm{200,cr}$ and $c$ are not independent, but show a relation dependent on cosmology and redshift. Throughout this work, we assume a \cite{Diemer2019} $M$–$c$ relation. Using this, our parameter vector reduces to $\boldsymbol{\vartheta}=(M_\mathrm{200,cr}, f_\mathrm{h})$.

To estimate the posterior distribution of the model parameters, we combine the isotropic and anisotropic GGL measurements into a joint data vector $\boldsymbol{d}=(\reallywidehat{\Delta\Sigma_{\mathrm{iso}}}, \reallywidehat{\Delta\Sigma_{\mathrm{aniso}}})$. We account for correlations between the isotropic and anisotropic measurements using the full covariance matrix $\boldsymbol{\mathcal{C}}$, since the quantities are not independent. We estimate the covariance from $N_{\rm JK}$ jackknife realisations, where $N_{\rm JK}$ is the number of sky patches. Each realisation omits one patch and recomputes all estimators from the remaining data. The choice of sky patches is discussed in Sects.~\ref{sc:Validation} and \ref{sc:Results}. The covariance is then given by
\begin{equation}
  \boldsymbol{\mathcal{C}} =
  \frac{N_{\rm JK}-1}{N_{\rm JK}}
  \sum_{k=1}^{N_{\rm JK}}
  \left(\boldsymbol{d}^{(k)}-\overline{\boldsymbol{d}}\right)
  \left(\boldsymbol{d}^{(k)}-\overline{\boldsymbol{d}}\right)^{\sf T} \, ,
\end{equation}
with $\overline{\boldsymbol{d}} = N_{\rm JK}^{-1}\sum_k\boldsymbol{d}^{(k)}$, where $\boldsymbol{d}^{(k)}=(\widehat{\Delta\Sigma}^{(k)}_{\mathrm{iso}}, \widehat{\Delta\Sigma}^{(k)}_{\mathrm{aniso}})$ is the joint data vector of isotropic and anisotropic signals for the respective realisation. We define the generalised $\chi^2$ as
\begin{equation}
  \chi^2(\boldsymbol{\vartheta}) =
  \left[\boldsymbol{d}-\boldsymbol{m}_\mathrm{NFW}
  (\boldsymbol{\vartheta})\right]^{\mathsf T}
  \boldsymbol{\mathcal{C}}^{-1}
  \left[\boldsymbol{d}-\boldsymbol{m}_\mathrm{NFW}(\boldsymbol{\vartheta})\right] \, .
\end{equation}
Here, $\boldsymbol{m}_\mathrm{NFW}(\boldsymbol{\vartheta})=(\Delta\Sigma_{\mathrm{iso}}^{\mathrm{mod}}, \Delta\Sigma_{\mathrm{aniso}}^{\mathrm{mod}})$ is the elliptical NFW model for a given set of model parameters $\boldsymbol{\vartheta}=(M_\mathrm{200,cr}, f_\mathrm{h})$. Assuming a multivariate Gaussian likelihood, we define the log-likelihood as
\begin{equation}
  \ln\mathcal{L}(\boldsymbol{\vartheta}) =
  -\frac{1}{2}
  \left[
    \chi^2(\boldsymbol{\vartheta})
    + \ln\det\boldsymbol{\mathcal{C}}
    + N_{\mathrm{d}}\ln(2\pi)
  \right] \, ,
\end{equation}
where $N_{\mathrm{d}}$ is the total number of fitted data points. We employ flat priors $p(\log_{10} [M_{\mathrm{200,cr}}\,h^{-1}\,M_\odot^{-1}])=\mathcal{U}(10,14)$ and $p(f_{\mathrm{h}})=\mathcal{U}(-10,10)$. The posterior \mbox{$p(\boldsymbol{\vartheta}\mid\boldsymbol{d})$} is sampled using the \texttt{emcee} package \citep{ForemanMackey2013} with 16 walkers and \num{10000} steps, which is sufficent for the chain to converge. The parameter estimates and uncertainties are inferred as the means and the 16th and 84th percentiles from the resulting marginalised posterior distributions.

\section{\label{sc:Data} Data}

\subsection{Euclid DR1-Foundation}

The data set used to estimate halo shapes in this work is based on \cite{DR1cite}, which is described in detail in \cite{DR1-TP001}. The lens and source positions and shapes are taken from the MER catalogue \citep{DR1-TP009}, based on \texttt{SourceXtractor++} \citep[hereafter also \texttt{SE++},][]{Bertin2020}, and photometric redshifts, rest-frame colours and stellar mass estimates from the PHZ and physical property catalogues \citep{DR1-TP011, DR1-TP012}. The DR1 area covers approximately 1900\,deg$^2$ of extragalactic sky, divided into tiles of size around $\sim 0.25$\,deg$^2$ in both the southern and northern hemisphere, at unprecedented depth and resolution for such an area. In the following subsections, we describe the cuts and selections for both the lens and source samples. We restrict our sample to  only tiles where all required data products are available and valid, and reject tiles close to the Large Magellanic Cloud (LMC) due to strongly increased stellar contamination.

\subsection{Lens sample selection}

The sample of galaxy-scale lenses for which we estimate dark matter halo shapes must be carefully selected, mainly to mitigate contamination from satellites. The standard method applied in this work relies on the assumption that the lens galaxies reside in the centres of their massive dark matter host haloes, which is not the case for satellite galaxies living in sub-haloes due to hierarchical structure formation. For them, the generally misaligned mass distribution of the larger host halo enhances the isotropic signal while diluting the aligned quadrupole, thereby biasing the inferred halo ellipticity low.

From the raw MER catalogue, we first apply the same overall selections as for the target \Euclid positions sample of the future galaxy clustering analysis, including cuts on various flags and a flux S/N cut at 5. Additionally, we restrict our lens sample to the well-constrained ellipticity range $0.05\leq \epsilon_\mathrm{g} \leq 0.95$, matching the approach from \citetalias{Schrabback2015}. We furthermore impose a VIS-band \citep{EuclidSkyVIS} magnitude cut at $\IE\leq 22.0$ for the lenses, to restrict the number of satellites in the sample and assure high-quality photometry with accurate stellar mass estimates and well-resolved lens ellipticities (see Appendix \ref{apdx:mass-quality} for an analysis of the quality of stellar mass estimates for our given lens selection). Then we split our lens sample into three equispaced redshift bins, covering the range of $0.2\leq z_\mathrm{L}\leq 0.8$. We further sub-divide these lens bins by stellar mass, into equispaced bins in the range $9.5\leq \log_{10}(M_*/M_\odot)\leq 11.5$. Finally, within each redshift bin, we separate red and blue galaxies using a cut in rest-frame $u-r$ colour (see Appendix~\ref{apdx:lens-mass-colour-plot} for the details and a plot of the colour-stellar mass distributions). We summarise all selections applied to our final lens catalogues in Appendix \ref{apdx:lens-source-selection}. As the DR1 data is split between north and south \citep{DR1-TP027}, with different external ground-based observations being used for photometry and hence for redshift and physical property measurements, potentially different colour distributions could arise. We therefore compare the $u-r$ distribution between the two also in Appendix~\ref{apdx:lens-mass-colour-plot}, where we observe that they agree well.

Some previous studies have relied on luminous red galaxies only or applied very conservative cuts on magnitude and distance to nearest neighbours \citep[e.g.][]{Georgiou2021, Robison2023} for the lens sample, to further restrict the contamination by satellites. Here, we do not perform such strict cuts, but instead rely on the constraints on the satellite fraction from halo occupation distribution (HOD) model fitting \citep[e.g.][]{Peacock2000, Berlind2002, Zheng2005} from other surveys. Recent results from DES Y3 data by \cite{Zacharegkas2026} show satellite fractions between 5\% and 30\%, strongly dependent on lens redshift. This analysis, however, used a magnitude cut of $i<23.0$, which we further restrict to reduce satellite contamination, as mentioned above. Therefore, the DES Y3 estimates should be considered as upper bounds for this work, with satellite fractions significantly lower in most bins, especially at higher redshifts and higher stellar masses. In the future, HOD models will also be directly fitted to the \Euclid lensing profiles given the same lens bins, which will allow a more robust bin selection.

In addition to the real lens data, we use the VMPZ-ID effective coverage masks and random-position catalogues to create random lens catalogues, which we then use for boost-factor estimation and correction. We describe this in more detail in Sec.~\ref{sc:res-randoms-boost}. 

\subsection{Background source sample selection}

For the \Euclid cosmology results, the weak lensing source sample will be based on the two different shape measurement methods, \textsc{LensMC} \citep{EP-Congedo} and \textsc{MetaCal} \citep{Huff2017, Sheldon2017}. Since these have not yet been fully calibrated, we here rely on the \texttt{SE++} morphology measurements, which are available as part of the MER catalogues \citep{DR1-TP009}. \texttt{SE++} has already been successfully applied to \Euclid weak lensing data by \cite{Schrabback25}. Currently, no shear calibration exists for SE++ shapes, meaning residual additive and multiplicative biases remain imprinted on the galaxy shapes. Also, the \texttt{SE++} measurements use a simpler PSF model than the \textsc{LensMC} and \textsc{MetaCal} analyses. However, we deem these issues irrelevant to this paper, as the anisotropic GGL signal is largely insensitive to such systematic effects at the S/N we can reach, and this paper does not aim to measure accurate halo masses with the isotropic GGL signal. We validate the impact of residual multiplicative shear biases and PSF leakage on the halo shape in simulations in Sects. \ref{sc:impact-sim-psf}--\ref{sc:impact-sim-biases}, showing that they are indeed not an issue. However, we stress that most other weak lensing science applications are affected by these issues and should therefore wait for the release of the calibrated \textsc{LensMC} and \textsc{MetaCal} catalogues.

\begin{figure*}
    \centering
    \includegraphics[width=1.0\linewidth]{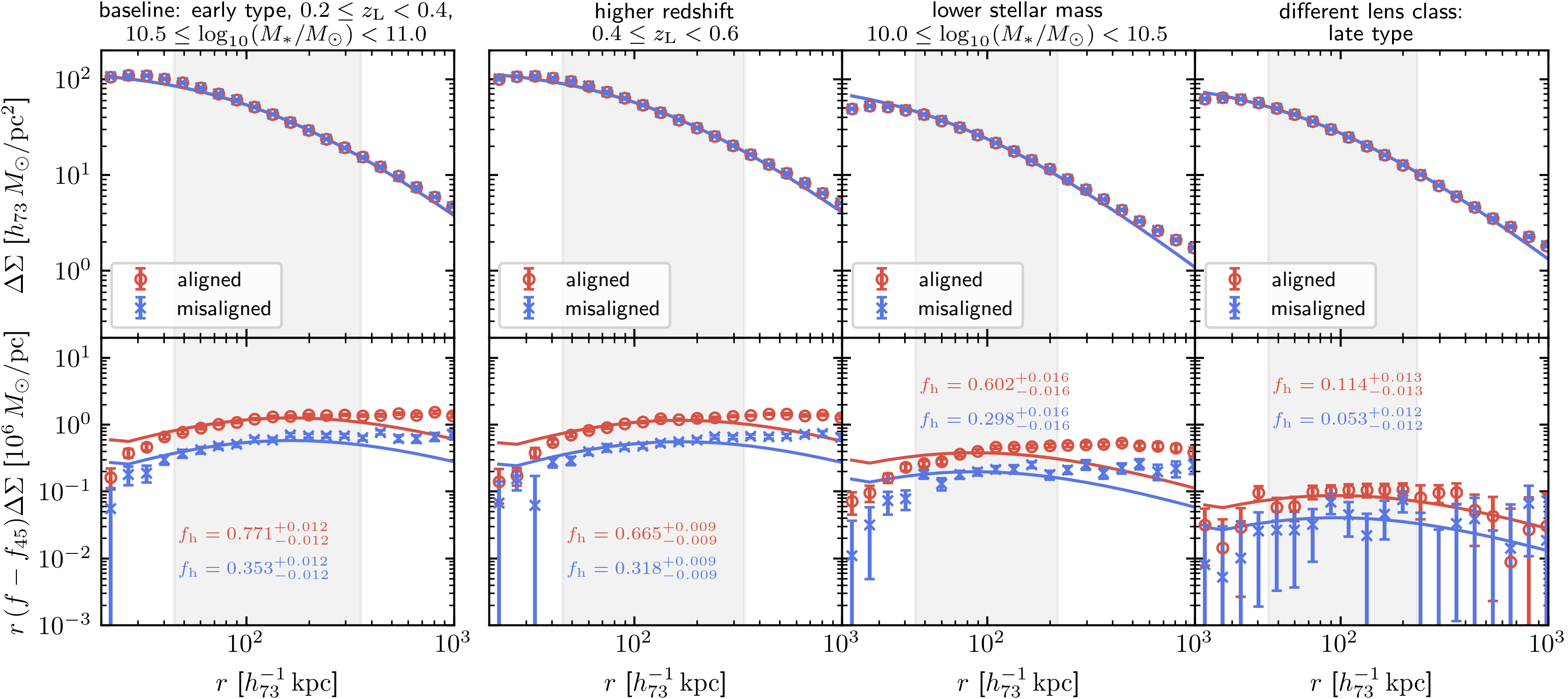}
    \caption{Examples of isotropic and anisotropic GGL measurements on the Millennium Simulation for different lens bins. \emph{Top row}: isotropic signals with best-fit NFW model as the solid line. \emph{Bottom row}: matching anisotropic measurements with corresponding best-fit model. 
    The first column shows a baseline plot for an early-type lens sample with redshifts $0.2\leq z_\mathrm{L}<0.4$ and stellar masses in the range $10.5\leq \log_{10}(M_*/M_\odot) < 11.0$, both for aligned and misaligned lenses. The other columns depict the measurements on lens samples that differ with respect to the baseline either by redshift, stellar mass, or galaxy type. Each plot shows data points and best-fit elliptical NFW models, as well as the best-fit values for $f_\mathrm{h}$. }
    \label{fig:examples-millennium-fits}
\end{figure*}

For sources, we select galaxies in the redshift range $0.2\leq z_\mathrm{S} \leq 2.5$, and apply similar cuts on the photo-$z$ accuracy and various different flags as targeted for the main \Euclid shear catalogues. Additionally, we cut our source sample on the SE++ measured size, using $\ang{;;0.01} \leq \texttt{SERSIC\_VIS\_RADIUS} \leq \ang{;;5.0}$. We then make a background selection for each lens bin by choosing all galaxies with photo-$z$ point estimates $z_\mathrm{S} \geq z_\mathrm{L}^\mathrm{max} + 0.1$, where $z_\mathrm{L}^\mathrm{max}$ is the upper boundary in redshift for a respective lens bin. Furthermore, we impose a magnitude limit on the source sample at $\IE \leq 25.5$. We list all applied cuts in Appendix \ref{apdx:lens-source-selection} and show validation plots of the source properties across the Euclid DR1 footprint in Appendix~\ref{apdx:source-footprint}.

We also do not apply an external calibration of the source redshift distribution. Uncertainties in the source redshifts enter the GGL estimators through the estimated lensing efficiency, $\Sigma_{\mathrm{cr}}^{-1}$. Provided that these uncertainties are not correlated with the azimuthal position of a source relative to the lens major axis, they rescale the isotropic and anisotropic lensing signals by the same effective factor within each lens bin, which is therefore equivalent to a multiplicative shear calibration uncertainty. This can shift the inferred halo mass through the normalisation of the isotropic signal, but has little effect on $f_\mathrm{h}$. A calibrated source $n(z)$ would consequently be required for unbiased halo-mass measurements, but is not required at the precision of the halo-shape measurement presented here. We still test the impact of photometric redshifts on the estimator in Sect.~\ref{sc:impact-photo-zs}.

\section{\label{sc:Validation} Validation on simulations}

\subsection{Millennium Simulation}

To validate our measurement pipeline and test the impact of multiple sources of systematic bias, we need a high-resolution $N$-body simulation with lens shapes and lensing maps. While the \Euclid Flagship simulation does, in principle, provide this, we are interested in small scales below the angular resolution limit of the Flagship lensing maps, which is $\Delta_\theta\approx \ang{;0.43}$ \citep{EuclidSkyFlagship}. Instead, we use the Millennium Simulation \citep{Springel2005} with ray-traced lensing data from \cite{Hilbert2009} and lens shapes from \cite{Joachimi2013a, Joachimi2013b}. Therein, the semi-analytic GALFORM model \citep{Bower2006} is used to populate haloes, where early- and late-type galaxies are separated based on their rest-frame $K$-band bulge-to-total luminosity ratio. The intrinsic shapes are then obtained for early types by projecting the ellipsoid defined by the host-halo inertia tensor, whereas late types are modelled as thick discs perpendicular to the halo angular-momentum vector. Their misalignment distributions are also different, with a Gaussian scatter of $35^\circ$ applied to early types and the spin--disc misalignment distribution from \citet{Bett2012} to late types. This simulation set has been shown to be useful for testing weak lensing halo shape measurements in the analysis of \citetalias{Schrabback2015}. Different to our analysis on the actual \Euclid data, we assume the input cosmology of the Millennium Simulation here: $\Omega_\mathrm{m}=0.25$, $\Omega_\Lambda=0.75$, $H_0=73\,h_{73}$\,km\,s$^{-1}$\,Mpc$^{-1}$, with $h_{73}=1$.

\subsection{Pipeline run and $f_\mathrm{h}$ estimates}

We first run our custom measurement and model-fitting pipeline on a set of predefined lens samples, identical to those in \citetalias{Schrabback2015}. These include two redshift bins at $0.2\leq z_\mathrm{L}<0.4$ and $0.4\leq z_\mathrm{L}< 0.6$, both with either early or late type galaxies, and multiple stellar mass bins in the range $9.5\leq \log_{10}(M_*/M_\odot)\leq 11.5$. Additionally, all lens bins are available with and without lens-halo misalignment and with and without additional foreground cosmic shear. We refer to \citetalias{Schrabback2015} and \cite{Joachimi2013a, Joachimi2013b} for a detailed description of the lens catalogue creation. We also match the radial binning, using 25 logarithmically spaced bins from 20\,$h_{73}^{-1}$kpc to 1200\,$h_{73}^{-1}$kpc. 

The available data set includes around 1024 tiles of $1\,$deg$^2$ size, with the lens catalogue tiles being slightly smaller to alleviate edge effects. We measure the isotropic and anisotropic signals on a per-tile basis, and then use jackknife resampling to obtain the mean signal and the covariance, used for the inference and as an estimate of the error bars, using the available tiling as our individual sky patches. We repeat this over all lens bins, and then fit an elliptical NFW profile following the description in Sect. \ref{sc:ellip-nfw}. To define a fit range, we use the same procedure as \citetalias{Schrabback2015} for comparability: first only the isotropic signal is fitted using a fixed range from 45\,$h_{73}^{-1}$kpc to 100\,$h_{73}^{-1}$kpc to constrain $r_\mathrm{200,cr}$, then a joint elliptical NFW model fit of isotropic and anisotropic GGL signal is performed over the range 45\,$h_{73}^{-1}\mathrm{kpc} \leq r\leq r_\mathrm{200,cr}$. We chose this range to exclude small scales affected by baryons and source-detection anisotropies, and scales beyond $r_\mathrm{200,cr}$, where two-halo contributions become important. 

In Fig. \ref{fig:examples-millennium-fits}, we show the measured profiles for a few example lens bins. A decrease in lens mass or the introduction of misalignment between lens shape and halo shape reduces the anisotropic signal, leading to lower $f_\mathrm{h}$. Additionally, late-type lenses also exhibit much lower $f_\mathrm{h}$, indicating either strong misalignment or a larger difference between lens light and dark matter halo ellipticity. Overall, we obtain values of $f_\mathrm{h}$ similar to those presented in \citetalias{Schrabback2015} for identical samples. Differences are expected due to different fitting approaches and varying assumptions on the $M$--$c$ relation (\citealt{Duffy2008} vs. \citealt{Diemer2019}). To assess the impact of the latter, we compared different relations on the Millennium results, as shown in Appendix \ref{apdx:m-c-relation-comp}. While this could have a slight impact on the estimated $f_\mathrm{h}$, it is not at a level that will be significant for the actual noisy data. At radii exceeding $r_\mathrm{200,cr}$, the deviation from a single NFW profile is apparent, which is expected due to the two-halo term. This underlines the importance of excluding these scales for the single NFW fit. Overall, these results highlight the pipeline's functionality and the equivalence of the Bayesian fitting method with the previously used frequentist procedure.

\subsection{\label{sc:impact-sim-psf} Impact of PSF leakage}

Aside from a general pipeline validation, the simulations can also be used to check the impact of several systematic effects on the estimator and the derived $f_\mathrm{h}$. One such systematic bias in galaxy shapes can arise from leakage of PSF ellipticity into the galaxy source and lens ellipticities, due to imperfect PSF knowledge or limitations in correcting PSF effects in the galaxy shape measurement. The PSF is generally dependent on the field-of-view (FoV) position, also in the case of \Euclid (e.g. \citealt{Q1-TP002,EU-Anselmi}; Euclid Collaboration: Duncan et al., in prep.), which could lead to coherent PSF ellipticity patterns imprinted onto lens and source galaxy shapes in case of incomplete removal. This should not affect the isotropic signal due to the azimuthal average, but could lead to deviations in the anisotropic estimator. While the $f_{45}$-correction is intended to account for this, we check how reliably it works for different amounts of PSF leakage. 

\begin{figure}
    \centering
    \includegraphics[width=1.0\linewidth]{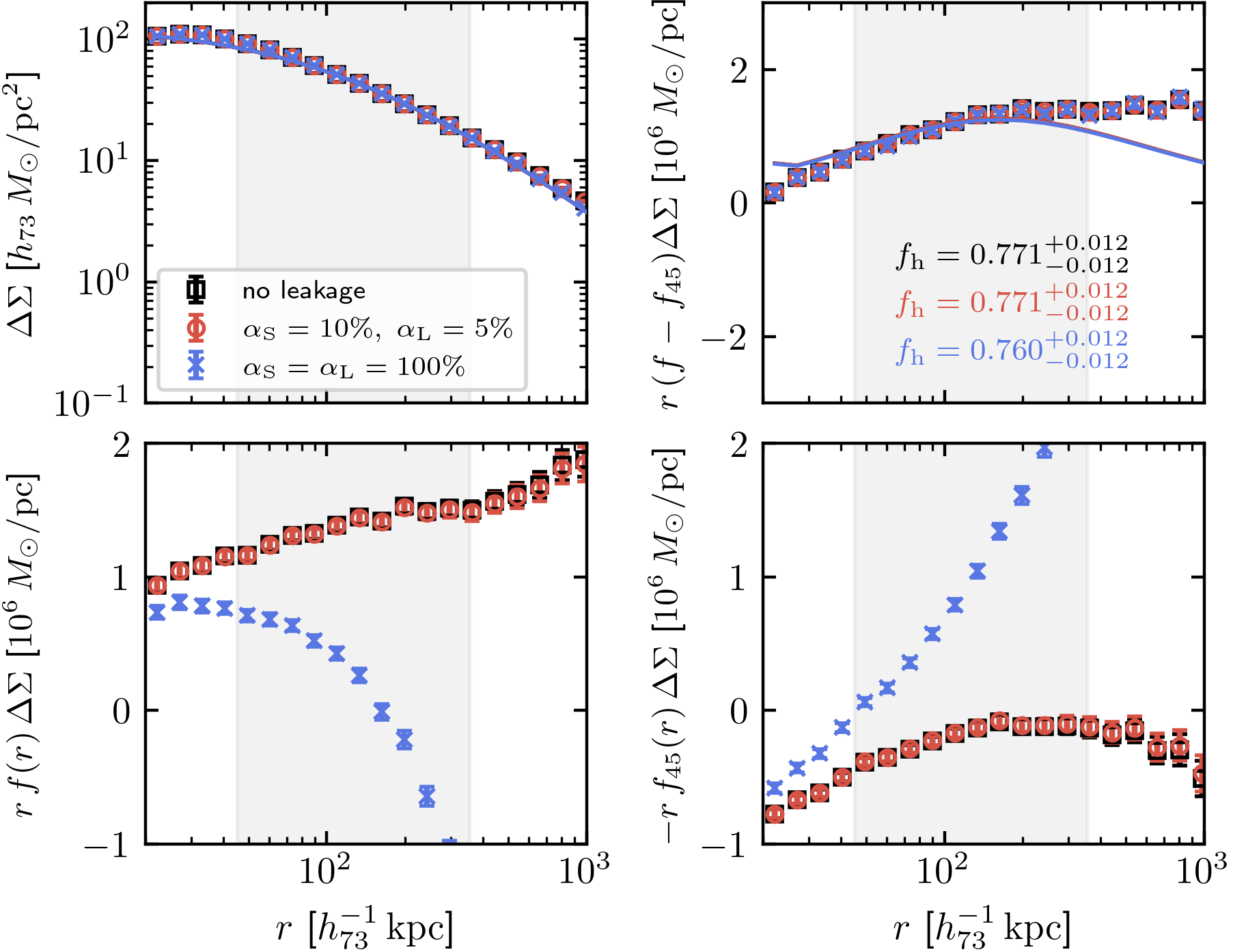}
    \caption{Visualisation of the impact of PSF leakage into the isotropic and anisotropic GGL estimators. \emph{Upper row}: Overall isotropic and anisotropic GGL signal. \emph{Lower row}: Contributions from $f(r)\,\Delta\Sigma_\mathrm{iso}$ and $-f_{45}(r)\,\Delta\Sigma_\mathrm{iso}$. The black squares represent the original measurement without any coherent PSF leakage, while the red circles and blue crosses display the cases with added $\alpha=10\,\% \;(5\,\%)$ for sources (lenses), and the extreme case of full leakage of the PSF into the source and lens shapes, respectively.}
    \label{fig:impact-psf-leakage}
\end{figure}

To do so, we mimic a \Euclid-like FoV and PSF model. We therefore use a PSF library (Euclid Collaboration: Csizi et al., in prep.) and derive mean PSF ellipticities $\epsilon_{1,2}^\mathrm{PSF}$ as a function of FoV position, to then apply this PSF model to each tile of the Millennium Simulation, using either $\alpha=10\,\%$ (5\,\%) leakage for sources (lenses) or full leakage of the entire PSF ellipticity ($\alpha=100\,\%$) onto the galaxy shapes. While the latter is not a reasonable expectation, it is intended to capture the impact of this systematic and the power of the $f_{45}$-correction. In Fig. \ref{fig:impact-psf-leakage}, we show the isotropic and anisotropic GGL measurements for these tests on the same baseline lens bin as for the pipeline validation (early-types, $0.2\leq z_\mathrm{L} < 0.4$, $10.5\leq\log_{10}(M_*/M_\odot)<11.0$), including the best-fit $f_\mathrm{h}$ and the individual contributions of $f(r)\,\Delta\Sigma_\mathrm{iso}$ and $-f_{45}(r)\,\Delta\Sigma_\mathrm{iso}$. The $f_{45}$-correction accounts for the decrease in the nominal anisotropic signal, even in the case of catastrophic maximum leakage of the PSF ellipticity. With just $\alpha\sim10\,\%$ ($5\,\%$), the effect is only weakly apparent at large scales. Overall, all three examples yield almost identical estimates of $f_\mathrm{h}$, agreeing within the error bars even with full leakage. We thus conclude that residual PSF anisotropy leaking into the galaxy shape estimates can be neglected for this work.

\begin{figure*}
    \centering
    \includegraphics[width=1.0\linewidth]{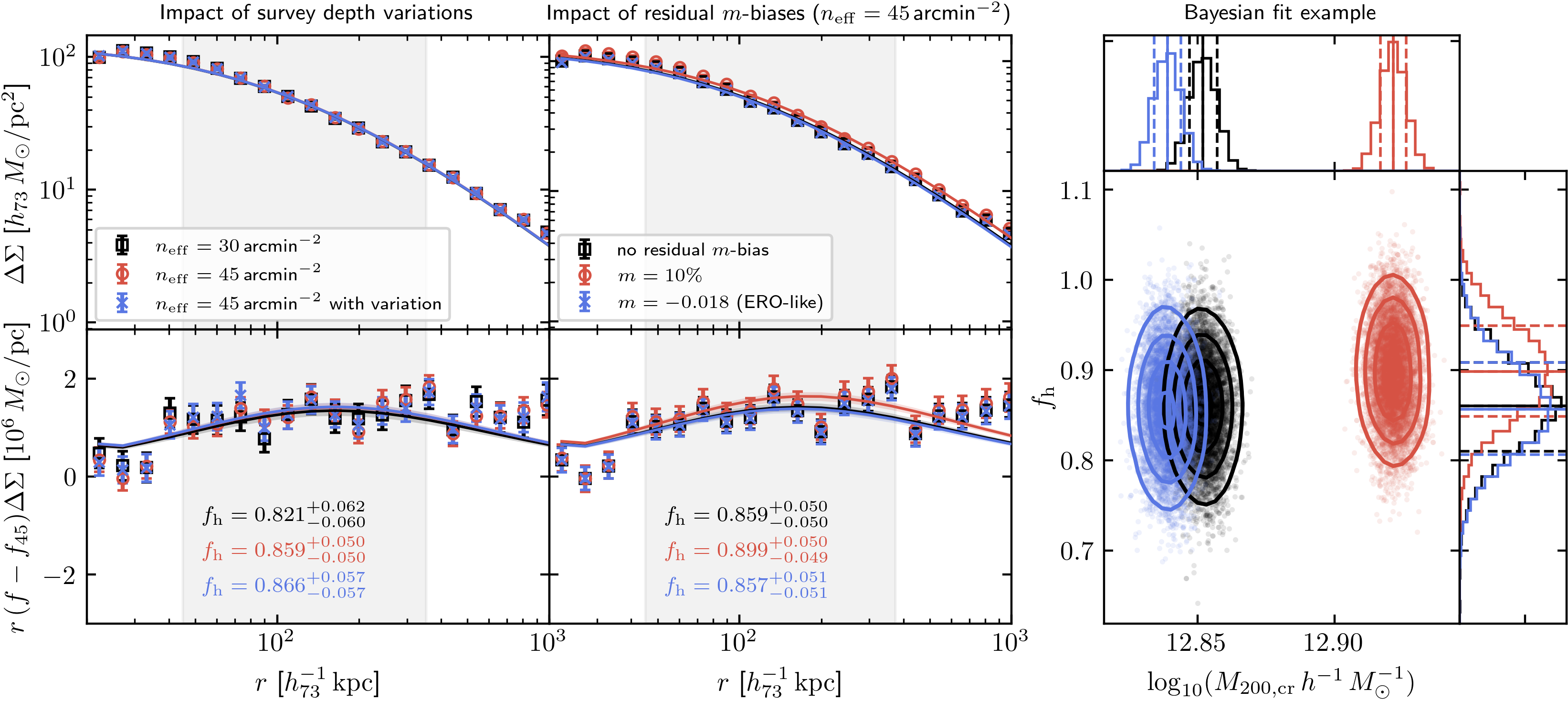}
    \caption{Impact of variation in survey depth and residual multiplicative shear biases on the halo shape estimator using the Millennium Simulation. \emph{Left column}: results for different effective source number densities, \emph{Middle column}: impact of residual multiplicative shear biases, \emph{right column}: full posterior distributions of $M_\mathrm{200,cr}$ and $f_\mathrm{h}$ for all three cases of the residual shear bias impact test. The shaded bands around the best-fit model lines show the fit's $1\,\sigma$ uncertainty bands.}
    \label{fig:impact-survey-depth-m-bias}
\end{figure*}

\subsection{\label{sc:impact-sim-depth} Impact of variation in survey depth}

Additionally, we can check how variations in the depth of the survey, which exist in the DR1 data due to, for example, chip gaps, the dither pattern, invalid data, or the applied magnitude cut for the source sample, can influence the estimate of $f_\mathrm{h}$. The baseline effective source number density of the Millennium Simulation is $n_\mathrm{eff}\approx 49\,$arcmin$^{-2}$, which is beyond the depth of the Euclid Wide Survey, which is expected to be around $20$--$30\,$arcmin$^{-2}$ \citep{Laureijs11, Massey2013, Scaramella-EP1, EuclidSkyOverview}, but which will be higher when including fainter sources beyond $\IE=24.5$ (see Sect. \ref{sc:res-bins-dr1}, and also \citealt{Schrabback25, Congedo26}; Euclid Collaboration: Kleinebreil et al., in prep.).

We simulate different number densities by selecting a random subset of sources in the Millennium data (as our galaxy catalogues do not contain magnitudes or luminosities), then re-run the halo shape measurement. Additionally, we add shape noise of size $\sigma_\epsilon=0.26$ per ellipticity component to the Millennium shape catalogues, which is in line with expectations for \Euclid at brighter magnitudes (see e.g. figure A3 in \citealt{Schrabback2018}). We then perform the measurement for three cases: once with the standard DR1-like number density of $30\,$arcmin$^{-2}$, then with a number density of $45\,$arcmin$^{-2}$ (which corresponds to the approximate number density when using sources up to 1 magnitude deeper), and finally simulating varying survey depth between $30\,$arcmin$^{-2}$ and $45\,$arcmin$^{-2}$, by varying it randomly per tile. We show the results in the left panels of Fig. \ref{fig:impact-survey-depth-m-bias}. It is apparent that a variation in the number density does not significantly impact the halo shape estimator, since the best-fit values for $f_\mathrm{h}$ are in agreement within $1\,\sigma$, with for example $f_\mathrm{h}=0.821^{+0.062}_{-0.060}$ and $f_\mathrm{h}=0.859^{+0.050}_{-0.050}$ for the two simulation runs with number densities of $30\,$arcmin$^{-2}$ and $45\,$arcmin$^{-2}$, respectively. Additional sources increase the significance of the measurement, but are not necessary for a significant detection of halo ellipticity. We thus conclude that the variation in survey depth across the DR1 area, as well as the applied magnitude cut for the source sample, do not notably influence our results.

\subsection{\label{sc:impact-sim-biases} Impact of residual shear biases}

Finally, we also check for the effects of residual multiplicative shear biases on the estimator. While accurate shear calibration is paramount for cosmological results, we expect shear-calibration uncertainties to largely cancel in halo shape measurements, which are derived from the ratio of anisotropic to isotropic shear signals. To test this, we apply a multiplicative shear bias to the source shapes in the Millennium Simulation, again for two different cases: an extreme $m=10\,\%$ bias, and a more realistic bias matching the derived \textsc{LensMC} value from image simulations for the \Euclid Early Release Observations (ERO) cluster weak lensing analysis \citep{Schrabback25}. We show the results in the second column of Fig. \ref{fig:impact-survey-depth-m-bias}. Additionally, we also show in the right panel the full posterior distributions of the two fit parameters ($M_\mathrm{200,cr}$, $f_\mathrm{h}$) for all three cases. 

Confirming our expectation, we find that the estimates for the aligned ratio of halo and lens ellipticity, $f_\mathrm{h}$, are in excellent agreement for all three cases. Even in the case of extreme uncalibrated biases of order $10\,\%$, the best-fit value for $f_\mathrm{h}$ shifts only slightly. As one would expect, we observe a shift in the isotropic GGL signal, which biases inferred halo masses. The estimate of $f_\mathrm{h}$, however, remains unbiased, thanks to its dependence on the ratio of the anisotropic and the isotropic signals, even though we perform a joint fit. This is clearly illustrated by the rightmost column with the full posterior distributions of the Bayesian fit for the $m$-bias test, where a significant shift in best-fit $M_\mathrm{200,cr}$ halo mass can be observed, however, we treat this as a nuisance parameter here. At the same time, the aligned ellipticity ratio is almost unaffected. Therefore, we argue that even an uncalibrated shear catalogue is viable for this halo shape analysis, which is why the \texttt{SE++} shapes can be used for this specific analysis.

\subsection{\label{sc:impact-photo-zs} Impact of photometric redshifts}

As a final check, we test how uncalibrated photometric redshifts can affect our halo shape estimator. We do this by using the Flagship catalogue's photo-$z$ measurements, which have been obtained with a DR1-like pipeline. From the true redshifts and the photo-$z$s, we calculate the distribution of $\delta_z=(z_\mathrm{phot}-z_\mathrm{true})/(1+z_\mathrm{true})$ for lenses and sources separately, and then randomly draw a $\delta_z$ for each lens and source galaxy in the Millennium Simulation, to mimic the effect of photo-$z$ scatter. We then re-run the halo shape measurement on this modified catalogue. We again find that the estimates for $f_\mathrm{h}$ agree well within the error bars, which we show in Appendix \ref{apdx:photo-z-impact}. This confirms our expectations that the point estimate photo-$z$s available as part of DR1 can be used for this analysis.

\section{\label{sc:Results} Results from Euclid DR1 data}

\subsection{\label{sc:res-randoms-boost} Boost correction and scale cuts}

The isotropic galaxy-galaxy lensing signal is affected by contamination of the source sample by galaxies that are physically associated with the lens, which leads to a dilution of the lensing signal. To correct for this effect, the so-called boost factor is computed, 
\begin{equation}
    B(r)= 1+\omega_\mathrm{LS}(r) = \frac{N_\mathrm{R}}{N_\mathrm{L}}\,
    \frac{\sum_\mathrm{LS}\,w_\mathrm{S}}
    {\sum_\mathrm{RS}\,w_\mathrm{S}} \, .
\end{equation}
This is the weighted ratio of the number of sources around lenses to the number of sources around random points \citep{Sheldon2004, Mandelbaum2005, Mandelbaum2006a}. Here, $\omega_\mathrm{LS}(r)$ is the angular correlation function of sources and lenses, $N_\mathrm{L, R}$ are the number of lens and random galaxies, and the $w_\mathrm{S}$ are again the lens weights. The dependence on $r$ on the left side of the equations expresses that this quantity is measured in radial bins matching the binning for the GGL signal itself. We here use the VMPZ-ID random position catalogues for this task, and process them through the same pipeline. We then compute the boost factors and apply them to the isotropic and anisotropic lensing signals. We show in Appendix~\ref{apdx:boost-factors} the boost factors for different lens bins. For early-type galaxies, the boost correction clearly increases with increasing lens stellar mass. We do not observe a clear correlation of the strength of the boost correction with the lens redshift bin. The late types show boost factors of up to 10\,\% in the innermost radial bin across the whole redshift and mass range.

We measure the isotropic and anisotropic GGL signal for different lens bins described in Appendix \ref{apdx:lens-source-selection} over 25 logarithmically spaced bins from 20\,$h^{-1}$kpc to 1200\,$h^{-1}$kpc. These differ from the Millennium binning due to the different $h$ conventions, but contain the scales we are interested in. Then we need to make a sensible choice of fit range for the elliptical NFW model, since we only wish to fit scales dominated by the dark matter halo. While the selection of fit range for the simulation tests was chosen to resemble previous results from \citetalias{Schrabback2015}, we need to confirm a custom choice specifically for the \Euclid data and for the chosen radial binning scheme, as differences in resolution and depth could affect the accessible range of scales. We therefore also look at the anisotropy in the source number density around the lenses. In the lower panels of Fig. \ref{fig:boost-factors-iso-aniso} we show its radial dependence over the same set of radial bins. At very small scales close to the lens, the source number density is strongly anisotropic for high-mass early-type galaxies, most likely due to physically associated objects and blending effects. This therefore requires an anisotropic boost correction \citep{Mandelbaum2006a}. The scale at which this effect occurs depends on the selected mass bin: for high-mass early-type galaxies, which are statistically more extended on the sky, we observe this anisotropy in the number density up to around $40$\,$h^{-1}$kpc; for low-mass lens bins, on the other hand, even smaller scales down to $\sim 20$\,$h^{-1}$kpc are accessible, but baryonic effects might need to be considered there. We therefore set our choice of $r_\mathrm{min}$ for the elliptical NFW fit at $40$\,$h^{-1}$kpc, which is a scale where such anisotropic effects do not significantly impact the GGL signal across all lens bins. This is a slightly more conservative cut than by \citetalias{Schrabback2015} when converted to $h_{73}^{-1}$kpc. However, an exact cut-off is not clearly defined naturally, and it is also not required given the limited number of 25 radial bins. The radial bins are not uncorrelated, which is why we require the full covariance for our fit. Therefore, increasing the number does not necessarily increase the information content or improve the quality of the $f_\mathrm{h}$ estimate. We again first fit the isotropic signal over the fixed range $40\,h^{-1}\mathrm{kpc}\leq r\leq100\,h^{-1}\mathrm{kpc}$ to estimate $r_\mathrm{200,cr}$, which we then adopt as the upper limit of the joint fit. This excludes scales where the Millennium Simulation anisotropic profiles deviate from the isolated single-halo model, as shown in Fig.~\ref{fig:examples-millennium-fits}, due to large-scale correlations with the halo environment. 

\cite{Robison2023} recently also proposed a method to account for radial alignments of physically associated sources around lenses, which is not captured by the standard boost factor. By modelling the anisotropy of the source number density with a multipole expansion, they derive an anisotropic boost correction for the GGL signal. The implementation thereby adopts a radial-alignment profile calibrated using spectroscopically identified GAMA satellites \citep{Georgiou2019}. We do not apply this correction as no radial-alignment model has been calibrated for our samples, and because our background selection and inner scale cut are more conservative. Still, small residual anisotropies can affect $f_\mathrm{h}$, although most likely not beyond the uncertainties we reach. 

\begin{figure*}
    \includegraphics[width=1.0\linewidth]{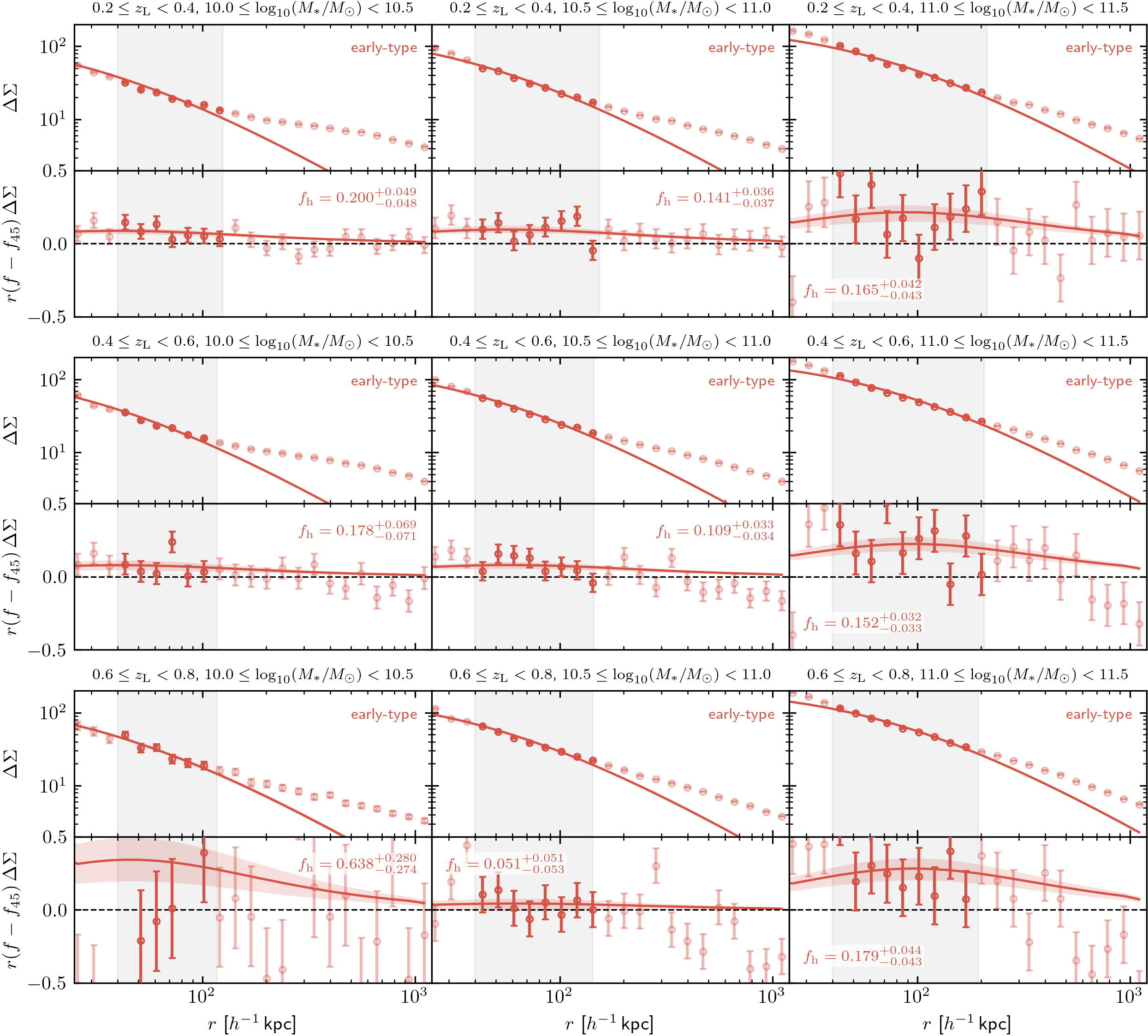}
    \caption{Full results of isotropic and anisotropic GGL measurements for early-type lens galaxies across the full redshift and stellar mass range of our Euclid DR1 lens sample. Each panel shows one lens bin, with the upper subplot showing the standard isotropic $\Delta\Sigma$ (in units of $h\,M_\odot/\mathrm{pc}^2$) and the lower one showing the anisotropic measurement (in units of $10^6\,M_\odot/\mathrm{pc}$). The rows represent different redshift bins, and the columns are the stellar mass bins. The grey shaded area indicates the radial range used for the elliptical NFW fit. The lines show the best-fit NFW model, the shaded area shows the $\pm1\,\sigma$ confidence bands. Measured data points outside the fit range are shown with a lower opacity.}
    \label{fig:dr1-results-earlytype}
\end{figure*}

\begin{figure*}
    \includegraphics[width=1.0\linewidth]{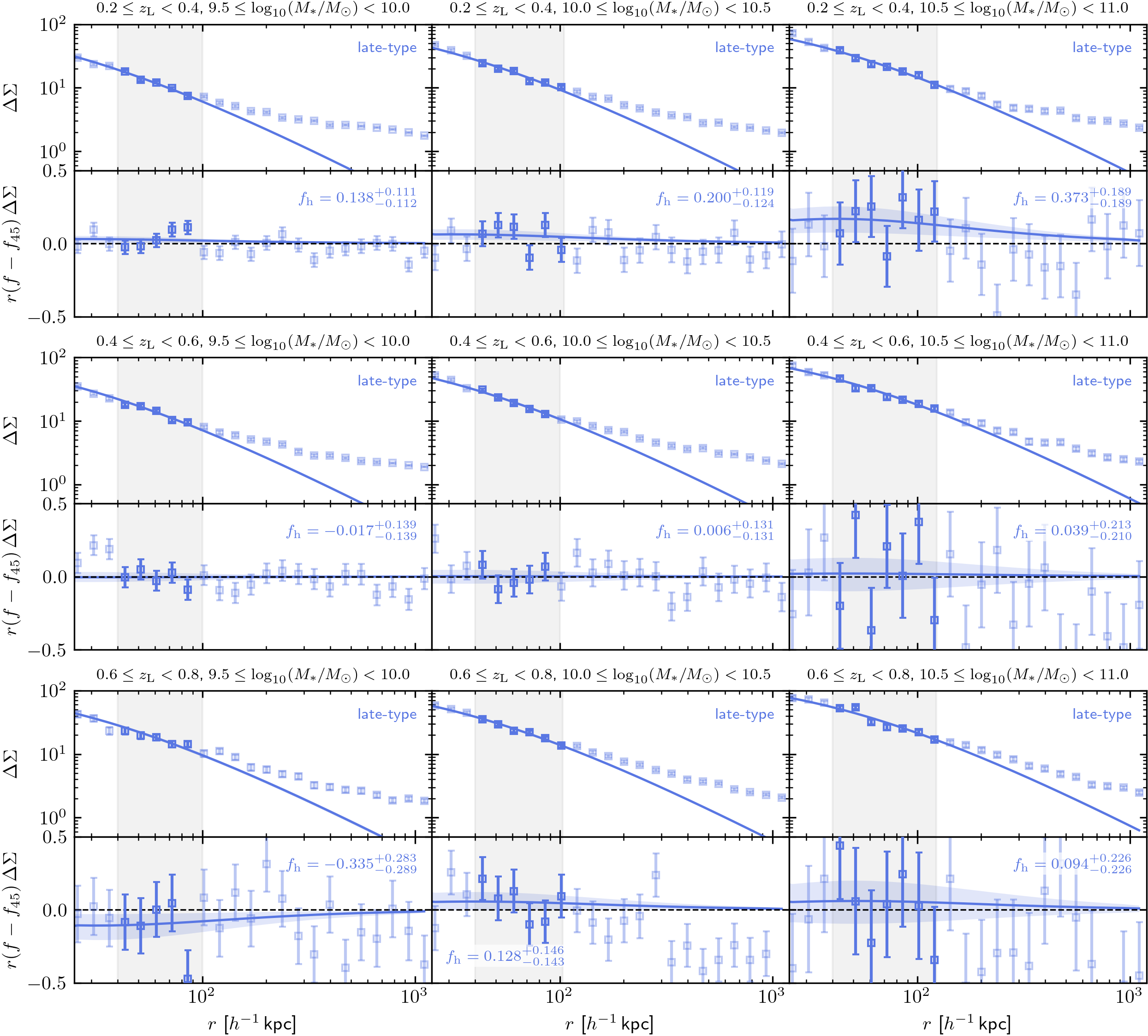}
    \caption{Same as Fig.~\ref{fig:dr1-results-earlytype}, but now for late-type lenses. The rows represent the same redshift bins, but the columns now show the results for the early-type selected mass bins, which reach down to lower stellar masses. The isotropic $\Delta\sigma$ is again in units of $h\,M_\odot/\mathrm{pc}^2$ and the anisotropic $r(f-f_\mathrm{45})\Delta\Sigma$ is in units of $10^6\,M_\odot/\mathrm{pc}$.}
    \label{fig:dr1-results-latetype}
\end{figure*}

\subsection{\label{sc:res-bins-dr1}Halo ellipticity results for the different lens bins}

We compute and fit the isotropic and anisotropic GGL signals for all lens bins selected in the DR1 data (see Sect.~\ref{sc:Data}) on the scale range described in Sect.~\ref{sc:res-randoms-boost}. As in the Millennium Simulation analysis, we first perform the measurements separately for each tile and then combine their estimator numerators and denominators. To reduce edge effects while retaining as many lenses as possible, we pad each tile's source catalogue with sources from neighbouring tiles. We apply the same procedure consistently to the lens and random measurements. For the jackknife covariance, we use the existing tiles as sky patches. Figures \ref{fig:dr1-results-earlytype} and \ref{fig:dr1-results-latetype} show the randoms-subtracted and boost-corrected signals measured according to Eqs.~\eqref{eq:iso-ggl-estimator} and \eqref{eq:aniso-f-f45-delta-sigma} for early- and late-type galaxies. The best-fit elliptical NFW model with $\pm1\,\sigma$ uncertainty bands and best-fit $f_\mathrm{h}$ are shown for each lens bin in the respective panel.

At large scales, we again observe a deviation from the single NFW mass profile for the isotropic signal in Figs.~\ref{fig:dr1-results-earlytype} and \ref{fig:dr1-results-latetype}. The radial scale of this depends on the underlying stellar mass distribution of the lens bin and the corresponding halo mass and size. We find that our $r_{200,cr}$ estimates from fitting only the isotropic GGL signal successfully constrain our fit ranges to scales where the large-scale environment does not affect the lensing signal.

For early-types, we detect a clear non-zero $f_\mathrm{h}$, with values ranging from $f_\mathrm{h}=0.051^{+0.051}_{-0.053}$ up to $f_\mathrm{h}=0.638^{+0.280}_{-0.274}$, depending on the exact lens bin. Across all lens bins, combined via inverse-variance weighting, we find $f_\mathrm{h}=0.145^{+0.015}_{-0.015}$, a non-zero detection of halo ellipticity at $9.9\,\sigma$. This is a significant increase over previous results, such as the $3.8\,\sigma$ detection from \cite{Schrabback2021}. Per bin, the detection significance levels lie around $1$--$4\,\sigma$, with most bins lying around $2$--$3\,\sigma$. Only the intermediate-mass high-redshift lens bin provides only around $1\,\sigma$ significance of non-zero $f_\mathrm{h}$. Still, we find a clear positive $f_\mathrm{h}$ across the full range of redshifts and stellar masses, even in the noisier bins with fewer lens galaxies. This indicates a clear preferential alignment of the galaxy major axis with the host dark matter halo. For the individual lens bins, we do not observe a trend with either redshift or lens stellar mass, and results are consistent across bins within the error bars. Still, we notice that across all redshift bins, the $10.5\leq \log_{10}(M_*/M_\odot)<11.0$ mass bin has the lowest $f_\mathrm{h}$ compared to the other two mass bins, but the results are mostly consistent within errorbars.

For late-type lenses, shown in Fig.~\ref{fig:dr1-results-latetype}, we find a combined aligned halo ellipticity ratio of $f_\mathrm{h}=0.100^{+0.051}_{-0.051}$. The late-type results are significantly noisier, despite including more lenses. This is expected for multiple reasons: First, late types have lower stellar-to-halo-mass relations and therefore produce weaker isotropic and hence also anisotropic shear at the same stellar mass. This results in lower S/N in the lensing signal and, hence, larger error bars. Second, halo--galaxy misalignment is expected to be greater for late types \citep[e.g.][]{Joachimi2013a, Joachimi2013b, Chisari2017}. Finally, disc galaxies with inclination angles complicate the interpretation of our ellipticity proxy. An edge-on disc, for example, has high ellipticity, but does not necessarily trace the ellipticity of the host halo. The results suggest that a potential non-zero $f_\mathrm{h}$ is hinted at only at the $1.9\,\sigma$ level for late-type galaxies, with a lower overall value than for early types. Moreover, this is likely contaminated also by early-type galaxies, since the colour split between red and blue galaxies is not perfect, and some early-type galaxies may scatter into the late-type sample (see Appendix \ref{apdx:lens-mass-colour-plot} for details on the colour split). The detection significance is, however, dominated by the $0.2\leq z_\mathrm{L}< 0.4$ bin results, which may be more heavily contaminated by satellite galaxies, as low-mass satellites are easier to detect at these redshifts. Satellite galaxies may be preferentially aligned with the host halo due to tidal fields, which could dilute the weak lensing signal, but might also produce a scale-dependent spurious signal \citep[e.g.][]{Mandelbaum2006, Yang2006, Bailin2008, vanUitert2017, Shin2018, Robison2023}. Observational evidence for this is, however, mixed, as for example \cite{Sifon2015} found no significant satellite alignment in massive clusters, whereas \cite{Georgiou2019} detected radial alignment in GAMA groups, which was dominated by red satellites and vanished at large separations. Excluding only the low-redshift lens bins yields a combined value of $f_\mathrm{h}=0.020^{+0.068}_{-0.068}$, consistent with zero at $0.3\,\sigma$. Additionally, the $9.5\leq \log_{10}(M_*/M_\odot)< 10.0$ bin at high redshift shows a highly negative $f_\mathrm{h}$ value of $f_\mathrm{h}=-0.335^{+0.283}_{-0.289}$, which would indicate a preferential perpendicular alignment of galaxy and host halo, although only at $1.2\,\sigma$ level. 

\begin{figure}
    \includegraphics[width=1.0\linewidth]{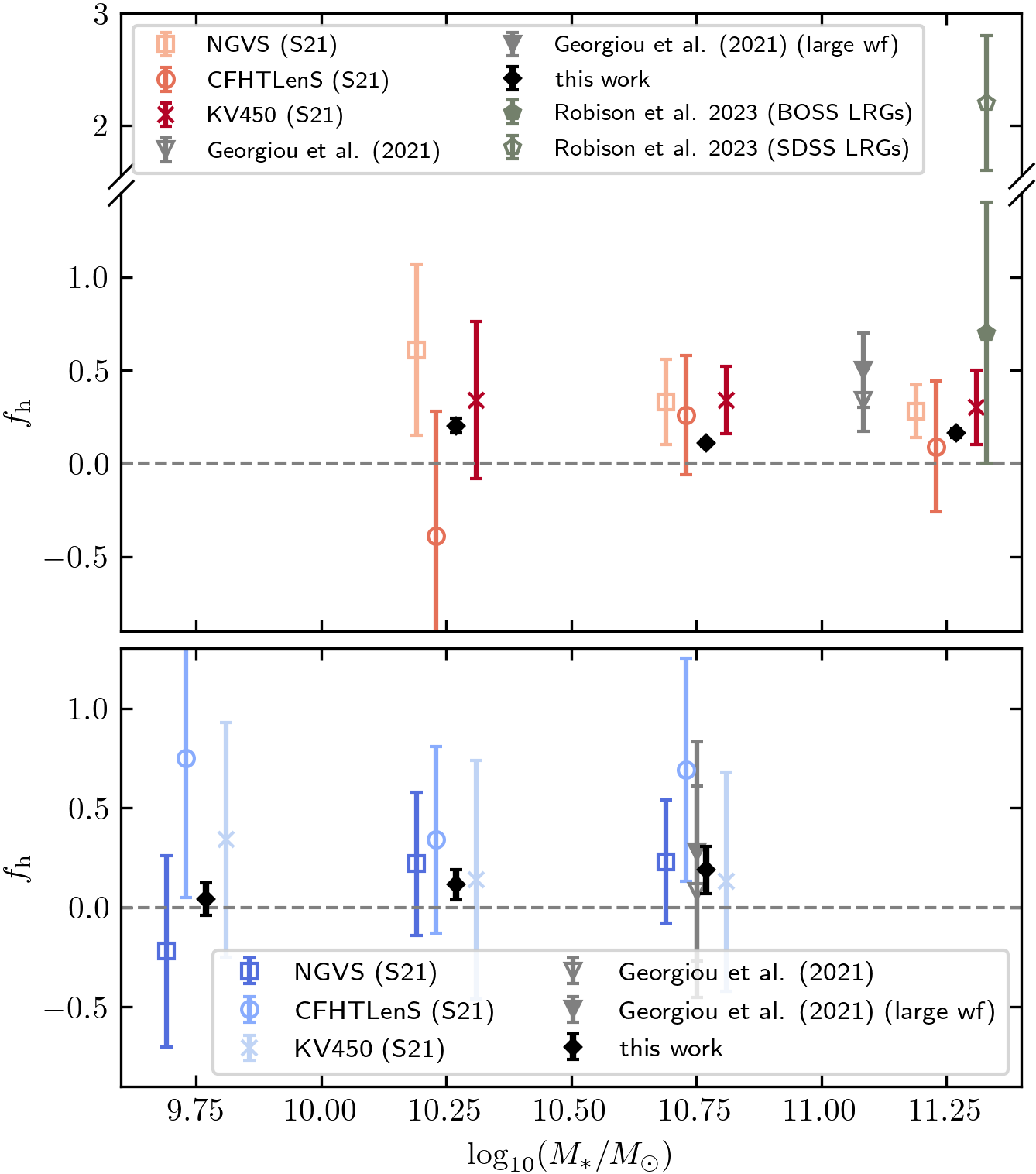}
    \caption{Comparison of our results with previous measurements of $f_\mathrm{h}$ from \cite{Georgiou2021}, \cite{Schrabback2021}, and \cite{Robison2023}. \emph{Top}: results as a function of lens stellar mass for early-type galaxies. \emph{bottom}: results for late-type galaxies. The red and blue points show the estimates for the different surveys analysed by \cite{Schrabback2021}, while the grey points show results from \cite{Georgiou2021}, where `large wf' refers to their measurements with a larger weight function for the shape measurement. The olive green points show the \cite{Robison2023} results on BOSS and SDSS LRGs. The individual points are shifted slightly in the $x$-direction for better visibility. The error bars show the $1\,\sigma$ confidence intervals.}
    \label{fig:comparison-fh-previous}
\end{figure}

To test if the fit range extent up to $r_\mathrm{200,cr}$ is appropriate, or if impact from the 2-halo term of the dark matter halo already affects the signal there, we also repeated the fit with an upper fit range limit of $0.8\,r_\mathrm{200,cr}$. We find that the resulting $f_\mathrm{h}$ values are consistent with our fiducial selection within the error bars for all indiviidual lens bins, and with the combined value only shifting by 0.4\,$\sigma$ for early types and 0.3\,$\sigma$ for late types. This indicates that the 2-halo term does not significantly affect our results, and that the chosen fit range is appropriate.

To assess how using sources with $\IE\leq 25.5$ affects halo shape measurements, we repeat the measurement and fitting process with this stricter magnitude cut and compare the results. The approximate effective number densities for these two samples are around 25\,arcmin$^{-2}$ and 41\,arcmin$^{-2}$, respectively, with our applied cuts from Appendix \ref{apdx:lens-source-selection}. We show the results of this test in Appendix~\ref{apdx:impact-mag-cut}. We find that $f_\mathrm{h}$ estimates from both magnitude cuts agree well within the error bars, for all redshift bins and both early- and late-type lens galaxies. Therefore, although the photometric redshift estimates for the faint sources are less accurate, the additional sources still provide additional constraining power, since their inclusion improves the significance. This is due to the fact that multiplicative shear and source-redshift calibration uncertainties predominantly rescale the isotropic and anisotropic signals by a common factor, which largely cancels in $f_\mathrm{h}$ and primarily affects the nuisance halo mass, as discussed in Sect.~\ref{sc:Data} and tested in Sect.~\ref{sc:impact-sim-biases}.

Finally, we also check the consistency of $f_\mathrm{h}$ estimates when analysing the northern and southern patches of the DR1 data separately. As aforementioned, differences in the photometry could affect the physical properties and the redshifts used for the GGL measurement. As north-south differences of the combined values, we obtain $\Delta f_\mathrm{h}=+0.015\pm 0.035$ for early-type galaxies, and $\Delta f_\mathrm{h}=+0.430\pm 0.102$ for late types. These results agree well within the error bars, showing that such variations do not affect the halo shape estimate significantly.

\subsection{Comparison to previous results}

We can now compare our findings with previous halo shape results. To do so, we first compute the inverse-variance-weighted joint results per mass bin to compare with the results as a function of lens-bin stellar mass. In Fig. \ref{fig:comparison-fh-previous}, we show the results for both early-type and late-type lenses for each of the measured lens stellar mass bins, compared to the findings from different weak lensing surveys analysed by \cite{Schrabback2021}, as well as the values from the KiDS-1000 sample \citep{deJong2015, Kuijken2019} from \cite{Georgiou2021}, with different weight functions applied for the galaxy shape measurement, and the measurements on UNIONS data \citep{Gwyn2025} of SDSS and BOSS LRGs lenses by \cite{Robison2023}. Because no stellar masses are reported for these latter results, we plot them at an approximated mean stellar mass for the BOSS LOWZ+CMASS sample from \cite{Maraston2013}. This coincides roughly with the stellar mass range of the highest bin of the other early-type measurements of $f_\mathrm{h}$ depicted on the plot. Alternatively, the $f_\mathrm{h}$ could be illustrated as function of best-fit halo mass. As our shear catalogue is, however, not calibrated, the derived halo masses of the Euclid DR1 measurement would be unreliable, as shown in Sect. \ref{sc:impact-sim-biases}. 

We find that all our estimates of the $f_\mathrm{h}$ from Euclid DR1 are consistent within the error bars with previous results, but with significantly smaller uncertainties. Differences beyond that may, however, still arise for multiple reasons, mostly related to sample selection. The different surveys employed different magnitude cuts, additional cuts based on lens environment or galaxy size, and stellar mass measurement codes. Additionally, differences in the definition of early- and late-type galaxies add another source of variation. The SDSS LRG measurement from \cite{Robison2023} lies at a much higher $f_\mathrm{h}$ than the other estimates; we refer to the discussion in \cite{Robison2023} for potential reasons for this discrepancy. 

Across the combination of redshift bins, we obtain $5.1\,\sigma$ to $7.3\,\sigma$ detections of non-zero $f_\mathrm{h}$ for early-type galaxies, and $0.5\,\sigma$ to $1.6\,\sigma$ for late-types, depending on the exact lens stellar mass bin. This is a significant improvement over previous results, which typically only obtained $1$--$3\,\sigma$ detections of non-zero $f_\mathrm{h}$ for early-type galaxies across all mass bins combined. These results therefore demonstrate  the power of the Euclid Wide Survey data for weak lensing science.

\section{\label{sc:Discussion} Conclusions}

The Euclid DR1 measurements provide a clear detection of an anisotropic galaxy--galaxy lensing signal around early-type lenses. The inverse-variance-weighted result across all bins $f_\mathrm{h}=0.145^{+0.015}_{-0.015}$, as well as the individual bin results, establish that the projected dark matter distribution is preferentially aligned with the observed major axes of these galaxies over the redshift and stellar-mass range considered here. The substantially smaller uncertainties than previous measurements \citep{Schrabback2021, Georgiou2021} showcase the power of the Euclid Wide Survey, enabled mainly by image quality, depth, and resulting source density, and for future data releases, also by survey area.

For our late-type lens sample we find $f_\mathrm{h}=0.100^{+0.051}_{-0.051}$, which reduces further to $f_\mathrm{h}=0.020^{+0.068}_{-0.068}$ when excluding the lowest redshift bin. The overall late-type result is more sensitive to satellite contamination, imperfect colour cuts, and, most importantly, disc inclination. Therefore, their observed light ellipticity is a less direct tracer of halo ellipticity. To address this, a cleaner central-galaxy selection is needed.

Our significant detection of a coherent, positive quadrupole aligned with the stellar major axis out to $r_\mathrm{200,cr}$, and up to $z_\mathrm{L}=0.8$, confirms the prediction that haloes are non-spherical, supporting the prediction that they are triaxial because they are assembled anisotropically, one of the founding blocks of hierarchical structure formation models with cold, collisionless dark matter \citep[e.g.][]{Dubinski1991, Jing2002, VeraCiro2011, Despali2014}. The difference in amplitude and S/N between early- and late-type lens galaxies also supports this picture, where early-type galaxies form through largely dissipationless mergers that lead to the stellar content preserving the original triaxiality of the halo. In contrast, late-type galaxies form from gas that cools and condenses into a disc, which is more weakly coupled to the halo shape, because the visible orientation of the galaxy is in that case set by the angular momentum of the accreted gas. A lower and noisier $f_\mathrm{h}$ for late types is therefore expected, even if their haloes were intrinsically as flattened as those of early types \citep{Joachimi2013a, Joachimi2013b, Tenneti2014, Chisari2017}.

The significant aligned quadrupole detected out to $r_{\mathrm{200,cr}}$ also offers a potential test of modified-gravity scenarios without particle dark matter. As an example, for an isolated galaxy, modified Newtonian dynamics (MOND) predicts that the effective mass distribution becomes increasingly spherical at sufficiently large radii, implying a suppressed lensing quadrupole and approximately $f_{\mathrm{h}}\simeq0$ in this regime \citep[e.g.][]{Milgrom2001, Bett2012}. Our result is therefore more naturally explained by triaxial dark matter haloes, as generically expected in $\Lambda$CDM. However, a quantitative test requires model-specific lensing predictions that account for baryonic structure, the large-scale environment, and other effects (\citealt{Famaey2012}; \citetalias{Schrabback2015}), which are currently lacking for alternative gravity models.

As mentioned earlier, we do not observe any trend with stellar mass or redshift. This is in itself not surprising, since dark-matter-only simulations predict only a slow decrease of the mean triaxial axis ratio, $c/a$, with halo mass, $\langle c/a\rangle\propto M_\mathrm{200, cr}^{-0.05}$, that is only about $5\,\%$ per order of magnitude in mass, and a comparably slow evolution with redshift \citep{Allgood2006, Despali2014}. In addition, the scatter of the stellar-to-halo mass relation, most recently found to be at the order of $0.2$\,dex \citep{Wechsler2018, Zacharegkas2026}, smears the intrinsic halo-mass dependence across our stellar-mass bins, which are $0.5$\,dex wide. The variation of $f_\mathrm{h}$ across our mass range is therefore expected to be below the $10$--$15\,\%$ per-bin precision that we reach after combining the different redshift bins. 

The Millennium Simulation catalogues provide a useful testing ground that shows how misalignment suppresses the anisotropic signal, and how late-type lenses exhibit a lower $f_\mathrm{h}$. The simulated early-type values are, however, higher than those measured in DR1, whereas the late-type measurements are consistent with the simulated range within their larger uncertainties. This difference could arise from stellar-mass errors, dilution by satellites in the lens samples, or simply a mismatch in the misalignment distribution between simulations and reality. The latter interpretation is supported by \citet{Chisari2017}, who showed that the single Gaussian misalignment prescription with a \(35^\circ\) scatter adopted by \citet{Joachimi2013a, Joachimi2013b} for early-type galaxies can overestimate the alignment when applied to the full population, because the misalignment distribution depends strongly on halo mass. However, this comparison between simulations and data should not be interpreted as a direct test of the simulated halo ellipticity distribution. We use the Millennium Simulation catalogues primarily to validate the estimator and assess the impact of various systematics on halo shape measurements. Their cosmology, galaxy population, lens selection, and shape assignment differ from the DR1 sample. A more quantitative comparison between simulations and \Euclid data will therefore require mock catalogues matched to the DR1 selection and survey geometry, together with updated HOD constraints and a model for galaxy–halo misalignment. 

The physical interpretation of the measured $f_\mathrm{h}$ is not as straightforward, because it is an aligned ellipticity ratio, not the mean projected halo ellipticity. The parameter combines the halo-to-galaxy ellipticity ratio with the misalignment angle, so a lower value can result from either rounder haloes, broader misalignment, or both. The early-type measurement is consequently evidence for a close connection between the stellar and dark matter components, but cannot by itself separate these effects. While $f_\mathrm{h}$ is the quantity constrained by the two-point estimator, the physically interesting quantities are the projected halo ellipticity $|\epsilon_\mathrm{h}|$ and the galaxy--halo misalignment distribution. These are degenerate in $f_\mathrm{h}$, and a two-point measurement alone cannot distinguish them. Combining it with lens--shear--shear measurements of $\langle\epsilon_\mathrm{h}^2\rangle$, which are insensitive to the level of misalignment (\citealt{Simon2012}, Euclid Collaboration: Silvestre-Rosello et al., in prep.), will break this degeneracy and allow a direct inference of halo ellipticity and misalignment. Such an analysis will then also be interesting for constraints on halo-based intrinsic-alignment models \citep[IA, see e.g.][]{Okumura2009, Chisari2025, EP-Hoffmann}, for which the galaxy-halo misalignment is also an important ingredient. The stronger IA amplitudes $A_\mathrm{IA}$ observed and predicted for red than for blue galaxies \citep[e.g.][]{Singh2015, Johnston2019} are qualitatively consistent with our significant early-type measurement and the weaker late-type result. However, $A_\mathrm{IA}$ and $f_\mathrm{h}$ cannot be compared directly numerically in simulations, as they additionally depend on halo-tidal alignment and the halo-to-galaxy ellipticity ratio, respectively, as well as the impact of satellites on $f_\mathrm{h}$. A quantitative consistency test would require, for example, measuring $f_\mathrm{h}$ in a selection-matched simulated catalogue, where IA has been calibrated and measured, such as Flagship \citep{EP-Hoffmann, EP-Paviot}, which is for now, however, difficult due to the limited lensing map resolution.

Using the Millennium Simulation, we showed that residual multiplicative shear biases, PSF leakage, survey depth variations, and uncalibrated photometric redshifts do not shift $f_\mathrm{h}$ significantly. Multiplicative biases thereby primarily affect the azimuthally averaged signal and thus the best-fit halo mass. Additive effects, on the other hand, are accounted for by the $f_{45}$ term. Concerning systematic effects, we can distinguish between those that act on the isotropic and anisotropic signals in the same way and those that do not. Since $f_\mathrm{h}$ is a noisy ratio of the anisotropic and the isotropic signal, and since both are fitted jointly with a single elliptical NFW model, any effect that multiplies both estimators by a common factor largely cancels. Therefore, residual multiplicative shear biases leave $f_\mathrm{h}$ mostly unchanged while shifting the best-fit halo mass $M_\mathrm{200,cr}$, as demonstrated in Sect.~\ref{sc:impact-sim-biases}. This also applies at first order to the dilution caused by photometric-redshift errors that scatter unlensed foreground galaxies into the source sample, which we reduce by employing the $z_\mathrm{S}\geq z_\mathrm{L}^\mathrm{max}+0.1$ background selection. The redshift errors thus enter mainly at second order, through the shape of $f_\mathrm{rel}(r)$ and the mixing of lenses between redshift bins. Still, some effects can act differently on the monopole and quadrupole of the lensing signal. Among these is the aforementioned contamination by satellites. Satellite galaxies do not sit at the centres of the haloes whose anisotropy we model, and their own major axis of light and ellipticity may be affected by the tidal field of the host, leading to a dilution and potentially a scale-dependent spurious component \citep{Yang2006, Bailin2008, vanUitert2017, Robison2023}. Even for centrals, miscentring between the stellar centroid and the true centre of the dark matter halo of a few tens of kpc is common \citep[e.g.][]{George2012}. This again can suppress the quadrupole signal more strongly than the isotropic one, at radii comparable to the offset. Our inner fit boundary of $40\,h^{-1}$kpc, motivated in Sect.~\ref{sc:Results} by the anisotropic source number density around lenses, mitigates this effect, although it might not fully remove it. Both contributions bias $f_\mathrm{h}$ low. Such effects might enter the baseline anisotropic estimator of Eq.~\eqref{eq:aniso-f-delta-sigma} with the same $\cos(2\Delta\theta)$ symmetry as the signal. The $f_{45}$ correction therefore does not remove it, since it removes only contributions with $\sin(2\Delta\theta)$, such as PSF residuals and foreground shear. We again attempt to mitigate this effect by restricting the fit range at the lower end, but small variations still appear in Fig.~\ref{fig:boost-factors-iso-aniso}. This could further bias the estimate of $f_\mathrm{h}$, although most likely at a level well below the statistical uncertainty.

On the modelling side, a few more sources of bias come to mind. First, the elliptical NFW model lacks a baryonic component. However, at the innermost fit radii, the lens's stellar mass contributes to the excess surface mass density. On these scales, the stellar mass acts as a point mass and contributes $\Delta\Sigma_*(r)= M_*/(\pi r^2)$. For $\logten(M_*/M_\odot)=11$, this amounts to up to $10\,h\,M_\odot\,\mathrm{pc}^{-2}$ at $r=45\,h^{-1}$kpc. Compared to an NFW profile of the corresponding halo mass, this contributes a few per cent at the inner edge of the fit range, then decreases as $r^{-2}$ and quickly becomes negligible over the remaining fitted radii. This affects the isotropic signal more strongly than the anisotropic signal, but could lead to overestimation of $M_\mathrm{200,cr}$ and thus a shift in $f_\mathrm{rel}(r)$, which should, however, mostly be compensated by $f_\mathrm{rel,45}(r)$. 

Second, the multipole decomposition assumes a single ellipticity that is constant with radius, whereas simulated haloes tend to rounder towards the centre and show twisting of their isodensity contours \citep[e.g.][]{Jing2002, Allgood2006, VeraCiro2011, Schneider2012}. The $f_\mathrm{h}$ value is therefore just an effective average over the fit range, weighted by the S/N of the radial bins. This complicates comparisons between analyses that adopt different fit ranges, especially with respect to analyses on simulations. 

Additionally, at radii approaching and beyond $r_\mathrm{200,cr}$, the anisotropic signal receives a contribution from the 2-halo term from surrounding haloes and filaments, or, in case of satellite galaxies, also by the host. For the anisotropy of this term, no model exists yet. The effect can also be clearly observed in the isotropic GGL signals from Figs. \ref{fig:dr1-results-earlytype} and \ref{fig:dr1-results-latetype}, where a flattening of the $\Delta\Sigma$ can be seen at high radii in all lens bins, leading to a clear separation from the best-fit NFW model, which assumes just one central halo. We limit this by setting our outer fit boundary at $r_\mathrm{200,cr}$, but small deviations may still arise depending on the best-fit $r_\mathrm{200,cr}$ or the radial binning scheme.

The presented method could also be in the future applied to the Euclid DR1 strong lens sample \citep{DR1-SL01}. Strong lensing offers a  complementary probe of mass--light alignment, although at scales way below our fit range. Comparing these inner constraints with the large-scale measurements of $f_\mathrm{h}$ for matched lens populations could test models of radial variation in halo shape and galaxy--halo alignment.

In summary, Euclid DR1 delivers the most precise weak-lensing measurement of the aligned galaxy--halo shape relation to date, with a robust high-significance detection for early-type galaxies. The results demonstrate that the image quality, depth, and area of the Euclid Wide Survey facilitate precision halo-shape measurements that can be leveraged as a probe of the galaxy--halo connection. The final survey area, shear calibration, HOD model fits with satellite fractions, and \Euclid-like mock catalogues will enable further improvements, especially concerning the mass and redshift evolution. Together with third-order lensing measurements, they will separately constrain halo ellipticity and galaxy--halo alignment, calibrate intrinsic-alignment models, and provide new information on the connection between galaxies, dark matter haloes, and their large-scale environment.

\begin{acknowledgements}
The Innsbruck authors acknowledge support provided by the Austrian Research Promotion Agency (FFG) and the Federal Ministry of the Republic of Austria for Innovation, Mobility and Infrastructure (BMIMI) via the Austrian Space Applications Programme with grant numbers 899537, 900565, 911971, and 928759. This research was funded in whole or in part by the Austrian Science Fund (FWF) 10.55776/F101300.
ESR is recipient of a DOC Fellowship of the Austrian Academy of Sciences at the University of Innsbruck.
LL is supported by the Austrian Science Fund (FWF) [ESP 357-N]. 
HHo and DR acknowledge funding from the European Research Council (ERC) under the European Union’s Horizon 2020 research and innovation program (Grant agreement No. 101053992).
MJH acknowledges support from NSERC through a Discovery Grant.
\AckEC   
\AckDRone
This analysis makes use of data derived from the Millennium Simulation, which was carried out as part of the programme of the Virgo Consortium on the Regatta supercomputer of the Computing Centre of the Max-Planck-Society in Garching. The simulation data used in this work is available at \url{http://www.star.ucl.ac.uk/millennium}.
\end{acknowledgements}

\bibliography{Bibliography/Euclid.bib, Bibliography/Paper.bib}

\begin{appendix}
\onecolumn

\section{\label{apdx:mass-quality} Quality of stellar mass constraints for lens samples}

To assess the quality of stellar mass estimates for our lens sample, we compare the PHZ estimates \citep[\texttt{PHZ\_PP\_MODE\_STELLARMASS},][]{DR1-TP012} to the ones from the COSMOS2020 catalogue \citep{Weaver2022} and the DESI DR1 stellar mass catalogue \citep{DESIDR12026, Zou2024}. 

\begin{figure}[h!]
    \centering
    \includegraphics[width=1.0\linewidth]{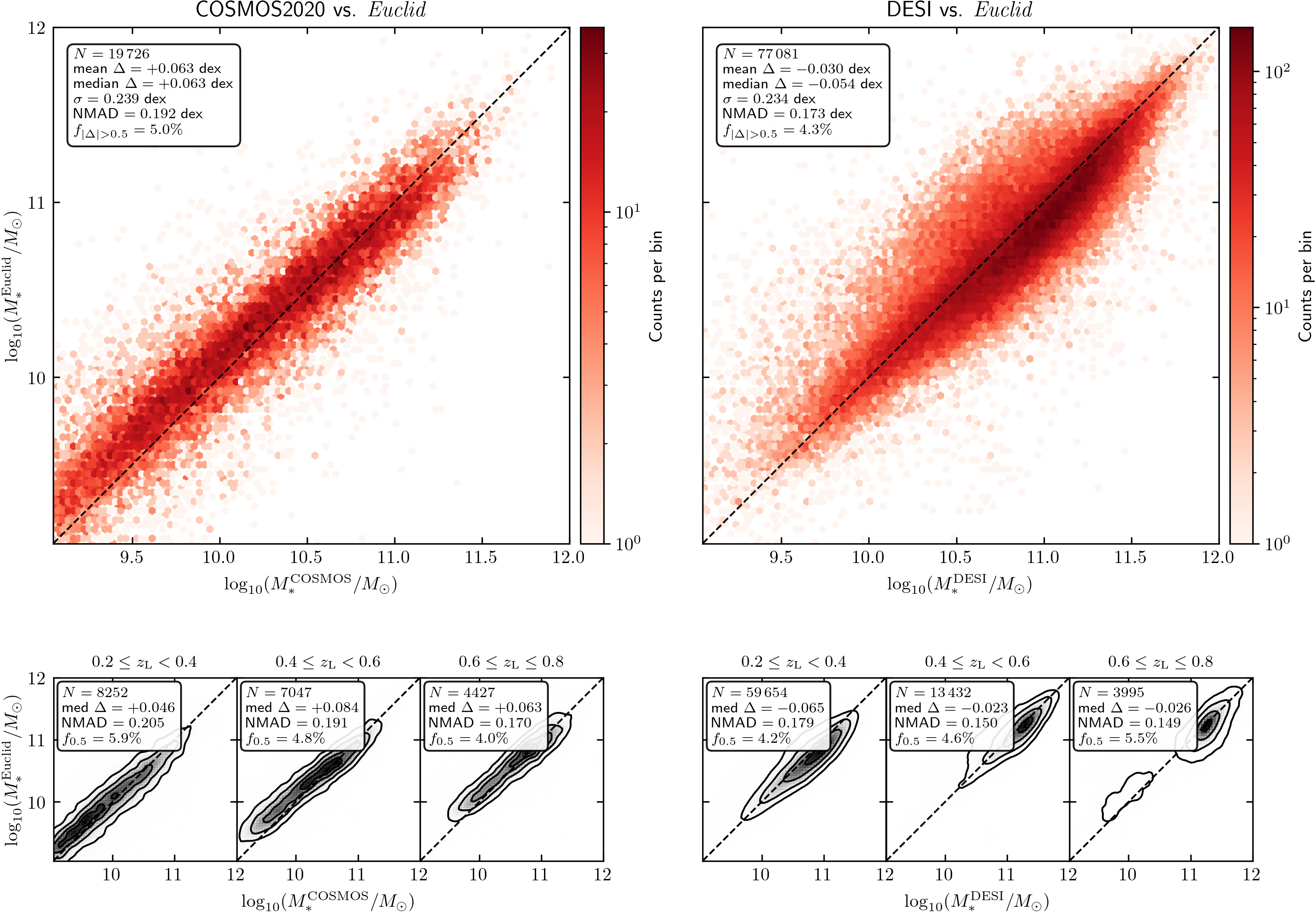}
    \caption{Comparison of stellar mass estimates for the lens sample. \emph{Top}: overall 1:1 distribution between \Euclid (\texttt{PHZ\_PP\_MODE\_STELLARMASS}) and COSMOS (\texttt{lp\_mass\_best}) or DESI (\texttt{MASS\_CG}). \emph{Bottom}: corresponding distributions in the individual lens redshift bins. Each subplot contains the calculated metrics mentioned above. $N$ is the number of matched objects per bin.}
    \label{fig:stellar-mass-comparison}
\end{figure}

To do so, we match these catalogues to our overall lens sample by RA and Dec, assuming a matching radius of $\ang{;;1.0}$. We then compare the respective stellar masses by computing several metrics of the compatibility of the distributions, including the normalised median absolute deviation (NMAD), median and mean $\Delta$, and the outlier fraction (objects with $\Delta \log_{10}(M_*/M_\odot)>0.5$). The overall results and the results per redshift bin are shown in Fig. \ref{fig:stellar-mass-comparison}. The PHZ mass estimates agree well with the spectroscopic results from DESI, as well as photometric results with more filter bands from COSMOS. Aside from slight biases and scatter, the distribution lies on the 1:1 relation across the full target stellar-mass range and all redshift bins. Given the small outlier fraction of about $5\,\%$, we conclude that our lens bin selection is sensible and will include minimal outlier contamination.

\section{\label{apdx:lens-mass-colour-plot} Stellar mass--colour distributions of the lens sample and colour cut computation}

\begin{figure}[h!]
    \centering
    \includegraphics[width=1.0\linewidth]{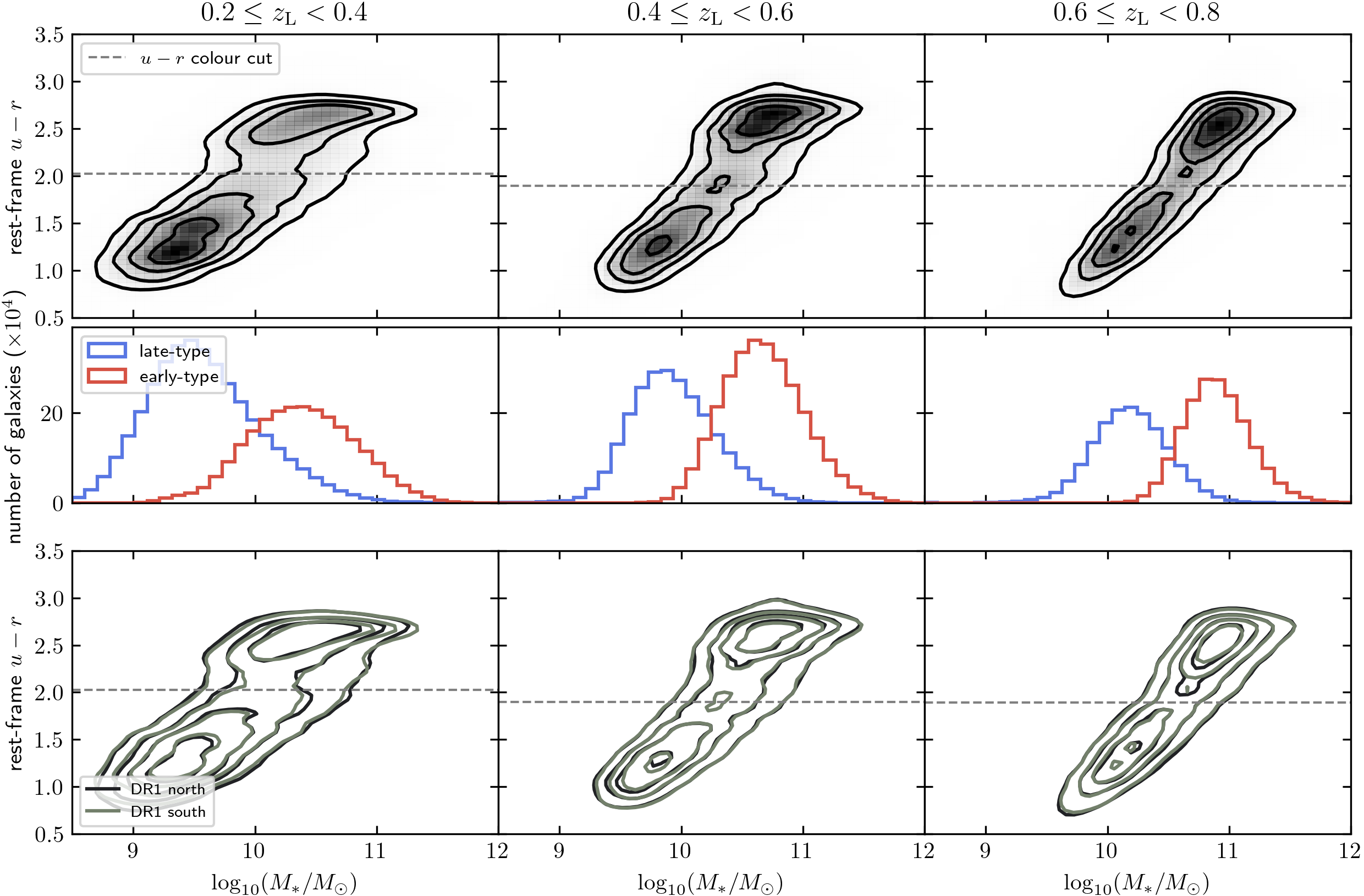}
    \caption{Lens stellar mass--colour distributions. \emph{Top}: overall distributions for the three lens redshift bins, along with the applied $u-r$ cuts. \emph{Middle}: stellar mass distributions for the early-type and late-type lens bins separately, again for all lens redshift bins. \emph{Bottom}: overall distributions, now with contours split by DR1 north and south areas.}
    \label{fig:stellarmass-colour-distributions}
\end{figure}

\noindent We show in Fig. \ref{fig:stellarmass-colour-distributions} the stellar mass--colour distribution of the full lens sample for the different redshift bins, as well as the stellar mass distribution for the early-type and late-type lens bins separately. To split the galaxy population into early-type and late-type galaxies, we use the rest-frame $u-r$ colour from the PHZ catalogue and compute a colour cut by minimising the summed variance of the two resulting distributions for each redshift bin. This leads to the following $u-r$ cuts: $u-r=2.023$ for $0.2\leq z_\mathrm{L}<0.4$; $u-r=1.897$ for $0.4\leq z_\mathrm{L}<0.6$; and $u-r=1.893$ for $0.6\leq z_\mathrm{L}<0.8$. The resulting distributions motivate the lens sample selection shown in Appendix \ref{apdx:lens-source-selection} to ensure enough lenses are available in each bin.

To check if different photometry in the northern and southern patches of the DR1 data produce different colour distribution that would require separate analyses, we also plot the $u-r$ distributions separately in the lower panels of Fig. \ref{fig:stellarmass-colour-distributions}. We observe that the contours agree very well, despite the differences in available photometric bands.

\clearpage

\section{\label{apdx:lens-source-selection} Lens and source sample selection cuts and bins}

Here we list the cuts applied to the lens and source samples using the MER and PHZ catalogues \citep{DR1-TP009, DR1-TP011, DR1-TP012}. 

\begin{enumerate}
    \item Full catalogue level selections: \\
        \begin{flushleft}
            $\texttt{PHZ\_FLAGS}= 0$ \& $\texttt{SPURIOUS\_FLAG}= 0$ \&
            $\texttt{VIS\_DET}= 1$ \& $\texttt{FLUX\_VIS\_UNIF}<=575.44 \;(\equiv \IE>=17.0)$ \\
            \& $\texttt{FLUX\_VIS\_2FWHM\_APER}/\texttt{FLUXERR\_VIS\_2FWHM\_APER}> 5$ \& $\texttt{POINT\_LIKE\_PROB}\leq 0.4$ 
        \end{flushleft}
    \item Additional lens sample cuts: \\
        \begin{flushleft}
            $1 < \texttt{PHZ\_CLASSIFICATION} < 4$ \& 
            $0.2 \leq \texttt{PHZ\_PP\_MODE\_REDSHIFT} \leq 0.8$ \\
            \& $0.05\leq (1-\texttt{SERSIC\_VIS\_AXIS\_RATIO}) / (1+\texttt{SERSIC\_VIS\_AXIS\_RATIO}) \leq 0.95$ \\
            \& $9.5 \leq \texttt{PHZ\_PP\_MODE\_STELLARMASS} \leq 12.0$ \&
            $\IE \leq 22.0$ \\
            \& color selection with $\texttt{PHZ\_PP\_MODE\_MU}-\texttt{PHZ\_PP\_MODE\_MR}$ \\
            \& stellar mass selection with \texttt{PHZ\_PP\_MODE\_STELLARMASS}
        \end{flushleft}
    \item Additional overall source sample cuts: \\ 
        \begin{flushleft}
            $\texttt{PHZ\_CLASSIFICATION} > 1$ \& 
            $0.2 \leq \texttt{PHZ\_MODE\_1} \leq 2.5$ \\
            \& $\texttt{DET\_QUALITY\_FLAG} \in [0,1,2,3,512,513,514,515]$ \& $0.01 \leq \texttt{SERSIC\_VIS\_RADIUS} \leq 5.0$
        \end{flushleft}
\end{enumerate}

\noindent We also report on the full selected lens bins and the number of lenses in each bin in Table~\ref{tab:bins}. 

\clearpage

\begin{table}[h!]
    \centering
    \begin{tabular}{lcccr}
        \hline\hline
        &&&& \\[-0.75em]
        Lens bin & Galaxy type & Photometric redshift range & Stellar mass range & Number of lenses \\
        &&&& \\[-0.75em]
        \hline
        &&&& \\[-0.75em]
        1 & early-type & $0.2\leq z_\mathrm{L}<0.4$ & $10.0\leq \log_{10}(M_*/M_\odot) <10.5$ & 907\,965 \\
        2 & early-type & $0.2\leq z_\mathrm{L}<0.4$ & $10.5\leq \log_{10}(M_*/M_\odot) <11.0$ & 694\,495 \\
        3 & early-type & $0.2\leq z_\mathrm{L}<0.4$ & $11.0\leq \log_{10}(M_*/M_\odot) <11.5$ & 175\,293 \\
        4 & late-type & $0.2\leq z_\mathrm{L}<0.4$ & $9.5\leq \log_{10}(M_*/M_\odot) <10.0$ & 1\,244\,265 \\
        5 & late-type & $0.2\leq z_\mathrm{L}<0.4$ & $10.0\leq \log_{10}(M_*/M_\odot) <10.5$ & 498\,763 \\
        6 & late-type & $0.2\leq z_\mathrm{L}<0.4$ & $10.5\leq \log_{10}(M_*/M_\odot) <11.0$ & 115\,798 \\
        &&&& \\[-0.75em]
        \hline
        &&&& \\[-0.75em]
        7 & early-type & $0.4\leq z_\mathrm{L}<0.6$ & $10.0\leq \log_{10}(M_*/M_\odot) <10.5$ & 823\,966 \\
        8 & early-type & $0.4\leq z_\mathrm{L}<0.6$ & $10.5\leq \log_{10}(M_*/M_\odot) <11.0$ & 1\,433\,169 \\
        9 & early-type & $0.4\leq z_\mathrm{L}<0.6$ & $11.0\leq \log_{10}(M_*/M_\odot) <11.5$ & 426\,395 \\
        10 & late-type & $0.4\leq z_\mathrm{L}<0.6$ & $9.5\leq \log_{10}(M_*/M_\odot) <10.0$ & 1\,157\,171 \\
        11 & late-type & $0.4\leq z_\mathrm{L}<0.6$ & $10.0\leq \log_{10}(M_*/M_\odot) <10.5$ & 771\,536 \\
        12 & late-type & $0.4\leq z_\mathrm{L}<0.6$ & $10.5\leq \log_{10}(M_*/M_\odot) <11.0$ & 139\,273 \\
        &&&& \\[-0.75em]
        \hline
        &&&& \\[-0.75em]
        13 & early-type & $0.6\leq z_\mathrm{L}<0.8$ & $10.0\leq \log_{10}(M_*/M_\odot) <10.5$ & 96\,686 \\
        14 & early-type & $0.6\leq z_\mathrm{L}<0.8$ & $10.5\leq \log_{10}(M_*/M_\odot) <11.0$ & 1\,010\,436 \\
        15 & early-type & $0.6\leq z_\mathrm{L}<0.8$ & $11.0\leq \log_{10}(M_*/M_\odot) <11.5$ & 529\,955 \\
        16 & late-type & $0.6\leq z_\mathrm{L}<0.8$ & $9.5\leq \log_{10}(M_*/M_\odot) <10.0$ & 370\,936 \\
        17 & late-type & $0.6\leq z_\mathrm{L}<0.8$ & $10.0\leq \log_{10}(M_*/M_\odot) <10.5$ & 847\,629 \\
        18 & late-type & $0.6\leq z_\mathrm{L}<0.8$ & $10.5\leq \log_{10}(M_*/M_\odot) <11.0$ & 213\,183 \\
        &&&& \\[-0.75em]
        \cline{5-5}
        &&&& \\[-0.75em]
        &&&& Total: 11\,456\,914
    \end{tabular}
    \caption{Lens bins and their properties for the GGL halo shape analysis on Euclid DR1.}
    \label{tab:bins}
\end{table}

\section{\label{apdx:source-footprint} Properties of the source sample across the footprint}

\begin{figure}[h!]
  \centering
  \includegraphics[width=0.8\linewidth]{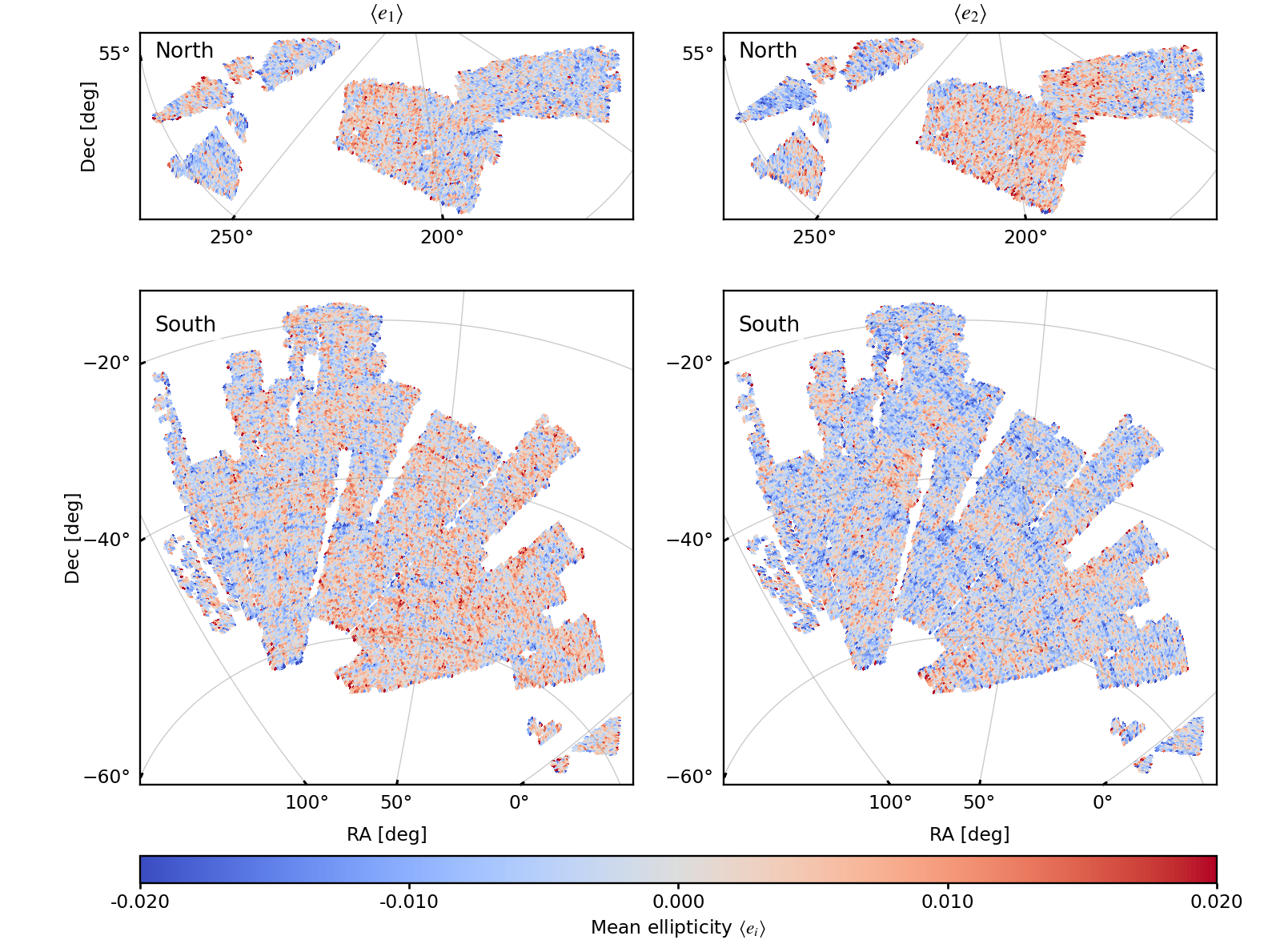}
  \caption{Mean ellipticities of the source sample per tile across the Euclid DR1 footprint. \emph{Top}: northern DR1 area. \emph{Bottom}: southern area. The left column depicts the mean ellipticity of the first component, $\langle\epsilon_1\rangle$, while the second columns shows the second component, $\langle\epsilon_1\rangle$.}
  \label{fig:dr1-footprint-e}
\end{figure}

\clearpage
\begin{figure}[h!]
  \centering
  \includegraphics[width=0.8\linewidth]{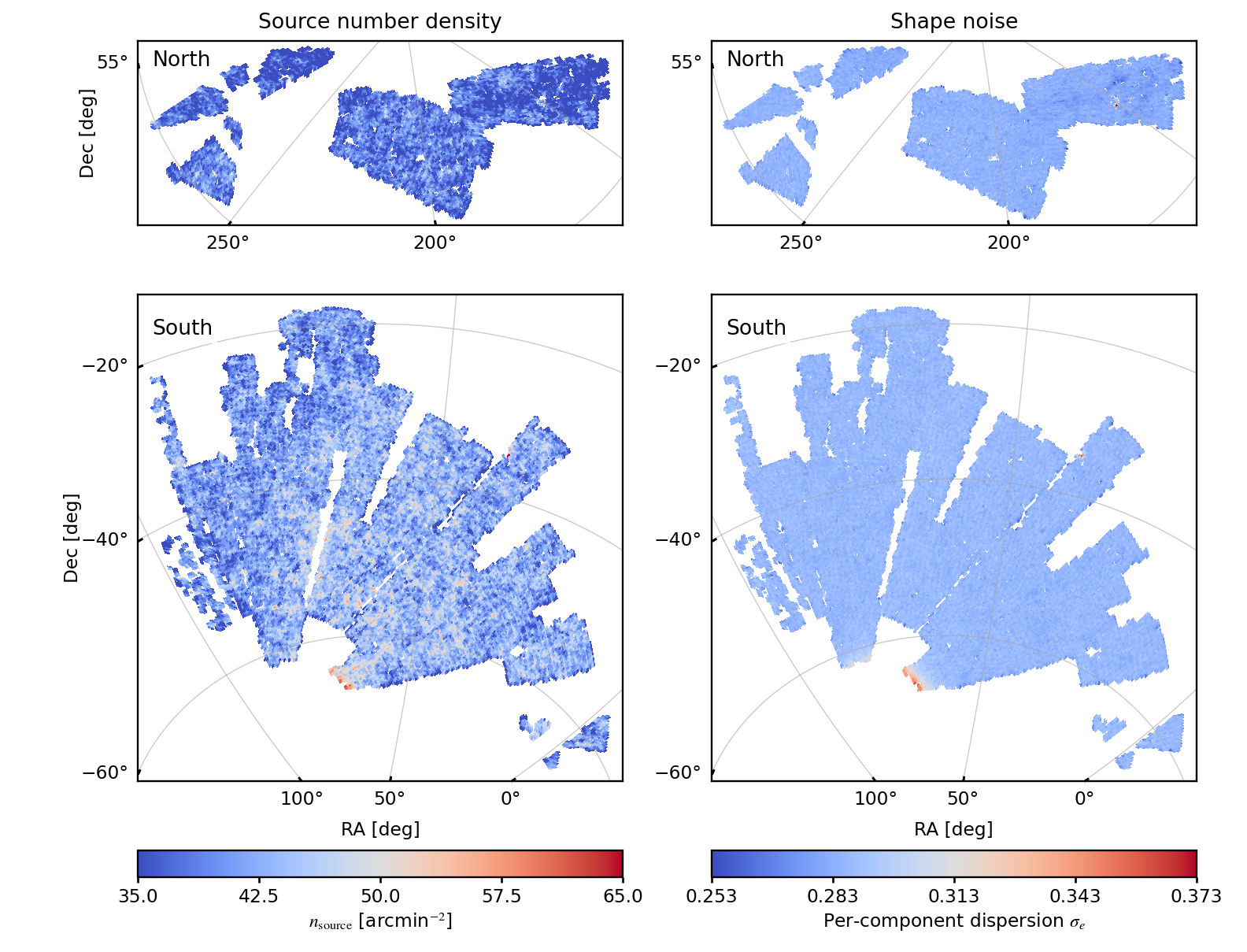}
  \caption{Number densities and shape noise of the source sample per tile across the Euclid DR1 footprint. \emph{Top}: northern DR1 area. \emph{Bottom}: southern area. The left column depicts the number density in arcmin$^{-2}$, whereas the right columns shows the per-component shape noise $\sigma_\epsilon$. }
  \label{fig:dr1-footprint-n-sigmae}
\end{figure}

\noindent Here we show properties of our source sample across the footprint of the survey, as a check of data and selection quality. Figure \ref{fig:dr1-footprint-e} shows the variation of the mean ellipticity from the \texttt{SE++} source sample in both components across the survey area, and Fig.~\ref{fig:dr1-footprint-n-sigmae} shows the number densities and the per-component shape noise of the sample. 

While we do observe some variation of the mean ellipticity, it does not exceed a mean deviation of more than 2\,\%, and no clear patterns that would indicate systematic biases depending on the pointing are visible in the data. Concerning shape noise and number density, we see that they both increase strongly close to the LMC in the south, which can be attributed to a locally increased star density that contaminates the source sample. Therefore, we exclude the affected tiles from our analysis. Additionally, we find that the source number density appears to be overall slightly lower in most of the norther survey area, which can be partly attributed to missing or worse photometry, which leads to rejection of more objects based on the PHZ catalogue selections summarised in Appendix \ref{apdx:lens-source-selection}. However, as we have shown that our overall results do not significantly change when analysing north and south separately, we deem this effect, as well as other differences that may be apparent between the two main areas of the DR1 data, as not relevant for this work.

\section{\label{apdx:m-c-relation-comp} Impact of the $M$--$c$ relation choice on the halo shape estimator in simulations}

\begin{figure}[h!]
    \centering
    \includegraphics[width=1.0\linewidth]{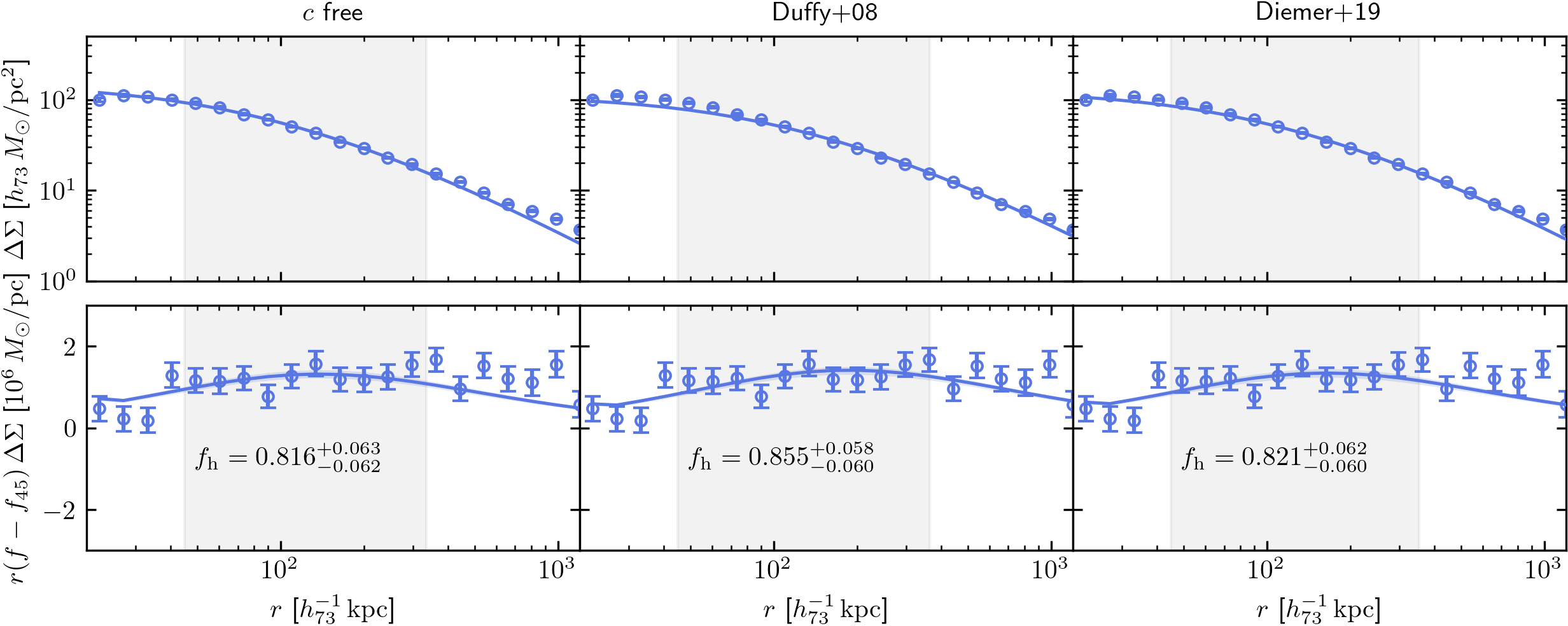}
    \caption{Impact of the choice of $M$--$c$ relation on the halo shape estimator. \emph{First rows:} Elliptical NFW fits on the isotropic signal, \emph{second rows}: anisotropic signal with NFW fits, for the lens bin of early-type galaxies with $10.5\leq \log_{10}(M_*/M_\odot)<11$ and $0.2\leq z_\mathrm{L}<0.4$. Each column represents a different $M$--$c$ relation: free concentration; \cite{Duffy2008}; and \cite{Diemer2019}. }
    \label{fig:impact-m-c-relation}
\end{figure}

We here show tests on the dependence of the elliptical NFW fit on the chosen $M$--$c$ relation for the Millennium Simulation data described in Sect.~\ref{sc:Validation}. We therefore applied the MCMC method using either a free concentration, a \cite{Duffy2008} relation, or a \cite{Diemer2019} relation (the latter one is used throughout this paper). We implement these relations via the \texttt{COLOSSUS} package \citep{Diemer2018}. Figure \ref{fig:impact-m-c-relation} depicts the resulting fits for the isotropic and anisotropic GGL signal for the lens bin of early-type galaxies with $10^{10.5}\leq \log_{10}(M_*/M_\odot)<10^{11}$ and $0.2\leq z_\mathrm{L}<0.4$, with a source number density of 30\,arcmin$^{-2}$ and added shape noise of $\sigma_\epsilon=0.26$, matching the data shown in Fig. \ref{fig:impact-survey-depth-m-bias}.

While we do observe deviations in the resulting fit and fit quality, the latter especially for the small-scale isotropic signal using the \cite{Duffy2008} relation or the anisotropic GGL signal using no $M$--$c$ relation, the best-fit values for $f_\mathrm{h}$ are in agreement within the error bars. We therefore fix our choice to the \cite{Diemer2019} relation, but note that discrepancies with the Millennium analysis in \cite{Schrabback2015} can be attributed partly to this choice.

\clearpage

\section{\label{apdx:photo-z-impact} Impact of photometric redshift uncertainty on the halo shape estimator}

\begin{figure}[h!]
    \centering
    \includegraphics[width=1.0\linewidth]{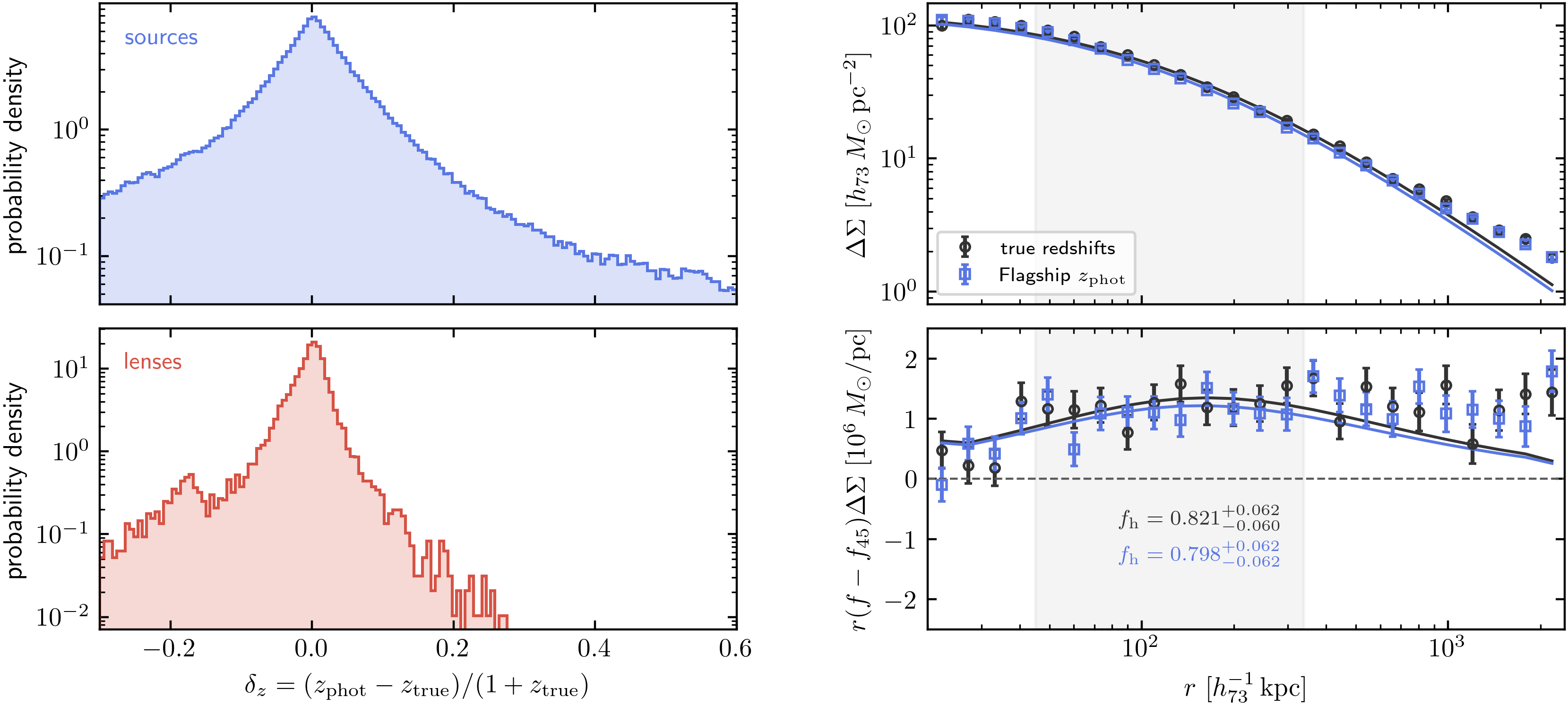}
    \caption{Impact of photometric redshift uncertainty on the halo shape estimator. \emph{Left column}: Distribution of $\delta_z$, for sources and lenses separately. obtained from the Flagship catalogue. \emph{Right column}: Measurements and elliptical NFW fits of the isotropic and anisotropic GGL singal for the baseline wthout photo-$z$s (black), and with the added photo-$z$ uncertainty (blue). The best-fit values for $f_\mathrm{h}$ for both cases are shown in the legend.}
    \label{fig:impact-photo-z}
\end{figure}

Here we show the tests on the impact of uncalibrated photometric redshift estimates on the halo shape estimator, as described in Sect.~\ref{sc:Validation}. Figure \ref{fig:impact-photo-z} shows the distributions of $\delta_z$ for sources and lenses, as well as the different measurements and fits of the isotropic and anisotropic GGL signal for simulations with and without photometric redshifts. The estimates of $f_\mathrm{h}$ agree well, confirming that the photometric redshift uncertainty does not bias the halo shape estimator significantly. However, we note that the Flagship distribution of photometric redshifts errors assume a magnitude cut at $\IE\leq 24.5$, whereas we use a cut at $\IE\leq 25.5$ for the source sample in this work. The photometric redshift uncertainty is therefore likely underestimated in this test, and the impact on the halo shape estimator could be larger than shown here. We show later in Appendix \ref{apdx:impact-mag-cut} that our results on the DR1 data are consistent between the different magnitude cuts for the source selection. 

\clearpage 
\section{\label{apdx:boost-factors} Boost factors and anisotropy of the number density for DR1 lens bins}

\begin{figure}[h!]
    \includegraphics[width=1.0\linewidth]{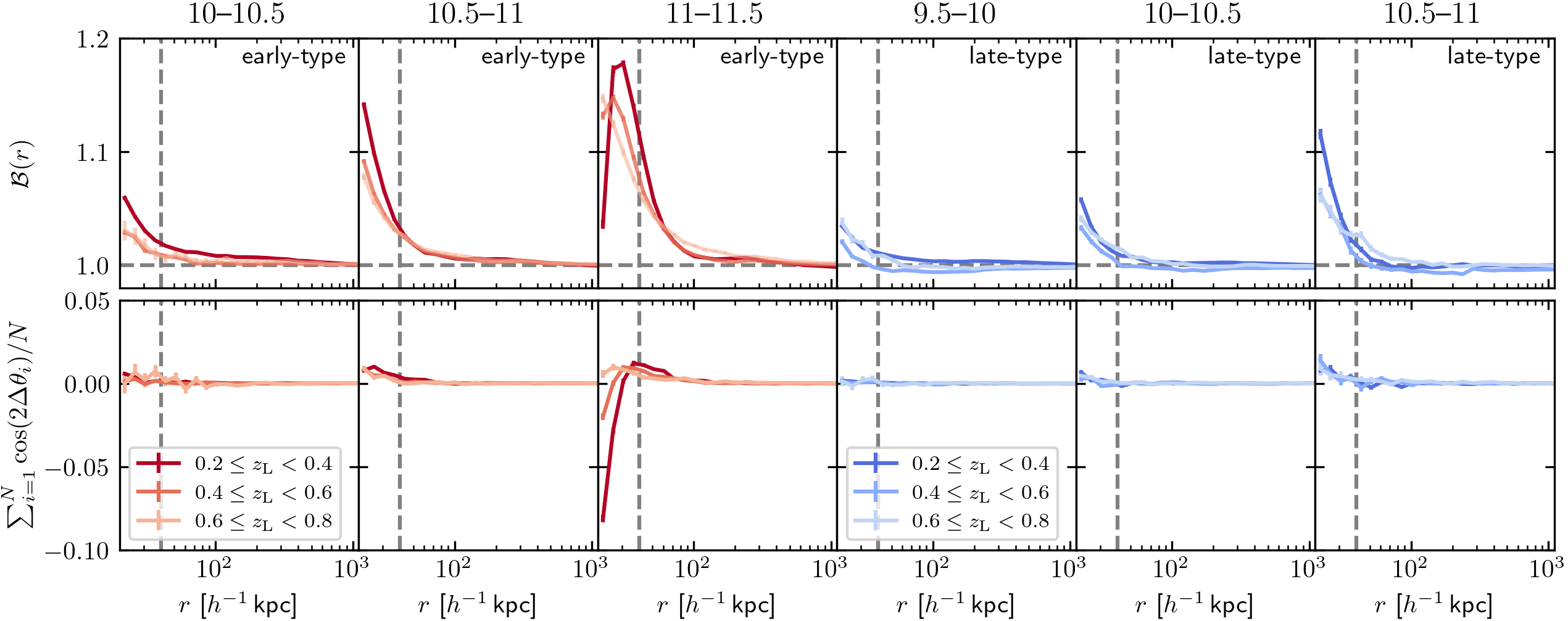}
    \caption{\emph{Top}: boost factors for some example lens bins (including excluded ones for completeness). \emph{Bottom}: anisotropy in the source number density around lenses. The columns show results for early-type and late-type lenses across different stellar-mass bins, with the colour indicating the lens redshift bin. The grey dashed line indicates the lower edge of the fit range used later on for the elliptical NFW fit. The titles indicate the stellar mass range in $\log_{10}(M_*/M_\odot)$ of the respective bin. }
    \label{fig:boost-factors-iso-aniso}
\end{figure}

\noindent In Fig.~\ref{fig:boost-factors-iso-aniso}, we show the boost factors and the anisotropy in the number density of sources around lenses for all the lens bins of the DR1 analysis. The calculation of the boost factors is described in Sect.~\ref{sc:res-randoms-boost}, whereas the anisotropy of the number density is obtained by summing the number of sources around lenses, scaled by $\cos(2\Delta\theta)$. Using this quantity, we can set a limit on the range of accessible scales that do not suffer from the impact of such an anisotropy on the estimated $f_\mathrm{h}$. This has previously been done by \citetalias{Schrabback2015} for CFHTLenS data. Only the high-mass early-type bins show a significant anisotropic decrease of the number density around the lens, possibly due to increased blending effects close to the direction of the lens major axis. We therefore set the lower limit at 40\,$h^{-1}$\,kpc for the entire selection of lens bins. While we could set the limit lower for other bins, we would also need to consider baryonic effects. As we are only interested in the dark matter halo properties here, we choose this lower fit. 

\section{\label{apdx:impact-mag-cut} Consistency of halo shape estimates for different lens magnitude cuts}

\begin{figure}[h!]
    \includegraphics[width=1.0\linewidth]{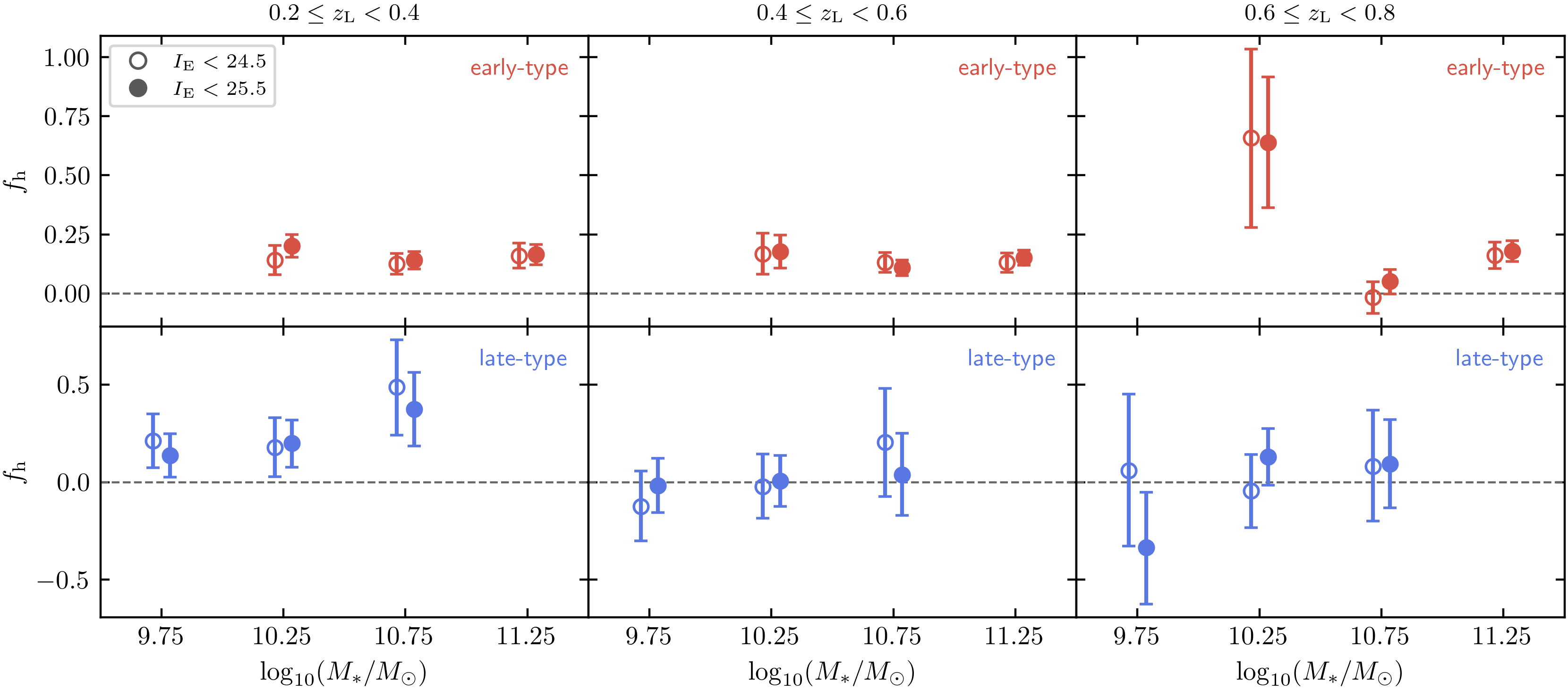}
    \caption{Comparison of the $f_\mathrm{h}$ estimates using either a magnitude cut of $\IE\leq 24.5$ or $\IE\leq 25.5$ for the source sample (the latter is the selection adopted throughout this paper). \emph{Top}: early-type lens galaxies. \emph{Bottom}: late-type lens galaxies. Filled data points show the baseline results from this work, whereas empty circles represent the matching measurements with the brighter source cut.}
    \label{fig:mag-fit-comparison}
\end{figure}

\noindent We compare the estimates of the $f_\mathrm{h}$ parameter between measurement runs and MCMC fits using either a $\IE\leq 25.5$ magnitude cut for the sources, or a $\IE\leq 24.5$ cut. The former is the selection adopted throughout the main analysis in the paper, whereas the latter is the nominal selection for the \Euclid weak lensing cosmology sample.

We find that the results on $f_\mathrm{h}$ are fully consistent between these two measurements within the errorbars, while uncertainties shrink significantly when including the fainter galaxies. Across the inverse-variance-weighted combined results, uncertainties are reduced by about $20\,\%$ for both early- and late-type lens galaxies, and up to 40\,\% in individual lens bins. This confirms that the additional sources add additional constraining power, despite their less constrained redshift estimates. Using the $\IE\leq 24.5$ cut, we still find a detection of non-zero $f_\mathrm{h}$ at the $7\,\sigma$ level.

\end{appendix}

\label{LastPage}
\end{document}